\documentclass[aps,amsmath,amssymb]{revtex4-2}
\usepackage{CJK}
\usepackage{color} 
\usepackage[table,dvipsnames]{xcolor}
\usepackage[colorlinks=true,linkcolor=black]{hyperref}
\usepackage[all]{hypcap}
\usepackage{enumitem}
\usepackage{mathrsfs}
\usepackage{xspace}
\usepackage{tikz}
\usepackage{braket}
\allowdisplaybreaks
\usepackage{graphicx}
\graphicspath{{FIG/}}
\usepackage{multirow}

\numberwithin{equation}{section}

\usepackage{booktabs} % book-quality tables
\usetikzlibrary{arrows.meta}

\definecolor{lightgray3}{gray}{0.85}
\definecolor{lightgray2}{gray}{0.96}
\definecolor{lightgray1}{gray}{0.7}
\definecolor{colorCustom}{rgb}{0.3, 0.3, 0.3}

\AtBeginDocument{
\heavyrulewidth=.08em
\lightrulewidth=.05em
\cmidrulewidth=.03em
\belowrulesep=.65ex
\belowbottomsep=0pt
\aboverulesep=.4ex
\abovetopsep=0pt
\cmidrulesep=\doublerulesep
\cmidrulekern=.5em
\defaultaddspace=.5em
}% needed to make booktabs work with revtex
\definecolor{darkRed}{rgb}{0.6,0,0}
\definecolor{lightgray1}{gray}{0.7}

\makeindex

\begin{document} 
\begin{CJK*}{UTF8}{gbsn} % Use default fonts from CJK (see below)
\title{
Dual Models, Harmonic Oscillators, and Causal Diamonds
}
 \author{Christian Baadsgaard Jepsen}
 \affiliation{School of Physics, Korea Institute for Advanced Study, Seoul 02455, Korea
 }
\begin{abstract}
The Brower-Goddard dual model is a family of amplitudes obtained by uplifting the Koba-Nielsen integral for string amplitudes into $d$-dimensional conformally symmetric integrals in $D$ spacetime dimensions. The amplitudes contain spinning tachyons but provide toy models for studying aspects of branes. 

This paper shows how the spectrum of the models can be built from towers of harmonic oscillators carrying spherical harmonic labels, with the level-matching condition generalizing into a worldvolume singlet projection. For worldvolume dimensions $d=3$ and $d=4$, a sector of positive-norm states in a fixed Lorentz frame is identified where the massive-level irreps under $SO(D-2)$ rotations along transverse spatial directions non-trivially recombine at the level of state-counting into $SO(D-1)$ little-group irreps, just as in lightcone quantization of bosonic string theory. The given construction of the sector, however, faces a positivity issue when summing over rotated states. 

The paper also shows how the amplitudes at five points can be decomposed into causal diamond integrals plus correction terms, with the causal diamond integrals playing a role similar to that of the partial amplitudes of the open string, satisfying analogs of monodromy and KLT relations. 
\end{abstract}
\maketitle
\end{CJK*}

\tableofcontents

\section{Introduction and Summary}

The order in which scientific discoveries are taught in classes and textbooks sometimes differs markedly from the order in which they came about historically. A noticeable example of this phenomenon is furnished by string theory, for which pedagogical expositions typically proceed in the order
\begin{center}
action
$\rightarrow$
symmetries
$\rightarrow$
spectrum
$\rightarrow$
amplitudes.
\end{center}
As it happens, the historical development transpired in the exact opposite direction: the amplitudes were guessed fortuitously \cite{Veneziano:1968yb}, the underlying spectrum extracted therefrom, and only later were the action and symmetries understood. The reader is referred to \cite{DiVecchia:2012} for a careful account of this development.

While the sequence of pedagogical expositions stands out by virtue of its clarity and elegance, the historical ordering can confer the benefit of providing guiding principles for how to proceed when dealing with the unknown. Motivated by considerations such as these, the present paper will undertake to apply some of the machinery through which the states and oscillators of the Veneziano amplitude were first understood to a separate dual model that has not yet been subjected to such scrutiny. While we will be adopting several time-honored techniques, a crucial piece of input that helped launch the investigation that resulted in this paper is of more recent date, namely a harmonic oscillator formalism based on spherical harmonics hailing from the fuzzy sphere literature, specifically the paper \cite{He:2025ong}. Additional motivation for this kind of inquiry was provided by the recent work of Komatsu and Maity \cite{Komatsu:2025onf}, who successfully derived a worldsheet action that reproduces a deformation of the Veneziano amplitude proposed by Mandelstam in 1968 \cite{Mandelstam:1968czc}.

The dual model that serves as the subject of the present paper is the family of candidate tree-level amplitudes proposed in 1971 by Brower and Goddard, who uplifted the string amplitude integration formula due to Koba and Nielsen \cite{Koba:1969rw} to a $d$-dimensional conformally invariant integral, thereby arriving at the formula
\cite{Brower:1971nd}:
\begin{align}
\label{intgeneral}
A_4^{(d)}(s,t)= \int_{(\mathbb{R}^d)^4}  d\Omega_4^{(d)}\,\prod_{i=1}^{3}\prod_{j=i+1}^4|x_j-x_i|^{2k_i\cdot k_j} \,,
\end{align}
where $k_i$ are $D$-dimensional momenta in an ambient target space, and  the integration measure is given by
\begin{align}
& d\Omega_4^{(d)} \equiv\, 
|x_a-x_b|^d\,
|x_b-x_c|^d\,
|x_c-x_a|^d\,
\bigg[\prod_{i=1}^4 d^dx_i\bigg]
\delta^{(d)}(x_a-x_a^{\,0})\,
\delta^{(d)}(x_b-x_b^{\,0})\,
\delta^{(d)}(x_c-x_c^{\,0})
\,.
\end{align}
The gauge-fixing parameters $x_a^{\,0}$, $x_b^{\,0}$, $x_c^{\,0}$ can be chosen to be any three distinct elements of $\mathbb{R}^d$ and the amplitude $A_4^{(d)}(s,t)$ will remain invariant so long as the momenta $k_i$ are taken to be conserved and to satisfy a tachyonic on-shell condition: 
\begin{align}
\sum_{i=1}^4k_i=0\,,
\hspace{10mm}(k_i)^2=d\,,
\end{align}
in conventions where $\alpha'$ has been absorbed into the momenta to render them dimensionless. Evaluating the conformal integral in \eqref{intgeneral} results in the formula \cite{Brower:1971nd,Natsuume:1993ix}
\begin{align}
\label{Ad}
A_4^{(d)}(s,t)=\pi^{d/2}\frac{\Gamma(\frac{-d-s}{2})\Gamma(\frac{-d-t}{2})\Gamma(\frac{-d-u}{2})}{\Gamma(\frac{2d+s}{2})\Gamma(\frac{2d+t}{2})\Gamma(\frac{2d+u}{2})}\displaystyle\,.
\end{align}
For $d=1$ the model recovers the (full) Veneziano amplitude, and for $d=2$ the Virasoro-Shapiro amplitude is recovered. The cases with $d>2$ behave similarly in many ways. The amplitudes all contain semi-infinite towers of evenly spaced poles with polynomial residues of increasing degree, thereby exhibiting standard Regge slopes with negative intercepts.  From a purely amplitude-centered perspective, a recent study of the Brower-Goddard (BG) dual models at four points  \cite{Bjerrum-Bohr:2024wyw} found that the formal requirements of the S-matrix bootstrap are satisfied and uncovered modified versions of the four-point Kawai-Lewellen-Tye (KLT) relations \cite{Kawai:1985xq} in these models, and a related paper by the author \cite{Jepsen:2025baw} reported that a purely bottom-up S-matrix survey \cite{Cheung:2023adk} had in fact secretly stumbled upon the $d=3$ Brower-Goddard model.

The most natural physical interpretation of the formula \eqref{intgeneral} is as an integral over a $d$-dimensional world-(hyper)volume or  boundary. In this sense, the Brower-Goddard model represents the most naive way of attempting to generalize bosonic string theory to branes. There are important reasons why such an approach is known to face serious obstructions:

--- The conformal group does not admit an infinite extension beyond two dimensions, while the infinite set of Virasoro constraints plays an essential role in excising ghosts from string theory.

--- The first $\lceil\frac{d}{2}\rceil$ poles of the model sit at tachyonic levels. Hence, for $d>2$, the model contains multiple tachyons; moreover, some of these tachyons carry non-zero spin; but the tachyonic little group does not admit non-trivial finite-dimensional unitary irreps. For a more detailed discussion of how spinning tachyon exchange obstructs positive factorization in the model, the reader is referred to Appendix \ref{appendix:tachyonic}. Additionally, for even $d>2$, the model contains massless particles of spin greater than two.

--- The most natural higher-point extension of the formula \eqref{intgeneral} contains a known pathology at six points \cite{Green:1991pa}. And over the years and up to the present time, the $S$-matrix bootstrap has made it increasingly clear that there is very little wiggle room in the space of healthy theories with higher-spin particles for anything beyond the known string theory amplitudes, especially once five- and higher-point factorization are taken into account \cite{Caron-Huot:2016icg,Sever:2017ylk,Huang:2020nqy,Guerrieri:2021ivu,Chen:2022shl,Chen:2023dcx,Chiang:2023quf,Berman:2023jys,Arkani-Hamed:2023jwn,Cheung:2024uhn,Berman:2024wyt,Cheung:2024obl,Bhat:2024agd,Berman:2024eid,Berman:2025owb,Cheung:2025tbr,Huang:2025icl,Elvang:2026pmc,Basile:2026gnd,Wan:2026pjq,Xu:2026kix,Berman:2026ezk,Sung:2026euf,Cao:2026ytl,Huang:2026ghg,Chiang:2026ubv,Srisangyingcharoen:2026yql,Chowdhury:2026bfz,Wan:2026zss,Remmen:2026}.

One may hope that some of these issues are artifacts of expanding a healthy underlying theory about a local maximum with respect to spinning fields or that they find resolutions in supersymmetric formulations or in variations of string field theory, although such an attitude might require a high degree of optimism. The fact remains, however, that string theory assuredly does contain branes and that their microscopic properties and excitations have remained nebulous subjects despite intense scrutiny. In such a state of affairs, it may well be worthwhile to investigate the simple models that provide a tractable pathway to understanding key features of higher extended objects, just as the tachyonic bosonic string theory paved the way for superstring theory (here history and textbooks agree on the order of presentation).

The purpose of the present paper, then, is to show how several key properties of bosonic string theory admit natural generalizations to higher values of $d$ within the context of the Brower-Goddard model. We will see that one can derive the Brower-Goddard amplitude from an underlying theory possessing an infinite spectrum built of normal mode oscillators $(a_{n\ell j}^\mu)^\dagger$ that carry a radial label $n\in \mathbb{N}$, spherical harmonic labels $\ell$ and $j$, and a spacetime vector index $\mu$, which runs over the $D$ dimensions of the background target space; that the level-matching condition of the closed string uplifts to a worldvolume singlet condition; that one can define a manifestly positive Del Giudice-Di Vecchia-Fubini (DDF) sector built from oscillators carrying a spatial index running over $D-2$ transverse directions; and that for $d=3$ and $d=4$, as in lightcone quantization in string theory, the $SO(D-2)$ irreps of the manifestly positive spectrum recombine non-trivially at the massive levels into little group $SO(D-1)$ irreps. The specific DDF proposal, however, suffers from the issue that the linear span of DDF states and their rotated images is not positive semi-definite. It will also be shown how the oscillator spectrum and commutators obtained from the Fubini-Veneziano formalism can be recovered from a local theory defined on a hyperbolic bulk extension inhabited by fields satisfying Neumann conditions. And we will see how the five-point monodromy and KLT relations of string theory generalize to the BG family of models.

\subsection{Outline of paper}

The contents of the rest of this paper organize into the remaining sections as follows:

Section \ref{sec:Derivation} revisits the construction of Fubini-Veneziano operators for the Brower-Goddard model given in \cite{Brower:1971nd} for $d=3$ and extends it to general $d$. This construction provides the normal mode oscillators from which the spectrum of the model is built and the amplitude can be derived.

Section \ref{sec:Conformal} derives the conformal generators in terms of these normal mode oscillators for general $d$.

Section \ref{sec:d3} studies the model with $d=3$ and defines a DDF sector before proceeding to build up the DDF spectrum level by level, with an $SO(3)$ worldvolume projection serving as the analog of level-matching. Massive level irrep recombination is observed empirically. An example is given in which the difference between a DDF state and its rotated image has a negative norm.

Section \ref{sec:dgeq3} extends the analysis to $d=4$, where again a DDF-type spectrum is observed to exhibit massive level irrep recombination. The section also studies the models with $d>4$, where the recombination phenomenon is observed to persist generally for even $d$, while a finite but increasing number of recombination violations are observed for increasing values of odd $d$.

Section \ref{sec:hyperbolic} addresses a separate issue with the BG model distinct from the ones mentioned above, namely the fact that to obtain the integrand \eqref{intgeneral} from vertex operators of exponentiated fields for odd $d>2$, the fields must exhibit a propagator that is non-local in the insertion points. For this issue, a resolution is available: the insertion points $x_i$ admit an interpretation as furnishing the boundary coordinates of a hyperbolic bulk extension, with the non-local boundary behavior being induced by underlying local dynamics in the bulk. This hyperbolic bulk extension supports the view that the odd-$d$ model describes open branes obeying Neumann boundary conditions.

Section \ref{sec:5ptAmps} presents an explicit evaluation of five-point BG amplitudes through a decomposition into causal diamonds plus additional correction terms present for $d>1$. The causal diamonds play a role similar to the partial amplitudes of open string theory and are shown to satisfy relations similar to the monodromy and KLT relations of string amplitudes.

Section \ref{sec:discussion} closes the main part of the paper with discussions of the findings of this paper and with speculations on genus expansions and spacetime dimensions in the model.

\section{Derivation from the Fubini-Veneziano formalism}
\label{sec:Derivation}

Subsequent to the discovery of the Veneziano amplitude, it was realized that the underlying Hilbert space readily admits a physical interpretation formulated in terms of an infinite tower of harmonic oscillator modes \cite{Fubini:1969wp,Nambu:1997wf,Susskind:1969ha,Susskind:1970xm}. This language enabled Fubini and Veneziano to determine the vertex operator through which the Veneziano amplitude is computed as an integrated vacuum-to-vacuum matrix element \cite{Fubini:1970xj,Fubini:1971ce} (see also \cite{Gervais:1970nu}). In the present section we will see how this same story unfolds for the Brower-Goddard amplitude for general $d$. The case $d=3$ was already worked out in \cite{Brower:1971nd}.

In the present setting, vertex operators are inserted on a worldvolume parametrized by a $d$-dimensional vector $x$, which we decompose into radial and angular components as
\begin{align}
x_i = r_i\, \Omega_i \hspace{5mm} \text{(no sum over $i$)}\,.
\end{align}
To obtain the worldvolume uplift of the work of Fubini and Veneziano, we need to exhibit vertex operators $V_{k_j}(r_j,\Omega_j)$ such that the momentum-conserving Brower-Goddard amplitude equals a worldvolume-integrated matrix element as
\begin{align}
\label{FVform}
\delta^{(D)}(\sum_{i=1}^4 k_i)\,A_4^{(d)}(s,t)= \int_{(\mathbb{R}^d)^4}  d\Omega_4^{(d)}\,
\left<0;0\right|\,
\mathcal{R}\big\{\,
V_{k_1}(r_1,\Omega_1)
...
V_{k_4}(r_4,\Omega_4)\,
\big\}\,
\left|0;0\right>\,,
\end{align}
where $\mathcal{R}$ indicates radial ordering with operators with larger radii placed left-most, and $\ket{0;0}$ denotes the ground state of the system, where, as in string theory, the first zero indicates the absence of oscillatory excitations and the second zero indicates the absence of zero mode excitations, i.e. momentum.

Following the string theory construction, we take the worldvolume vertex operator to be obtained by exponentiating and normal ordering a separate operator $Q(r,\Omega)$,
\begin{align}
V_k(r,\Omega) =\, :\exp[i k \cdot Q(r,\Omega)]:\,.
\end{align}
The operator $Q(r,\Omega)$ is the worldvolume analog of the Fubini-Veneziano operator, and its precise form is determined by the condition that it entail equation \eqref{FVform}. 

It turns out that a useful intermediate step consists in identifying $Q(r,\Omega)$ with a sum over an out-going, an in-going, and a zero mode piece,
\begin{align}
Q^\mu(r,\Omega)
=Q_+^\mu(r,\Omega)+
Q_0^\mu(r)+Q_-^\mu(r,\Omega)\,,
\end{align}
with the zero mode piece given by
\begin{align}
\label{Q0}
Q_0^\mu(r) =\,& q^\mu - i P^\mu \log r^2\,,
\end{align}
where $q^\mu$ and $P^\mu$ are position and momentum operators acting on the Hilbert space as
\begin{align}
e^{i q\cdot k}\ket{\,\cdot\,;\vec{p}}
=\ket{\,\cdot\,;\vec{p}+\vec{k}}\,,
\hspace{10mm}
P^\mu \ket{\,\cdot\,;\vec{k}}
=k^\mu \ket{\,\cdot\,;\vec{k}}\,,
\end{align}
and satisfying the canonical commutation relation
\begin{align}
[q^\mu,P^\nu]
=\,& i\eta^{\mu\nu}\,.
\end{align}
The explicit forms of $Q_+^\mu$ and $Q_-^\mu$ are worked out explicitly below, in Subsection \ref{Qacrossd}. But for the purpose of deriving \eqref{FVform}, we need only require of $Q_+^\mu$ and $Q_-^\mu$ that they satisfy four properties: 
\begin{itemize}
\item that they commute with the zero mode piece,
\begin{align}
\label{zeroModeDecoupling}
[Q_+^\mu(r,\Omega),Q_0^\nu(r')]
=0=[Q_-^\mu(r,\Omega),Q_0^\nu(r')]\,;
\end{align}
\item that $Q_+^\mu$ annihilates the ground state:
\begin{align}
\label{groundStateKiller}
Q_+^\mu(r,\Omega)\ket{0;0}=0\,;
\end{align}
\item that $Q_-^\mu$ annihilates the adjoint of the ground state:
\begin{align}
\label{adjointKiller}
\bra{0;0}Q_-^\mu(r,\Omega)=0\,;
\end{align}
\item and that their commutator with each other for $r>r'$ is given by
\begin{align}
\label{Q-Q+Commutator}
[Q_+^\mu(r,\Omega),Q_-^\nu(r',\Omega')]
=
-\eta^{\mu\nu}
\log\Big(1-2\Omega\cdot\Omega' \frac{r'}{r}+(\frac{r'}{r})^2\Big)
=-\eta^{\mu\nu}
\log\frac{|\vec{x}-\vec{x}'|^2}{r^2}\,.
\end{align}
\end{itemize}
To see how these conditions give rise to the Brower-Goddard dual models,
we first observe that by virtue of \eqref{zeroModeDecoupling}, the matrix element factorizes into a zero-mode piece and an oscillator piece. Labeling the insertions such that $r_1>r_2>r_3>r_4$, we have that
\begin{align}
\label{matrixElementSplit}
\left<0;0\right|
V_{k_1}(r_1,\Omega_1)
...
V_{k_4}(r_4,\Omega_4)
\left|0;0\right>
=
\langle 0;0|
\prod_{j=1}^4 :e^{ik_j \cdot Q_0(r_j)}:
|0;0\rangle 
\times
\langle 0;0|
\prod_{j=1}^4 e^{ik_j \cdot \big(Q_+(r_j,\Omega_j)+Q_-(r_j,\Omega_j)\big)}
|0;0\rangle \,.
\end{align}
We will evaluate the zero mode piece first. From the definition of $Q_0$ in \eqref{Q0}, we have that
\begin{align}
\exp\big[ik\cdot Q_0(r)\big]
=\exp\big[ik\cdot q+k\cdot P \log r^2\big]\,.
\end{align}
For the right-most operator $e^{ik\cdot Q_0(r)}$ acting on the vacuum, the momentum term in the exponent gives zero while the position term bestows a momentum $k_4$ on the vacuum:
\begin{align}
:e^{ik_4\cdot Q_0(r_4)}:\ket{0;0}
=\,:e^{ik_4\cdot q+k_4\cdot P \log r_4^2}:\ket{0;0}
=e^{ik_4\cdot q}\ket{0;0}
=\ket{0;\vec{k}_4}\,.
\end{align}
Consequently, when we act with the second-right-most operator $e^{ik_3\cdot Q_0(r)}$, the momentum operator in the exponent picks up a factor of $k_4$ as the exponentiated position operator adds momentum $k_3$ to the state:
\begin{align}
:e^{ik_3\cdot Q_0(r_3)}:\,:e^{ik_4\cdot Q_0(r_4)}:\ket{0;0}
=\,:e^{ik_3\cdot q+k_3\cdot P \log r_3^2}:\ket{0;\vec{k}_4}
=r_3^{2k_4\cdot k_3}\ket{0;\vec{k}_4+\vec{k}_3}\,.
\end{align}
Continuing in like manner to act with $e^{ik_2\cdot Q_0(r)}$ and $e^{ik_1\cdot Q_0(r)}$, we find that
\begin{align}
\langle 0;0|
\prod_{j=1}^4 :e^{ik_j \cdot Q_0(r_j)}:
|0;0\rangle 
=\,&
\langle 0;0|
0;\sum_{i=1}^4 k_i \rangle
\prod_{i=1}^3r_i^{2k_i\cdot \sum_{j=i+1}^4\vec{k}_j}
= \delta^{(D)}(\sum_{i=1}^4 k_i)\,
\prod_{i=1}^3r_i^{2k_i\cdot \sum_{j=i+1}^4\vec{k}_j}\,.
\label{zeroModeMatrixElement}
\end{align}
Next we turn to the oscillatory part of the vertex operator matrix element. Since by \eqref{groundStateKiller} $Q_+^\mu$ annihilates the ground state, the strategy for evaluating the remaining matrix element is to commute the operators past each other so that exponentiated annihilation operators act on the vacuum before the exponentiated creation operators. To accomplish this, we invoke the Baker-Campbell-Hausdorff formula, which implies that if $A$ and $B$ are operators that commute with $[A,B]$, then
\begin{align}
\label{simpleBCH}
e^A e^B = e^B e^A e^{[A,B]}\,.
\end{align}
Since by \eqref{Q-Q+Commutator}, the commutator of $Q_-^\mu$ and $Q_+^\nu$ is a c-number, the simplified Baker-Campbell-Hausdorff formula \eqref{simpleBCH} applies to this pair of operators, and we have that
\begin{align}
e^{ik_1\cdot Q_+(r_1,\Omega_1)}
e^{ik_2\cdot Q_-(r_2,\Omega_2)}
=\,&
e^{ik_2\cdot Q_-(r_2,\Omega_2)}
e^{ik_1\cdot Q_+(r_1,\Omega_1)}
\exp\Big[k_1\cdot k_2 \log\frac{|\vec{x}_1-\vec{x}_2|^2}{r_1^2}\Big]
\\
=\,&
e^{ik_2\cdot Q_-(r_2,\Omega_2)}
e^{ik_1\cdot Q_+(r_1,\Omega_1)}
\left(\frac{|\vec{x}_1-\vec{x}_2|}{r_1}
\right)^{2k_1\cdot k_2}\,.
\end{align}
Proceeding in like manner to commute all exponentiated annihilation operators past the exponentiated creation operators until they reach the vacuum and become the identity operator, we find that
\begin{align}
\langle 0;0|
\prod_{j=1}^4 e^{ik_j \cdot \big(Q_+(r_j,\Omega_j)+Q_-(r_j,\Omega_j)\big)}
|0;0\rangle 
=
\prod_{i=1}^3\prod_{j=i+1}^4\left(\frac{|\vec{x}_i-\vec{x}_j|}{r_i}
\right)^{2k_i\cdot k_j}\,.
\label{radialMatrixElement}
\end{align}
Multiplying together \eqref{zeroModeMatrixElement} and \eqref{radialMatrixElement} in accordance with the factorization \eqref{matrixElementSplit}, the factors of $r_i^{2k_i\cdot k_j}$ cancel and we recover the integrand of the Brower-Goddard amplitude \eqref{intgeneral}, thereby concluding our derivation of the identity \eqref{FVform} under the assumption that the oscillator pieces in the Fubini-Veneziano operator satisfy the conditions \eqref{zeroModeDecoupling}-\eqref{Q-Q+Commutator}. In the following subsection, we exhibit explicitly the operators satisfying these conditions, thereby completing the derivation.

\subsection{Hilbert space and explicit Fubini-Veneziano operators}
\label{Qacrossd}

The idea to use the spherical harmonic oscillator basis is inspired by recent works in the fuzzy sphere literature, in particular \cite{He:2025ong}.

To exhibit the Fubini-Veneziano operators, we must first define the Hilbert space they act on. Under the radial quantization in which we phrased the Brower-Goddard derivation, a natural basis is furnished by the spherical harmonics $Y_{\ell j}(\Omega)$ in $d$ dimensions \cite{frye2012spherical}, where $\Omega$ is a unit vector on the $(d-1)$-sphere. The harmonics carry two indices: an $\ell$ index indicating total angular momentum and a $j$ index indicating orientation. In our case we need also an index $n$ indicating how a mode scales with the radial coordinate, and so we will denote the normal mode creation operators as $(a_{n\ell j}^{\mu})^\dagger$. At fixed momentum then, the raw Hilbert space generated by freely acting with any number of creation operators before imposing physicality constraints is made up of states of the form
\begin{align}
\label{rawHilbert}
(a_{n_1\ell_1j_1}^{\mu_1})^\dagger\,
(a_{n_2\ell_2j_2}^{\mu_2})^\dagger\,
...
\ket{0;\vec{k}}\,.
\end{align}
The $n$ quantum numbers run from one to infinity; the $\ell$ quantum numbers run over a subset $\mathcal{S}_n^{(d)}$ of the integers from $0$ to $n$ that will be determined towards the end of this subsection in equations \eqref{odddS} and \eqref{evendS}; and the $j$ quantum numbers can be taken to run from 1 up to a maximal value $g(d,\ell)$ given by
\begin{align}
\label{g(d,ell)}
g(d,0)=1\,,
\hspace{15mm}
g(d,\ell) = 
\frac{d+2\ell-2}{\ell}
\binom{d+\ell-3}{\ell-1}\,.
\end{align}
In this language, the annihilation and creation pieces of the Fubini-Veneziano operators can be taken to equal the following:
\begin{align}
Q_+^\mu(r,\Omega)
=\,& i \sum_{n=1}^\infty
\sum_{\ell \in \mathcal{S}_n^{(d)}}
\sum_{j=1}^{g(d,\ell)} r^{-n}\,
Y_{\ell j}(\Omega)\,a_{n\ell j}^\mu\,,
\\
\label{Q-}
Q_-^\mu(r,\Omega)
=\,& -i \sum_{n=1}^\infty
\sum_{\ell \in \mathcal{S}_n^{(d)}}
\sum_{j=1}^{g(d,\ell)}  r^n\,
Y^\ast_{\ell j}(\Omega)\,(a_{n\ell j}^\mu)^\dagger\,.
\end{align}
Of the four required conditions on these operators, equation \eqref{zeroModeDecoupling}, commutation with the zero-mode piece, is automatic for normal mode operators $a_{n\ell j}^\mu$ and $(a_{n\ell j}^\mu)^\dagger$ that commute with $q^\mu$ and $P^\mu$. And the conditions \eqref{groundStateKiller} and \eqref{adjointKiller} that $Q_+^\mu$ annihilates the ground state and $Q_-^\mu$ annihilates the adjoint of the ground state are also immediate under the designation that the operators $a_{n\ell j}^\mu$ are all annihilation operators:
\begin{align}
a_{n\ell j}^\mu\ket{0;\vec{k}}=0\,.
\end{align}
The non-trivial stipulation is the $Q_-$ and $Q_+$ commutator relation \eqref{Q-Q+Commutator}, which holds true only for a special commutator relation between the creation and annihilation operators. We will require oscillators carrying different quantum numbers to commute, and we will also require oscillators to commute if they are associated to different spacetime directions. And by rotational invariance, the commutator should be insensitive to the $j$ quantum number. Under these assumptions, the normal mode commutator can be expressed as
\begin{align}
\label{aadgger}
[a_{n\ell j}^\mu,(a_{n'\ell' j'}^\nu)^\dagger]
=\kappa_{n\ell}\,\delta_{n,n'}\,\delta_{\ell,\ell'}\,\delta_{j,j'}\,\eta^{\mu\nu}\,,
\end{align}
where $\kappa_{n\ell}$ is an undetermined function, whose precise form we will derive by imposing the $Q_-$ and $Q_+$ commutator relation \eqref{Q-Q+Commutator}. Through the use of \eqref{aadgger} together with the addition formula for $d$-dimensional spherical harmonics with $d>2$ \cite{cohl2022gegenbauer},
\begin{align}
\sum_{j=1}^{g(d,\ell)} 
Y_{\ell j}(\Omega)
Y_{\ell j}^\ast(\Omega')
=\frac{(d+2\ell-2)\Gamma(\frac{d-2}{2})}{4\pi^{d/2}}\,
C_\ell^{(\frac{d-2}{2})}(\Omega\cdot\Omega')\,,
\end{align}
where $C_\ell^{(\frac{d-2}{2})}$ are Gegenbauer polynomials, we find that the $Q_+$ and $Q_-$ commutator can be re-expressed as
\begin{align}
[Q_+^\mu(r,\Omega),Q_-^\nu(r',\Omega')]
=\,&
\sum_{n,\ell,j}
\sum_{n',\ell',j'}
r^{-n}(r')^{n'}
Y_{\ell j}(\Omega)\,
Y_{\ell' j'}^\ast(\Omega')\,
[a_{n\ell j}^\mu,(a_{n'\ell' j'}^\nu)^\dagger]
 \nonumber \\
=\,&
\eta^{\mu\nu}
\sum_{n,\ell,j}
\left(\frac{r'}{r}\right)^{n}
Y_{\ell j}(\Omega)\,
Y_{\ell j}^\ast(\Omega')
\,\kappa_{n\ell}
\\ \nonumber 
=\,&
\label{oneSide}
\eta^{\mu\nu}
\sum_{n,\ell}
\left(\frac{r'}{r}\right)^{n}
\frac{(d+2\ell-2)\Gamma(\frac{d-2}{2})}{4\pi^{d/2}}\,\kappa_{n\ell}\,
C_\ell^{(\frac{d-2}{2})}(\Omega\cdot\Omega')
\,.
\end{align}
Our goal is to match this expression to the required equation \eqref{Q-Q+Commutator}. In order to effect such a matching, we recall that the logarithm is the generating function for the Chebyshev polynomials of the first kind:
\begin{align}
-\frac{1}{2}
\log(1-2 t x+t^2)
=\sum_{n=1}^\infty T_n(x) \frac{t^n}{n}
\hspace{5mm}
\text{for}
\hspace{3mm}
|x|\leq 1
\hspace{3mm}
\text{and}
\hspace{3mm}
|t|<1\,.
\end{align}
The required commutation relation \eqref{Q-Q+Commutator} for $r>r'$ can therefore be rephrased as
\begin{align}
[Q_+^\mu(r,\Omega),Q_-^\nu(r',\Omega')]
=\,&
2\,\eta^{\mu\nu}
\sum_{n=1}^\infty
\left(\frac{r'}{r}\right)^n
\frac{1}{n}
T_n(\Omega\cdot\Omega')\,.
\end{align}
In order for \eqref{oneSide} to match this expression, the coefficients $\kappa_{n\ell}$ must assume precisely such values that the following identity holds:
\begin{align}
\sum_{\ell \in \mathcal{S}_n^{(d)}}^n
\frac{(d+2\ell-2)\Gamma(\frac{d-2}{2})}{4\pi^{d/2}}\,
\,\kappa_{n\ell}
\,C_\ell^{(\frac{d-2}{2})}(\Omega\cdot\Omega')
=\frac{2}{n}T_n(\Omega\cdot\Omega')\,.
\end{align}
Using the fact that the Chebyshev polynomials decompose into Gegenbauers as 
\begin{align}
T_n(x) = \sum_{\substack{\ell = 0\\n-\ell\text{ even}}}^n
\frac{n(\ell+\alpha)(-\alpha)_{\frac{n-\ell}{2}}\Gamma(\frac{n+\ell}{2})}{2\alpha\Gamma(\frac{n-\ell+2}{2})(\alpha+1)_{\frac{n+\ell}{2}}}
\,C_\ell^{(\alpha)}(x)
\equiv 
\sum_{\substack{\ell =0\\ n-\ell \text{ even} }}^n
A_{n\ell}^{(\alpha)}\,
C_\ell^{(\alpha)}(x)\,,
\end{align}
we arrive at the following formula for the normal mode commutator coefficients with $0 \leq \ell \leq n$ and $n-\ell$ even:
\begin{align}
\label{kappanell}
\kappa_{n\ell}
= \frac{2}{n}\,\frac{4\pi^{d/2}}{(d+2\ell-2)\Gamma(\frac{d-2}{2})}
\, A_{n\ell}^{(\frac{d-2}{2})}
= \frac{2\pi^{d/2}(\frac{2-d}{2})_{\frac{n-\ell}{2}}\Gamma(\frac{n+\ell}{2})}{\Gamma(\frac{n-\ell+2}{2})\,\Gamma(\frac{n+\ell+d}{2})}\,.
\end{align}
Since a non-zero value for $\kappa_{n\ell}$ is required in order for a normal mode operator $a_{n\ell j}^\mu$ to contribute to the matrix element on the right-hand side of \eqref{FVform}, we should exclude from the set of allowed values $\mathcal{S}_n^{(d)}$ such values as would produce $\kappa_{n\ell}=0$ rather than interpret such values as being associated to creation operators that commute with their adjoint. For odd $d$, all values of $\ell$ with $0 \leq \ell \leq n$ and $n-\ell$ even are allowed, but for even $d$, we additionally require that $n-\ell < d$. Therefore,
\begin{align}
\label{odddS}
&\text{for }d\text{ odd}:
\hspace{6mm}
\mathcal{S}_n^{(d)}=
\{\ell \in \mathbb{N}_0:\,
0\leq \ell \leq n
\,\land\,
n-\ell \in 2\mathbb{N}_0
\}\,,
\\[2mm]
\label{evendS}
&\text{for }d\text{ even}:
\hspace{5mm}
\mathcal{S}_n^{(d)}=
\{\ell \in \mathbb{N}_0:\,
0\leq \ell \leq n
\,\land\,
n-\ell \in 2\mathbb{N}_0
\,\land\,
n-\ell < d
\}\,.
\end{align}
In the case $d=3$, it can be checked that equation \eqref{kappanell} matches the Fubini-Veneziano construction of Brower and Goddard \cite{Brower:1971nd}. 

In the case $d=4$, $\kappa_{n\ell}$ is zero unless $n=\ell$ or $n=\ell+2$. The two non-zero towers,
\begin{align}
\kappa_{\ell,\ell}\big|_{d=4}=\frac{2\pi^2}{\ell(\ell+1)}\,,
\hspace{15mm}
\kappa_{\ell+2,\ell}\big|_{d=4}=-\frac{2\pi^2}{(\ell+1)(\ell+2)}\,,
\end{align}
match the positive- and negative-metric oscillator towers found in Refs. \cite{Antoniadis:1995dy,Hamada:2003jc}, which studied the quantization of a conformal scalar on $\mathbb{R}\times S^3$. There are more connections to previous literature: the Riegert field of \cite{Hamada:2010cb} has the same mode expansion and oscillator algebra as a single spacelike component of the $d=4$ Fubini-Veneziano operator $Q^\mu$; and Ref. \cite{Fitzpatrick:2011jn} contains the coefficients of a spherical harmonic expansion of a scalar two-point function of dimension $\Delta$ for general $d$. Taking the $\Delta$ derivative of their equation (C.40) with $\lambda=\frac{d-2}{2}$ and setting $\Delta$ to zero so as to convert a power-law correlator to a logarithmic correlator, one recovers the formula \eqref{kappanell} for $\kappa_{n\ell}$.

\subsubsection{Signs of trouble}
\label{subSubSection:Signs}
A complication in string theory that carries over into the BG models arises from the fact that a covariant oscillator commutator as in \eqref{aadgger} must carry the target space metric $\eta^{\mu\nu}$, which is sign indefinite and therefore gives rise to negative-norm ghost states. The compatibility of covariance and unitarity in string theory is a delicate and subtle feat achieved through the Virasoro constraints. For the Brower-Goddard family of brane models, the situation is complicated yet further by an additional \emph{worldvolume sign issue}, owing to the fact that $\kappa_{n\ell}$ is also sign-indefinite. The structure of these signs depends markedly on $d$:
\begin{align}
\label{oddSign}
&\text{for }d\text{ odd}:
\hspace{6mm}
\text{sign}(\kappa_{n\ell})=
\begin{cases}
(-1)^{\frac{n-\ell}{2}}
\hspace{5mm}\text{for }n-\ell<d\,,
\\[2mm]
(-1)^{\frac{d-1}{2}}\hspace{5mm}\text{for }n-\ell>d\,,
\end{cases}
\\[2mm]
\label{evenSign}
&\text{for }d\text{ even}:
\hspace{5mm}
\text{sign}(\kappa_{n\ell})=(-1)^{\frac{n-\ell}{2}}\,.
\end{align}
The worldvolume sign issue is present only for $d>2$. For $d=1$ and $d=2$, $\kappa_{n\ell}$ is always positive for the allowed values of $n$ and $\ell$, which reduces the model down to bosonic string theory as discussed further immediately below.

\subsubsection{Reduction to open and closed string theory}

While the raw Hilbert space described in terms of oscillators $a^\mu_{n\ell j}$ carrying three kinds of subscripts looks somewhat different from the building blocks of the open and closed string spectra, the known string theory spectra (before imposing the Virasoro constraints) are in fact recovered for the values $d=1$ and $d=2$. 

We observe that the number $g(d,\ell)$ of spin-$\ell$ spherical harmonics in $d$ dimensions, as given in equation \eqref{g(d,ell)}, takes on the following simple values at spin zero and spin one:
\begin{align}
g(d,0) = 1\,,
\hspace{10mm}
g(d,1) = d\,.
\end{align}
For $d=1$, all other multiplicities are zero: $g(1,\ell>1)=0$. Since $n$ and $\ell$ are required to have the same parity, this means that for each value of $n$, $\ell$ must be equal to $0$ if $n$ is even and must be equal to $1$ if $n$ is odd, in which cases there is a single allowed value of $j$, while all other cases are disallowed. Since then the values of $\ell$ and $j$ are uniquely determined for every $n$, we can unambiguously rename the $a^\mu_{n\ell j}$ oscillators as $a^\mu_{n}$, in keeping with usual practice in string theory literature.

For $d=2$, the number of spherical harmonics equals two for each spin greater than zero, $g(2,\ell>0)=2$; but it can be checked that $\kappa_{n\ell}$ is zero unless $n=\ell$, as also implied by the allowed values of $\ell$ described in equation \eqref{evendS}; this means that the value of $\ell$ is uniquely determined by $n$ and that for $n=0$ there is one possible value of $j$, while for $n>0$ there are two; we can therefore unambiguously omit the $\ell$ subscript, and the two values of $j$ for $n\geq 1$ can be indicated by writing down two sets of oscillators $a_n$ and $\widetilde{a}_n$, with $a_0 = \widetilde{a}_0$. Hence, we again recover standard string theory nomenclature.

\section{Conformal Generators in the Oscillator Basis}
\label{sec:Conformal}
From the vertex operator-based derivation of the Brower-Goddard amplitude of the previous section, we are now in a position to derive the conformal generators on the worldvolume in the oscillator basis. A method by which this can be achieved is to inspect the action of each conformal Killing vector on $Q^\mu(r,\Omega)$ and then backwards engineer a suitable operator whose commutator with $Q^\mu$ matches the action of the conformal Killing vector.

\subsection{Dilatations}

The conformal Killing vector associated to the dilatation operator $\mathcal{D}$ is the differential operator $r\frac{\partial}{\partial r}$. Hence we can determine the dilatation operator from the relation
\begin{align}
[\mathcal{D},Q^\mu(r,\Omega)]=r\frac{\partial }{\partial r}Q^\mu(r,\Omega)\,.
\end{align}
Since the creation operator $(a_{n\ell j}^\mu)^\dagger$ in equation \eqref{Q-} comes dressed with a scaling factor $r^n$, we see that under the operation $r\frac{\partial}{\partial r}$, the creation operator carries scaling weight $n$:
\begin{align}
\label{DaCommutator}
[\mathcal{D},(a_{n\ell j}^\mu)^\dagger]=n\,(a_{n\ell j}^\mu)^\dagger\,.
\end{align}
Using the normal mode commutator \eqref{aadgger}, we observe that \eqref{DaCommutator} follows if the oscillator part of $\mathcal{D}$, which we identify with a number operator $\widehat{N}$, is given by
\begin{align}
\widehat{N} = 
\sum_{n=1}^\infty
\sum_{\ell \in \mathcal{S}_n^{(d)}}
\sum_{j=1}^{g(d,\ell)}
\frac{n}{\kappa_{n\ell}} a_{n\ell j}^\dagger\cdot a_{n\ell j}\,.
\end{align}
It will be convenient to introduce a set of rescaled normal mode operators that commute canonically up to a sign factor $\sigma_{n\ell}$:
\begin{align}
\label{bbCommutator}
b_{n\ell j}^\mu = \frac{1}{\sqrt{|\kappa_{n\ell}|}}a_{n\ell j}^\mu \,,
\hspace{10mm}
[b_{n\ell j}^\mu,(b_{n'\ell' j'}^\nu)^\dagger]
=\,&
\sigma_{n\ell}\,
\eta^{\mu\nu}
\delta_{nn'}
\delta_{\ell\ell'}
\delta_{jj'}\,,
\hspace{10mm}
\sigma_{n\ell} \equiv \text{sign}(\kappa_{n\ell})\,.
\end{align}
The explicit values of $\sigma_{n\ell}$ depending on $d$, $n$, and $\ell$ were listed in \eqref{oddSign} and \eqref{evenSign}. The zero mode contribution to the Hamiltonian is a term  $P^2$, as follows from the observation that
\begin{align}
r\frac{\partial }{\partial r}Q_0^\mu(r)= -2iP^\mu=[P^2,Q_0^\mu(r)]\,.
\end{align}
We thereby arrive at a $\mathcal{D}$ given up to a choice of an additive constant by
\begin{align}
\mathcal{D} = P^2 +\widehat{N} = P^2+ 
\sum_{n=1}^\infty
\sum_{\ell \in \mathcal{S}_n^{(d)}}
\sum_{j=1}^{g(d,\ell)}
n\,\sigma_{n\ell}\, b_{n\ell j}^\dagger\cdot b_{n\ell j}
\,.
\end{align}
Note that in spite of the sign factors $\sigma_{n\ell}$ in the number operator $\widehat{N}$, the eigenvalues of $\widehat{N}$ are never negative but are valued over $\mathbb{N}_0$ since the sign factors are cancelled by the self-same factors appearing in the commutator \eqref{bbCommutator} for the $b_{n\ell j}^\mu$ oscillators.

\subsection{Rotations}
Matching the rotation operator $\mathcal{M}_{ab}$ to the associated conformal Killing vector produces the relation
\begin{align}
[M_{ab},Q^\mu]=-(x_a\partial_b-x_b\partial_a)Q^\mu\,.
\end{align}
To better understand the right-hand side, we first note that 
\begin{align}
(x_a\partial_b-x_b\partial_a) \frac{1}{r^n}Y_{\ell j}(\Omega)
=\frac{1}{r^n}\big(\Omega_a \frac{\partial}{\partial\Omega_b}-\Omega_b \frac{\partial}{\partial\Omega_a}\big)Y_{\ell j}(\Omega)\,.
\end{align}
Since the differential operator acting on the spherical harmonic does not change its spin $\ell$, we can perform a decomposition into same-spin spherical harmonics: 
\begin{align}
(x_a\partial_b-x_b\partial_a) \frac{1}{r^n}Y_{\ell j}(\Omega)
=\frac{1}{r^n}\,
\sum_{j'=1}^{g(d,\ell)}(J_{ab})_{jj'}\,Y_{\ell j'}(\Omega)\,,
\end{align}
where the coefficients $(J_{ab})_{jj'}$, via the orthogonality relation
\begin{align}
\int_{S^{d-1}}d\Omega\,Y^\ast_{\ell j'}(\Omega)\,Y_{\ell j}(\Omega)
=\delta_{j,j'}\,,
\end{align}
are determined from the following equation:
\begin{align}
(J_{ab})_{jj'}
=\int_{S^{d-1}}d\Omega\,Y^\ast_{\ell j'}(\Omega)
\big(\Omega_a \frac{\partial}{\partial\Omega_b}-\Omega_b \frac{\partial}{\partial\Omega_a}\big)
Y_{\ell j}(\Omega)\,.
\end{align}
To match the action of the conformal Killing vector on the spherical harmonics with a commutator that acts on the normal mode operators, we therefore see that the rotation generator must be given as
\begin{align}
M_{ab} = \sum_{n=1}^\infty \sum_{\ell \in \mathcal{S}_n^{(d)}}
\sum_{j,j'=1}^{g(d,\ell)}
\sigma_{n\ell}\,
(J_{ab})_{jj'}
\,(b_{n\ell j'})^\dagger \cdot b_{n\ell j}\,.
\end{align}

\subsection{Translations}

To determine the generator $L_a^+$ of translations, we must solve for the operator that produces the commutator
\begin{align}
[L_a^+,Q^\mu]
=\partial_a Q^\mu\,.
\end{align}
As a first step we identify the zero mode piece by considering the action of the conformal Killing vector on the $Q_0^\mu$ piece of $Q^\mu$:
\begin{align}
\label{partialaQ}
\partial_a Q_0^\mu
= -\frac{2iP^\mu}{r}\Omega_a\,.
\end{align}
In the Cartesian basis indicated by the subscript $a$ (related by a unitary transformation to the familiar spherical harmonics for $d=3$), the vector $\Omega_a$ on the unit sphere is equal to a spin-one spherical harmonic up to a rescaling:
\begin{align}
Y_{1a}(\Omega)=\sqrt{\frac{\Gamma(\frac{d+2}{2})}{\pi^{d/2}}}\,\Omega_a\,.
\end{align}
Since then the right-hand side of \eqref{partialaQ} is given by the momentum operator times a spin-one spherical harmonic, we see that in order for the $[L_a^+,Q_+^\mu]$ commutator to reproduce the same term, $L_a^+$ must contain a term given by the product of the momentum generator and a spin-one normal mode operator. More precisely,
\begin{align}
L_a^+ \ni \frac{2}{\kappa_{11}}\sqrt{\frac{\pi^{d/2}}{\Gamma(\frac{d+2}{2})}}\,P\cdot(a_{11a})^\dagger
=
2\sqrt{\frac{\pi^{d/2}}{\Gamma(\frac{d+2}{2})\,\kappa_{11}}}\,P\cdot(b_{11a})^\dagger
=\sqrt{2}\,P\cdot(b_{11a})^\dagger\,.
\end{align}
To determine the remaining terms in $L_a^+$, we need to work out how the Cartesian derivative operator acts on $Q_+^\mu$ in the spherical basis. To this end, we define the following coefficients:
\begin{align}
\label{Cpm}
(C^{\pm}
_{a\ell})_{jj'}
=\int_{S^{d-1}}
d\Omega\,
Y^\ast_{\ell\pm 1,j'}(\Omega)
\,\Omega_a \,
Y_{\ell j}(\Omega)\,.
\end{align}
In terms of these coefficients, the derivative operator acts on the terms in $Q_+^\mu$ according to the following identity, derived in Appendix \ref{appendix:Harmonics},
\begin{align}
\label{idToDerive}
\partial_a(r^{-n}Y_{\ell j})
=\,&
r^{-n-1}\Big[
-(n+\ell)\sum_{j'}(C^+_{a\ell})_{jj'}\,Y_{\ell+1,j'}
+(d+\ell-n-2)\sum_{j'}(C^-_{a\ell})_{jj'}\,Y_{\ell-1,j'}\Big]\,.
\end{align}
Requiring the $[L_a^+,Q^\mu_+]$ commutator to match this derivative operator, and including the zero mode piece already determined, we find that the translation generator is given by
\begin{align}
L_a^+ = \frac{2}{\kappa_{11}}\sqrt{\frac{\pi^{d/2}}{\Gamma(\frac{d+2}{2})}}\,P\cdot(a_{11a})^\dagger
&+\sum_{n=1}^\infty
\sum_{\ell \in \mathcal{S}_n^{(d)}}
\sum_{j=1}^{g(d,\ell)}
\sum_{j'=1}^{g(d,\ell+1)}
\frac{n+\ell}{\kappa_{n+1,\ell+1}}\,
(C_{a\ell}^+)_{jj'}
\,
(a_{n+1,\ell+1,j'})^\dagger\cdot a_{n\ell j}
\label{La+ina}
\\ \nonumber
&+\sum_{n=1}^\infty
\sum_{\substack{\ell \in \mathcal{S}_n^{(d)}, \\
\ell-1\in\mathcal{S}^{(d)}_{n+1} } }
\sum_{j=1}^{g(d,\ell)}
\sum_{j'=1}^{g(d,\ell-1)}
\frac{n-\ell-d+2}{\kappa_{n+1,\ell-1}}\,
(C_{a\ell}^-)_{jj'}
\,
(a_{n+1,\ell-1,j'})^\dagger\cdot a_{n\ell j}\,.
\end{align}
To rewrite this equation in terms of the rescaled $b_{n\ell j}$ operators, we use the following two identities, which follow directly from \eqref{kappanell},
\begin{align}
\label{kappaRatios}
\frac{\kappa_{n\ell}}{\kappa_{n+1,\ell+1}}
=\frac{n+\ell+d}{n+\ell}\,,
\hspace{10mm}
\frac{\kappa_{n\ell}}{\kappa_{n+1,\ell-1}}
=\frac{n-\ell+2}{n-\ell-d+2}\,.
\end{align}
Moreover, we observe that the sign of the $C^+$ prefactor is sign$(\kappa_{n+1,\ell+1})$, which by \eqref{kappaRatios} equals sign$(\kappa_{n,\ell})=\sigma_{n\ell}$, and that the sign of the $C^-$ term is sign($\frac{n-\ell-d+2}{\kappa_{n+1,\ell-1}}$), which by \eqref{kappaRatios} also equals sign$(\kappa_{n\ell})=\sigma_{n\ell}$. Hence we obtain the formula
\begin{align}
\label{La+}
L_a^+ = \sqrt{2}\,P\cdot(b_{11a})^\dagger
+
&\sum_{n=1}^\infty
\sum_{\ell \in \mathcal{S}_n^{(d)}}
\sum_{j=1}^{g(d,\ell)}
\sum_{j'=1}^{g(d,\ell+1)}
\sigma_{n\ell}
\sqrt{(n+\ell)(n+\ell+d)}
\,(C_{a\ell}^{+})_{jj'}\,
(b_{n+1,\ell+1,j'})^\dagger\cdot b_{n\ell j}
\\  \nonumber
+&
\sum_{n=1}^\infty
\sum_{\substack{\ell \in \mathcal{S}_n^{(d)}, \\
\ell-1\in\mathcal{S}^{(d)}_{n+1} } }
\sum_{j=1}^{g(d,\ell)}
\sum_{j'=1}^{g(d,\ell-1)}
\sigma_{n\ell}
\sqrt{(n-\ell+2)|n-\ell-d+2|}
\,(C_{a\ell}^{-})_{jj'}\,
(b_{n+1,\ell-1,j'})^\dagger\cdot b_{n\ell j}
\,.
\end{align}

\subsection{Special conformal transformations}

A quick means of determining the generator of special conformal transformations in the spherical normal mode basis is to identify the generator with the radial adjoint of the translation generator: 
\begin{align}
L_a^- = (L_a^+)^\dagger
\end{align}
Here the $a$ index indicates the Cartesian basis. In the magnetic $m$ basis, there is an extra sign factor, as described below in equation \eqref{malphasign}. From \eqref{La+} we then immediately obtain the identity
\begin{align}
L_a^- = \sqrt{2}\,P\cdot b_{11a}
&+\sum_{n=1}^\infty
\sum_{\ell \in \mathcal{S}_n^{(d)}}
\sum_{j=1}^{g(d,\ell)}
\sum_{j'=1}^{g(d,\ell+1)}
\sigma_{n\ell}
\sqrt{(n+\ell)(n+\ell+d)}
\,(C_{a\ell}^{+})_{jj'}^\ast\,
(b_{n\ell j})^\dagger \cdot b_{n+1,\ell+1,j'} 
\\ \nonumber
&+
\sum_{n=1}^\infty
\sum_{\substack{\ell \in \mathcal{S}_n^{(d)}, \\
\ell-1\in\mathcal{S}^{(d)}_{n+1} } }
\sum_{j=1}^{g(d,\ell)}
\sum_{j'=1}^{g(d,\ell-1)}
\sigma_{n\ell}
\sqrt{(n-\ell+2)|n-\ell-d+2|}
\,(C_{a\ell}^{-})_{jj'}^\ast\,
(b_{n\ell j})^\dagger \cdot 
b_{n+1,\ell-1,j'}
\,.
\end{align}
Consistency of the present formalism requires that the commutator of this operator match the action of the conformal Killing vector associated to special conformal transformations:
\begin{align}
[L_a^-,Q^\mu(x)]
=(2x_ax_b\partial_b-x^2\partial_a)Q^\mu(x)
\end{align}
It can be verified that this consistency requirement is indeed satisfied through the use of the identity
\begin{align}
\label{idToProve2}
(2x_a x\cdot \partial - x^2 \partial_a)(r^{-n}Y_{\ell j})
=r^{-n+1}\bigg[
(\ell-n)\sum_{j'}(C_{a\ell}^+)_{jj'}\,Y_{\ell+1,j'}
-(d+n+\ell-2)\sum_{j'}(C_{a\ell}^-)_{jj'}\,Y_{\ell-1,j'}
\bigg]\,,
\end{align}
which is also derived in Appendix \ref{appendix:Harmonics}.

\subsection{Realization of the conformal algebra}
\label{subsec:Realization}
Since the conformal generators derived in this section by construction match the action of the corresponding Killing vectors and annihilate the vacuum, it follows automatically that they too satisfy the conformal algebra:
\begin{align}
\nonumber
&[\mathcal{D},M_{ab}]=0\,,
\\[1mm] \nonumber
&[\mathcal{D},L_a^\pm]=\pm L_a^\pm\,,
\\[1mm] \nonumber
&[M_{ab},M_{cd}]=
\delta_{bc}M_{ad}
-\delta_{ac}M_{bd}
-\delta_{bd}M_{ac}
+\delta_{ad}M_{bc}\,,
\\[1mm]
&[M_{ab},L_c^\pm]=\delta_{bc}L_a^\pm-\delta_{ac}L_b^\pm\,,
\\[1mm] \nonumber
&[L_a^+,L_b^+]=0\,,
\\[1mm] \nonumber
&[L_a^-,L_b^-]=0\,,
\\[1mm] \nonumber
&[L_a^-,L_b^+]=
2\delta_{ab}\mathcal{D}-2M_{ab}\,.
\end{align}
As a check, one can also verify these relations explicitly from the formulas for the generators in terms of the normal modes and the normal mode commutator relations.

In the special case $d=1$, these finite conformal generators reduce to (linear combinations of) $L_0$, $L_{-1}$, and $L_1$, while for $d=2$ they reduce to the left-and-right-moving copies of these three Virasoro generators. These generators close on themselves and provide a sub-algebra where the central charge is absent. Importantly, they do not suffice on their own to remove all ghosts from the raw spectrum. Nor do the finite conformal generators accomplish this feat for $d>2$.

While the conformal group is finite-dimensional for $d>2$, there do exist infinite extensions of the conformal algebra, such as the multi-dimensional Virasoro algebra \cite{larsson1989multi} and the higher-spin algebras \cite{Eastwood:2002su}; additionally, there exist the extensions in the form of $A_\infty$, $L_\infty$, and $W_\infty$ algebras \cite{stasheff1963homotopy,Pope:1989sr,Sharapov:2018kjz}. However, it is by no means clear how, if at all, any of these extensions might serve to remove all negative norms from the BG model. The approach we shall adopt in this paper is to use the finite conformal generators to guide us in identifying a DDF sector that is manifestly ghost free in a fixed Lorentz frame, and then we investigate covariance from the vantage point of a positive sector, as in lightcone quantization, rather than investigating positivity within a manifestly covariant formulation.

\section{Spectrum of the $d=3$ Brower-Goddard model}
\label{sec:d3}

In this section we study the BG model for the specific case $d=3$. Let us switch basis from the Cartesian basis of the previous section and instead adopt the magnetic basis, which is a more standard convention in this setting. The lowering operators are then related to the raising operators via the formula
\begin{align}
\label{malphasign}
L_\alpha^- = (-1)^{\alpha+1}(L_{-\alpha}^+)^\dagger\,.
\end{align}
If we define a coefficient function given by
\begin{align}
F_\alpha(n,\ell,m)
\equiv \sqrt{\frac
{|(n+\ell)(n+\ell+3)|(\ell+m+1)_{1+\alpha}(\ell-m+1)_{1-\alpha}}
{2^{|\alpha|}(2\ell+1)(2\ell+3)}}\,,
\end{align}
we can write down an explicit formula for the raising operators, valid for all values $\alpha\in\{-1,0,1\}$,
\begin{align}
L_\alpha^+ =\sqrt{2}P\cdot b_{11\alpha}^\dagger
+
&
\sum_{n=1}^\infty
\sum_{\substack{0\leq \ell \leq n \\ n-\ell \text{ even}}}
\sum_{m=-\ell}^\ell
\sigma_{n\ell}\,
F_\alpha(n,\ell,m)\,(b_{n+1,\ell+1,m+\alpha})^\dagger\cdot b_{n\ell m}
\\ \nonumber
+&
(-1)^\alpha
\sum_{n=1}^\infty
\sum_{\substack{1\leq \ell \leq n \\ n-\ell \text{ even}}}
\sum_{m=1-\ell-\alpha}^{\ell-1-\alpha}
\sigma_{n\ell}\,
 F_\alpha(n,-\ell-1,m)\,(b_{n+1,\ell-1,m+\alpha})^\dagger
\cdot b_{n\ell m}\,.
\end{align}
In terms of the angular momentum matrix elements, the rotation generators are meanwhile given via Clebsch-Gordan coefficients as
\begin{align}
M_\alpha = \sum_{n=1}^\infty\sum_{\substack{0\leq \ell \leq n\\
n-\ell \text{ even}}}
\sigma_{n\ell}
\sum_{m,m' = -\ell}^\ell
\left<\ell m'| J_\alpha | \ell m \right> b_{n\ell m'}^\dagger \cdot b_{n\ell m}\,.
\end{align}
Finally there is the dilatation operator, which furnishes us with the Hamiltonian under radial quantization. Our method of obtaining conformal generators from Killing vectors acting on the Fubini-Veneziano operator is insensitive to any additive constant. In the case of the Hamiltonian, we will fix that constant by matching the ground state with the leading pole of the BG amplitude at $s=-3$ and so write
\begin{align}
\label{H}
H = P^2+ 
\sum_{n=1}^\infty
\sum_{\substack{0 \leq \ell \leq n\\ n-\ell \text{ even}}}
\sum_{m=-\ell}^\ell
n\,\sigma_{n\ell}\, b_{n\ell m}^\dagger\cdot b_{n\ell m}-3
\equiv P^2 +\widehat{N} -3
\,.
\end{align}
Note that in spite of the sign factors $\sigma_{n\ell}$ in the number operator $\widehat{N}$, the eigenvalues of $\widehat{N}$ are never negative but are valued over the natural numbers $\mathbb{N}_0$ since the sign factors are cancelled by the self-same factors appearing in the commutator for the $b_{n\ell m}^\mu$ oscillators:
\begin{align}
\label{bbmCommutator}
[b_{n\ell m}^\mu,(b_{n'\ell' m'}^\nu)^\dagger]
=\,&
\sigma_{n\ell}\,
\eta^{\mu\nu}\,
\delta_{nn'}\,
\delta_{\ell\ell'}\,
\delta_{mm'}\,.
\end{align}
The Hamiltonian and number operator $\widehat{N}$ introduce a grading of the entire raw Hilbert space, according to which the states with the lowest four eigenvalues of the number operator are
\begin{align}
N = 0:\hspace{5mm}
&\ket{0;\vec{k}} 
\hspace{5mm}\text{(1 state)}\,,
\\[4mm]
N = 1:\hspace{5mm}
&(b^\mu_{11m})^\dagger \ket{0;\vec{k}} 
\hspace{5mm}\text{($3D$ states)}\,,
\\[4mm]
N = 2:\hspace{5mm}
&(b^\mu_{2\ell m})^\dagger\ket{0;\vec{k}} 
\hspace{5mm}\text{($6D$ states)}\,,
\\ \nonumber
&(b^\mu_{11m})^\dagger(b^\nu_{11m'})^\dagger\ket{0;\vec{k}} 
\hspace{5mm}\text{($\frac{3D(3D+1)}{2}$ states)}\,,
\\[4mm]
N = 3:\hspace{5mm}
&(b^\mu_{3\ell m})^\dagger\ket{0;\vec{k}}
\hspace{5mm}\text{($10D$ states)}\,,
\\ \nonumber
&(b^\mu_{2\ell m})^\dagger(b^\nu_{11m'})^\dagger\ket{0;\vec{k}}
\hspace{5mm}\text{($18D^2$ states)}\,,
\\ \nonumber
&
(b^\mu_{11m})^\dagger(b^\nu_{11m'})^\dagger(b^\sigma_{11m''})^\dagger\ket{0;\vec{k}}
\hspace{5mm}\text{($\frac{3D(3D+1)(3D+2)}{6}$ states)}\,.
\end{align}
It is a simple exercise to write down a generator that counts the number of states with each eigenvalue:
\begin{align}
\prod_{n=1}^\infty
\frac{1}{(1-x^n)^{D(n+1)(n+2)/2}}
=
1 &+ 3 D x + \frac{3}{2}D(3D+5) x^2 + \frac{1}{2} D(9 D^2+45D+22) x^3
\\ \nonumber
&+ 
\frac{3}{8} D(9D^3+90D^2+163D+50)  x^4+...\,.
\end{align}
The states counted so far are the raw Hilbert space, before imposing any kinds of constraints. Because of the sign-indefinite commutator \eqref{bbmCommutator} for the $b_{n\ell m}^\mu$ oscillators, this unconstrained Hilbert space is rife with ghosts. The same issue plagued early attempts to understand the Hilbert space underlying the Veneziano amplitude until Virasoro discovered the precise criteria that eliminate negative-norm states \cite{Virasoro:1969zu}. This paper will not uncover well-posed criteria for excising ghosts from the unconstrained $d=3$ Hilbert space and formulating a unitary underlying theory. Instead, in this section we will confine ourselves to identifying a manifestly positive sector within the raw Hilbert space and showing how at massive levels, this sector passes one set of non-trivial (but not exhaustive) constraints required by Lorentz covariance.

\subsection{Proto-DDF Operators}
\label{sec:ProtoDDF}
In string theory, a means of mapping the constrained covariant spectrum to the lightcone spectrum is offered by the Del Giudice-Di Vecchia-Fubini (DDF) operators \cite{DelGiudice:1971yjh}: a set of $D-2$ semi-infinite towers of operators that commute with the Virasoro constraints and that satisfy the positive algebra of decoupled harmonic oscillators in a suitably chosen Lorentz frame. These two conditions ensure that the DDF operators furnish a spectrum-generating algebra. Since they commute with the Virasoro constraints and these constraints annihilate the vacuum, any state generated by acting on the vacuum with DDF operators too satisfies the constraints. And since DDF operators obey strictly positive harmonic oscillator commutation relations, ghosts are absent from the DDF sector.
\\[2mm]
In this section we take steps towards constructing a $d=3$ analog of DDF operators. As a first step, we introduce auxiliary vectors $p_0^\mu$ and $k_0^\mu$ given by
\begin{align}
p_0^\mu=(1,0,...,0,2)\,,
\hspace{15mm}
k_0^\mu=(1,0,...,0,1)\,,
\end{align}
from which it follows that
\begin{align}
p_0^2=3\,,
\hspace{10mm} 
k_0^2 =0\,,
\hspace{10mm}
p_0\cdot k_0 =1\,.
\end{align}
Following the terminology of Green-Schwarz-Witten \cite[Sec. 2.3.2]{GSW:vol1}, we use the term \emph{allowed states} to refer to states with momentum $p_A^\mu$ given for some $N\in\mathbb{N}_0$ by
\begin{align}
\label{allowedMomenta}
p_A^\mu = p_0^\mu - \frac{1}{2}N k_0^\mu\,,
\end{align}
and we note that any state with non-zero on-shell momentum can be reached from an allowed state via a Lorentz transformation. The integrality condition on $N$ ensures that the allowed states are on shell: $p_A^2 = 3-N$.
\\[4mm]
A suitable definition of DDF operators should require them to commute with all the conformal constraints within the sector of allowed states. We find it convenient however to deal with the rotational constraints separately. Our approach then is to first build up `proto-DDF operators' $c_{\ell m}^j$ that commute with the lowering constraints $L_\alpha^-$ with $\alpha\in\{-1,0,1\}$. Subsequently, DDF-type operators can be obtained from worldvolume singlets linear combinations of products of $c_{\ell m}^j$ operators. For the case $d=2$ of closed string theory, there is a single rotational constraint, which imposes the level-matching condition; thus the present separation between proto-DDF and DDF states is the $d=3$ analog of considering the closed string spectrum before and after imposing level-matching.
\\[2mm]
Our requirements then for the proto-DDF operators $c_{\ell m}^j$ are that they satisfy the conditions: 
\begin{align}
\label{DDFcond1}
&\bra{p_A}[L_\alpha^-,(c_{\ell m}^{j})^\dagger]\ket{p_{A'}}
=0\,,
\\
\label{DDFcond2}
&\bra{p_A}[c_{\ell m}^j,(c_{\ell'm'}^{j'})^\dagger]\ket{p_{A'}}
=
\delta_{\ell'\ell}\,\delta_{m'm}\,\delta^{jj'}\,
\left<p_A|p_{A'}\right>\,,
\end{align}
where $\ket{p_A}$ is any state in the proto-DDF sector. This sector is the span of states generated from an allowed-momentum vacuum state by acting with proto-DDF operators, i.e. any state of the form $(c_{\ell_1 m_1}^{j_1})^\dagger...(c_{\ell_p m_p}^{j_p})^\dagger\ket{0;p_A}$ for $p\in \mathbb{N}_0$. 
\\[4mm]
To construct a set of operators with the desired properties \eqref{DDFcond1} and \eqref{DDFcond2}, we first introduce a set of $D-2$ transverse vectors $(\epsilon^j)^\mu$ with $j\in \{1,...,D-2\}$ defined as
\begin{align}
(\epsilon^j)^\mu = (0,...,0,\underbrace{1}_{j^\text{th}\text{ spatial entry}},0,...,0)\,.
\end{align}
Using the transverse unit vectors and the positive normal mode operators, we define transverse and longitudinal operators given by
\begin{align}
\label{TandU}
T^j_{\ell m} = \epsilon^j\cdot b_{\ell\ell m}\,,
\hspace{20mm}
U_{\ell m} = k_0\cdot b_{\ell\ell m}\,.
\end{align}
These two types of operators will be our building blocks for constructing DDF-type operators. From the commutator relations \eqref{bbmCommutator} and the identities $k_0^2=0=\epsilon^j\cdot k_0$ and $\epsilon^j\cdot \epsilon^{j'}=\delta^{jj'}$, it follows that
\begin{align}
\label{eq:TUcom}
[T_{\ell m}^j,(T_{\ell' m'}^{j'})^\dagger]
=\delta^{jj'}\,\delta_{\ell'\ell}\,\delta_{m'm}\,,
\hspace{20mm}
[T_{\ell m}^j,(U_{\ell' m'})^\dagger]
=
[U_{\ell m},(T_{\ell' m'}^j)^\dagger]
=
[U_{\ell m},(U_{\ell' m'})^\dagger]
=0\,.
\end{align}
To describe the general construction of proto-DDF operators, it will be helpful to introduce some new notation. First we introduce an extra sign factor that merely serves to uniformize the overall sign of the lowering operators:
\begin{align}
\label{Lrescaled}
\mathcal{L}_\alpha^- = -(-1)^\alpha L_\alpha^-\,.
\end{align}
Secondly we introduce a short-hand for the $\ell$- and $m$-dependent coefficients in the lowering operators:
\begin{align}
\mathcal{L}_\alpha^-
\ni\sqrt{2}P\cdot b_{1,1,-\alpha}
+\sum_{\ell=2}^\infty \sum_{m=-\ell}^\ell
f_\alpha(\ell,m)\,(b_{\ell-1,\ell-1,m+\alpha})^\dagger \cdot b_{\ell\ell m}\,,
\end{align}
with the coefficient functions given by
\begin{align}
\label{falpha}
f_\alpha(\ell,m)
\equiv \sqrt{\frac{2\ell-2}{2\ell-1}
\binom{\ell-m}{1+\alpha}
\binom{\ell+m}{1-\alpha}
}
\,.
\end{align}
The transverse and longitudinal operators then have the following commutators with the lowering operators on the states with allowed momenta (so that $p_A\cdot k_0 = 1$ and $p_A\cdot \epsilon^j=0$):
\begin{align}
\label{LTUcommutators}
[\mathcal{L}_\alpha^-,(T_{\ell m}^j)^\dagger]
=
f_\alpha(\ell,m)\, (T_{\ell-1, m+\alpha}^j)^\dagger\,,
\hspace{10mm}
[\mathcal{L}_\alpha^-,(U_{\ell m})^\dagger]
=
f_\alpha(\ell,m)\,(U_{\ell-1,m+\alpha})^\dagger
+\sqrt{2}\,\delta_{\ell,1}\,\delta_{m,-\alpha}\,.
\end{align}
Using these commutator relations, one can demonstrate recursively that operators with the desired properties \eqref{DDFcond1} and \eqref{DDFcond2} are given by
\begin{align}
\label{cAnsatz}
(c_{LM}^j)^\dagger
=(T_{LM}^j)^\dagger
+\sum_{k=1}^{L-1}\sum_{\alpha=\text{max}(-k,M-L+k)}^{\text{min}(k,M+L-k)}
C_{LM}^{k\alpha}\,
(T_{L-k,M-\alpha}^j)^\dagger \,
(U_{k,\alpha})^\dagger\,,
\end{align}
where the requisite prefactors $C_{LM}^{k\alpha}$ are given by
\begin{align}
\label{Cformula}
C_{LM}^{k\alpha}
\equiv
(-1)^k\,
\sqrt{
\frac{
(L-1)!\,(2k-1)!!\,(2L-2k-1)!!\,(L-M)!\,(L+M)!
}{
(L-k-1)!\,(k-1)!\,(2L-1)!!\,(L-k-M+\alpha)!\,(L-k+M-\alpha)!\,(k-\alpha)!\,(k+\alpha)!
}
}
\,.
\end{align}
The recursive steps of this construction are spelled out in Appendix \ref{appendix:DDF3d}. The complicated-looking summation range for $\alpha$ in \eqref{cAnsatz} simply stipulates that one should sum over all values of $\alpha$ such that $(T_{L-k,M-\alpha}^j)^\dagger$ and $
(U_{k,\alpha})^\dagger$ both carry valid magnetic quantum numbers, meaning that $L-k \geq |M-\alpha|$ and $k\geq |\alpha|$.

From the definition \eqref{cAnsatz} of the operators $(c_{LM}^j)^\dagger$, it follows that they obey the following commutation relations with the conformal lowering operators:
\begin{align}
&\ell=1:\hspace{5mm}
[L_\alpha^-,(c_{1m}^i)^\dagger]
=-(-1)^\alpha\,\sqrt{2}\,
(P\cdot \epsilon^i)\,\delta_{m,-\alpha}\,,
\nonumber \\[-1.5mm]
\label{cLcommutators}
\\[-1.5mm] \nonumber
&\ell>1:\hspace{5mm}
[L_\alpha^-,(c_{\ell m}^i)^\dagger]
=-(-1)^\alpha f_\alpha(\ell,m)
\Big[
(1-k_0\cdot P)\,(T_{\ell-1,m+\alpha}^i)^\dagger
-(-1)^\ell\,
(P\cdot \epsilon^i)\,
(U_{\ell-1,m+\alpha})^\dagger
\Big]\,.
\end{align}
For momenta restricted to the allowed values \eqref{allowedMomenta}, $P\cdot \epsilon^i=0$ and $k_0\cdot P=1$ so that the right-hand side of \eqref{cLcommutators} vanishes. Hence condition \eqref{DDFcond1} is satisfied.

The second DDF condition \eqref{DDFcond2} can also be seen to be satisfied. For through the use of the commutators \eqref{eq:TUcom}, one can see that on taking allowed state brackets of operators \eqref{cAnsatz}, all terms carrying $(U_{k,\alpha})^\dagger$ vanish by virtue of the vanishing $[U,U^\dagger]$, $[T,U^\dagger]$, and $[U,T^\dagger]$ commutators, while the $(T_{LM}^j)^\dagger$ term generates the Kronecker delta functions in consequence of the structure of the $[T,T^\dagger]$ commutator.

As the commutator in \eqref{DDFcond2} is non-negative, the sign issues raised in Sub-subsection \ref{subSubSection:Signs} are absent in the DDF sector. The spacetime sign issue is absent because, as in string theory, the DDF superscripts only run over $D-2$ spatial directions. The worldvolume sign issue is absent because the proto-DDF operators are built only from top-level oscillators $b_{n\ell m}^\mu$ with $n=\ell$, and the commutator sign factor $\sigma_{n\ell}$ is strictly positive for $n=\ell$.

\subsection{Dressed DDF operators and weak commutation}

The proto-DDF construction given in the previous subsection produces operators that satisfy the desired equations \eqref{DDFcond1} and \eqref{DDFcond2}, but they suffer from a deficiency that will be remedied in this subsection. For the operators $c_{\ell m}^j$ do not preserve the mass-shell condition. The Hamiltonian under radial quantization given in \eqref{H} equals the dilatation operator up to a constant shift, and the associated conformal constraint is the on-shell condition 
\begin{align}
\label{PNonshell}
P^2 = 3-\widehat{N}\,,
\end{align}
where for states generated by $(c_{\ell m}^j)^\dagger$ operators, the number operator $\widehat{N}$ acts as 
\begin{align}
\hat{N}\,
(c_{\ell_1 m_1}^{j_1})^\dagger\,
(c_{\ell_2 m_2}^{j_2})^\dagger\,
...
\ket{0;\vec{k}}
=
(\ell_1+\ell_2+...)\,(c_{\ell_1 m_1}^{j_1})^\dagger\,
(c_{\ell_2 m_2}^{j_2})^\dagger\,
...
\ket{0;\vec{k}}\,.
\end{align}
Therefore, given an on-shell state for which the momentum is matched with the level number $\widehat{N}$ to satisfy \eqref{PNonshell}, acting on that state with the operator $(c_{\ell m}^j)^\dagger$ produces a state that is off shell since $(c_{\ell m}^j)^\dagger$ changes the $\widehat{N}$ eigenvalue without altering the momentum. Phrased differently, the operators $(c_{\ell m}^j)^\dagger$ fail to commute with the Hamiltonian:
\begin{align}
[H,(c_{\ell m}^j)^\dagger]=\ell\,(c_{\ell m}^j)^\dagger
\,.
\end{align}
But this issue admits a simple resolution that is entirely analogous to how DDF operators in string theory preserve the mass-shell condition: We define \emph{dressed} proto-DDF operators $(A_{\ell m}^i)^\dagger$ given by
\begin{align}
(A_{\ell m}^i)^\dagger= \exp\big[-\frac{i}{2} \,\ell\, k_0\cdot q\big]\,(c_{\ell m}^i)^\dagger\,,
\end{align}
where $q^\mu$ is the position operator introduced in Section \ref{sec:Derivation}. For these dressed operators, the commutator with the Hamiltonian equals
\begin{align}
[H,(A_{\ell m}^i)^\dagger]=\ell\,(1-k_0\cdot P)\,(A_{\ell m}^i)^\dagger\,.
\end{align}
For allowed momenta $p_A$, we have that $k_0\cdot p_A=1$, and so the dressed operators retain the on-shell condition. There is however a price to be paid for this dressing of the operators. For while the commutator relations \eqref{cLcommutators} imply that, within the space of allowed momenta, the commutator of $L_\alpha^-$ and $(c_{\ell m}^i)^\dagger$ vanishes as an operator identity, the commutator of $L_\alpha^-$ and $(A_{\ell m}^i)^\dagger$ does not vanish in this space:
\begin{align}
[L_\alpha^-,(A_{LM}^i)^\dagger]
= (-1)^\alpha \frac{L}{\sqrt{2}}(A_{LM}^i)^\dagger U_{1,-\alpha}\,.
\end{align}
But because of the vanishing of allowed-space $[U,U^\dagger]$ commutators by \eqref{eq:TUcom}, it remains true that the $L_\alpha^-$ and $(A_{LM}^i)^\dagger$ commutator vanishes inside allowed-state brackets:
\begin{align}
&\bra{p_A}[L_\alpha^-,(A_{\ell m}^{j})^\dagger]\ket{p_{A'}}
=0\,.
\end{align}
We can perhaps describe the situation by saying that the dressed operators $(A_{\ell m}^j)^\dagger$ commute with $L_\alpha^-$ only weakly, whereas the undressed operators commute strongly. In the same parlance, the canonical commutation condition \eqref{DDFcond2} for DDF operators is realized only weakly for both dressed and undressed operators. For example,
\begin{align}
[c_{11}^i,(c_{22}^j)^\dagger]=-\sqrt{2}\delta^{ij}(U_{11})^\dagger\,,
\hspace{10mm}
[A_{11}^i,(A_{22}^j)^\dagger]=-\sqrt{2}\delta^{ij}\,
e^{-ik_0\cdot q/2}
\,(U_{11})^\dagger\,.
\end{align}
In contrast, for the $d=1$ case of open string theory, the DDF operators commute strongly with the Virasoro constraints and strongly realize the commutation relations of decoupled harmonic oscillators. For the $d=2$ case of closed string theory, however, the level-matched DDF operators also commute strongly with the Virasoro constraints, but they do not realize the harmonic oscillator commutation relations.

\subsection{Recombination in the DDF Sector}
\label{subSec:Recombination}

\begin{figure}
\centering
\begin{align*}
\begin{matrix}\text{
\scalebox{0.75}{
\begin{tikzpicture}[x=1cm,y=1cm]
\draw [gray,fill=gray,top color=lightgray1,bottom color=colorCustom] (0,0) ellipse (1cm and 0.4cm);
\draw [white,fill=white] (0,0) ellipse (0.94cm and 0.34cm);
\draw [lightgray1,very thick,-Stealth](0,0.37) -- (-0.17,0.37);
\draw [red,thick,-Stealth](0,0) -- (0,1);
\draw [colorCustom,very thick,-Stealth](0.15,-0.37) -- (0.16,-0.37);
\draw [red,fill=red] (0,0) ellipse (0.03cm and 0.01cm);
\end{tikzpicture}}}
\end{matrix}
\hspace{2mm}+
\begin{matrix}\text{
\scalebox{0.75}{
\begin{tikzpicture}[x=1cm,y=1cm]
\draw [gray,fill=gray,top color=lightgray1,bottom color=colorCustom] (0,0) ellipse (1cm and 0.4cm);
\draw [white,fill=white] (0,0) ellipse (0.94cm and 0.34cm);
\draw [lightgray1,very thick,-Stealth](0,0.37) -- (-0.17,0.37);
\draw [red,thick,-Stealth](0,0) -- (0,1);
\draw [colorCustom,very thick,-Stealth](0.15,-0.37) -- (0.16,-0.37);
\draw [red,fill=red] (0,0) ellipse (0.03cm and 0.01cm);
\end{tikzpicture}}}
\end{matrix}
\hspace{2mm}+
\begin{matrix}\text{
\scalebox{0.75}{
\begin{tikzpicture}[x=1cm,y=1cm]
\draw [gray,fill=gray,top color=lightgray1,bottom color=colorCustom] (0,0) ellipse (1cm and 0.4cm);
\draw [white,fill=white] (0,0) ellipse (0.94cm and 0.34cm);
\draw [lightgray1,very thick,-Stealth](0,0.37) -- (0.17,0.37);
\draw [red,thick,-Stealth](0,0) -- (0,-2);
\draw [colorCustom,very thick,-Stealth](-0.15,-0.37) -- (-0.16,-0.37);
\node at (0,2.4)  {\textcolor{white}{.}};
\draw [red,fill=red] (0,0) ellipse (0.03cm and 0.01cm);
\end{tikzpicture}}}
\end{matrix}
\hspace{15mm}
\begin{matrix}\text{
\scalebox{0.75}{
\begin{tikzpicture}[x=1cm,y=1cm]
\draw [gray,white,fill=gray,top color=lightgray3,bottom color=colorCustom] (0,0) ellipse (1cm and 1cm);
\draw [red,thick,-Stealth](-0.866025,-0.5) -- (-1.73205,-1);
\begin{scope}
\clip[rotate=300](-1,0)rectangle(1,0.35);
\draw [black,rotate=120] (0,0) ellipse (1cm and 0.34cm);
\end{scope}
\draw [black,thick,-Stealth](0.02+0.273,-0.03+0.2) -- (-0.02+0.275,0.03+0.21);
\end{tikzpicture}}}
\end{matrix}
\hspace{2mm}
+
\begin{matrix}\text{
\scalebox{0.75}{
\begin{tikzpicture}[x=1cm,y=1cm]
\draw [gray,white,fill=gray,top color=lightgray3,bottom color=colorCustom] (0,0) ellipse (1cm and 1cm);
\draw [red,thick,-Stealth](0,1) -- (0,2);
\begin{scope}
\clip(-1,-0.35)rectangle(1,0);
\draw [black] (0,0) ellipse (1cm and 0.34cm);
\end{scope}
\draw [black,thick,-Stealth](-0.01+0.11,-0.34) -- (0.01+0.11,-0.34);
\node at (0,-1.84)  {\textcolor{white}{.}};
\end{tikzpicture}}}
\end{matrix}
\hspace{2mm}
+
\begin{matrix}\text{
\scalebox{0.75}{
\begin{tikzpicture}[x=1cm,y=1cm]
\draw [gray,white,fill=gray,top color=lightgray3,bottom color=colorCustom] (0,0) ellipse (1cm and 1cm);
\draw [red,thick,-Stealth](0.866025,-0.5) -- (1.73205,-1);
\begin{scope}
\clip[rotate=-300](-1,0)rectangle(1,0.35);
\draw [black,rotate=-120] (0,0) ellipse (1cm and 0.34cm);
\end{scope}
\begin{scope}[yscale=-1,xscale=1]
\draw [black,thick,-Stealth](0.02+0.273-0.755,-0.03+0.2) -- (-0.02+0.275-0.755,0.03+0.21);% Mirror Image
\end{scope}
\end{tikzpicture}}}
\end{matrix}
\end{align*}
\caption{\label{fig:Singlets} 
Left: Example of level-matching as a singlet condition satisfied for $d=2$. Right: Schematic illustration of the singlet condition satisfied for $d=3$.
} 
\end{figure}
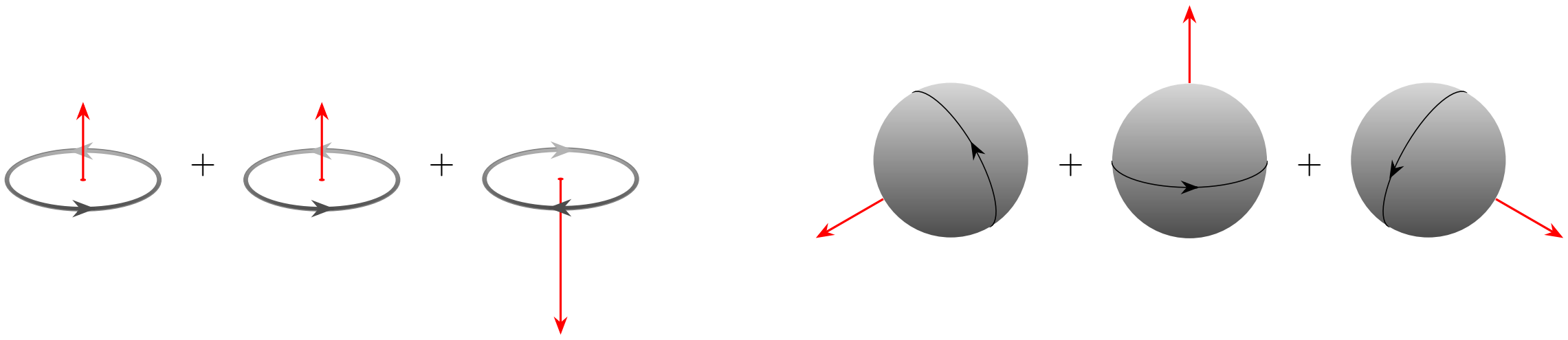 

In string theory, the spectrum under covariant quantization at the critical dimension can be mapped to the spectrum under lightcone quantization, where oscillators act only along $D-2$ transverse spatial directions so that $D$-dimensional covariance is obscured but positivity becomes immediate, since the negative time-direction is no longer present in the Hilbert space. The lightcone spectrum is isomorphic to the set of states built by acting on the ground state with the DDF operators.

For the model we are studying, we do not have a no-ghost theorem or a DDF completeness theorem stipulating that the covariant spectrum satisfying all physical constraints and quotiented by null states equals the set of states generated by DDF operators. But we can study the DDF construction on its own. As we will discuss in the following subsection, the current DDF construction remains imperfect by the standards of the string theory DDF states. Nonetheless, we will see in this section that the current construction suffices to also achieve one important feat of the string theory DDF states.

The precise Hamiltonian and the associated number operator $\widehat{L}$ in the DDF sector are given by
\begin{align}
H_\text{pos}  = P^2+ 
\sum_{\ell=1}^\infty
\sum_{m=-\ell}^\ell
\ell\sum_{i=1}^{D-2}\, (A_{\ell m}^i)^\dagger\, A^i_{\ell m}-3
\equiv
P^2 +\widehat{L} -3
\,,
\end{align}
where the normal mode oscillators $A_{\ell m}^i$ with $i\in\{1,...,D-2\}$ within the DDF-generated sector satisfy, in the weak sense described in the previous subsection, the commutation relation
\begin{align}
\label{ccCommutator}
[A_{\ell m}^i,(A_{\ell' m'}^j)^\dagger]
=\,&
\delta^{ij}\,
\delta_{\ell\ell'}\,
\delta_{mm'}\,.
\end{align}
The momentum and normal mode operators act on the ground state as
\begin{align}
P^\mu\ket{0;\vec{k}}=k^\mu\ket{0;\vec{k}}\,,
\hspace{10mm}
A_{\ell m}^i\ket{0;\vec{k}}=0\,.
\end{align}
The Hilbert space under the present quantization does not equal the unconstrained span of products of any number of creation operators $(A_{\ell m}^j)^\dagger$ acting on the ground state since we must also impose a worldvolume singlet project in order to satisfy the constraints imposed by the rotation generator. Before the projection, a product state and its level are given by
\begin{align}
\label{grading}
\ket{\psi}=(A_{\ell_1m_1}^{i_1})^\dagger...(A_{\ell_fm_f}^{i_f})^\dagger \ket{0;\vec{k}}\,,
\hspace{15mm}
\widehat{L}\ket{\psi}
=(\ell_1+...+\ell_f)\ket{\psi}\,.
\end{align}
Let us now work out the DDF spectrum for the first few levels by imposing the singlet projection on the span of these product states.

\begin{itemize}

    \item $L=0$: This level contains the unique ground state $\ket{0;\vec{k}}$.

    \item $L=1$: There are no singlets with a single $\ell=1$ particle, so this level is empty.

    \item $L=2$: There are no singlets with a single $\ell=2$ particle but there is a singlet state built from two spin-one particles. In the product basis $\ket{m_1m_2}$, this state can be written as
\begin{align}
\frac{1}{\sqrt{3}}\big(
\ket{-11}
-\ket{00}
+\ket{1-1}
\big)\,.
\end{align}
Each creation operator carries a $(D-2)$-dimensional superscript. Hence, the level $L=2$ contains a total of $\frac{(D-2)(D-1)}{2}$ states, which are of the form
\begin{align}
c_{ij}\Big((A_{11}^i)^\dagger
(A_{1-1}^j)^\dagger
-
(A_{10}^i)^\dagger
(A_{10}^j)^\dagger
+
(A_{1-1}^i)^\dagger
(A_{11}^j)^\dagger\Big)
\ket{0;\vec{k}}\,.
\end{align}
The coefficient matrix $c_{ij}$ is a symmetric $(D-2)$-by-$(D-2)$ matrix, which decomposes under $SO(D-2)$ into a traceless symmetric matrix and a scalar trace piece. To establish some notation we will be employing in this section, we write the decomposition as
\begin{align}
\begin{matrix}
\text{\scalebox{0.6}{
\begin{tikzpicture}
\draw [very thick] (0,0)--(2,0);
\draw [very thick] (0,1)--(2,1);
\draw [very thick] (0,0)--(0,1);
\draw [very thick] (1,0)--(1,1);
\draw [very thick] (2,0)--(2,1);
\filldraw[black] (0.5,0.5) circle (2pt);
\filldraw[black] (1.5,0.5) circle (2pt);
\end{tikzpicture}}}
\end{matrix}{}_{\,D-2}
=
\begin{matrix}
\text{\scalebox{0.6}{
\begin{tikzpicture}
\draw [very thick] (0,0)--(2,0);
\draw [very thick] (0,1)--(2,1);
\draw [very thick] (0,0)--(0,1);
\draw [very thick] (1,0)--(1,1);
\draw [very thick] (2,0)--(2,1);
\end{tikzpicture}}}
\end{matrix}_{\,D-2}
+
\begin{matrix}
\text{\scalebox{0.6}{
\begin{tikzpicture}
\draw [very thick,white] (0.4,0)--(0.4,1);
\draw [very thick,white] (0.6,0)--(0.6,1);
\filldraw[black] (0.5,0.5) circle (2pt);
\end{tikzpicture}}}
\end{matrix}\,,
\end{align}
and more generally we use a Young diagram with dots inside the boxes to indicate a traceful tensor, while un-dotted boxes indicate a traceless tensor, and a single dot with no box signifies a scalar.

\item $L=3$: There is no singlet with a single $\ell=3$ particle, nor is there a singlet with one $\ell=2$ and one $\ell=1$ particle. But there is a singlet state built out of three $\ell=1$ particles. In the product basis $\ket{m_1m_2m_3}$, the singlet state is given by
\begin{align}
\frac{1}{\sqrt{6}}
\bigg(
\ket{10-1}-\ket{1-10}+
\ket{0-11}-\ket{01-1}+
\ket{-110}-\ket{-101}
\bigg)\,.
\end{align}
Since the singlet is anti-symmetric under the interchange of any two particles, it gives rise to a total of $\frac{(D-2)(D-3)(D-4)}{3!}$ states under lightcone quantization,
\begin{align}
c_{ijk}
\bigg(
&(A^i_{11})^\dagger(A^j_{10})^\dagger(A^k_{1-1})^\dagger
-(A^i_{11})^\dagger(A^k_{10})^\dagger(A^j_{1-1})^\dagger
+(A^j_{11})^\dagger(A^k_{10})^\dagger(A^i_{1-1})^\dagger
\\ \nonumber
-&(A^j_{11})^\dagger(A^i_{10})^\dagger(A^k_{1-1})^\dagger
+(A^k_{11})^\dagger(A^i_{10})^\dagger(A^j_{1-1})^\dagger
-(A^k_{11})^\dagger(A^j_{10})^\dagger(A^i_{1-1})^\dagger
\bigg)\ket{0;\vec{k}}\,.
\end{align}
An anti-symmetric tensor carries no trace, so 
\begin{align}
\begin{matrix}
\text{\scalebox{0.6}{
\begin{tikzpicture}
\draw [very thick] (0,0)--(0,3);
\draw [very thick] (1,0)--(1,3);
\draw [very thick] (0,0)--(1,0);
\draw [very thick] (0,1)--(1,1);
\draw [very thick] (0,2)--(1,2);
\draw [very thick] (0,3)--(1,3);
\filldraw[black] (0.5,0.5) circle (2pt);
\filldraw[black] (0.5,1.5) circle (2pt);
\filldraw[black] (0.5,2.5) circle (2pt);
\end{tikzpicture}}}
\end{matrix}{}_{\,D-2}
=
\begin{matrix}
\text{\scalebox{0.6}{
\begin{tikzpicture}
\draw [very thick] (0,0)--(0,3);
\draw [very thick] (1,0)--(1,3);
\draw [very thick] (0,0)--(1,0);
\draw [very thick] (0,1)--(1,1);
\draw [very thick] (0,2)--(1,2);
\draw [very thick] (0,3)--(1,3);
\end{tikzpicture}}}
\end{matrix}_{\,D-2}\,.
\end{align}

\item $L=4$: At this level, the spectrum starts to become significantly richer. A singlet state can be built out of two spin-two particles and out of one spin-two and two spin-one particles. And finally the product of four spin-one particles contains three singlets:
\begin{align}
({\bf 1})\otimes ({\bf 1})\otimes ({\bf 1}) \otimes ({\bf 1})
= ({\bf 4}) \oplus 3\,({\bf 3}) \oplus 6\,({\bf 2}) \oplus 6\,({\bf 1}) \oplus 3\,({\bf 0})\,.
\end{align}
Under the permutation group $S_4$ acting on the four spin-one particles, the three singlets decompose into one copy of the one-dimensional irrep $S_{(4)}$ and one copy of the two-dimensional irrep $S_{(2,2)}$. In total the states under lightcone quantization that these singlets give rise to and their decomposition into $SO(D-2)$ irreps are given by
\begin{align}
(2,2):&
\hspace{10mm}
\begin{matrix}
\text{\scalebox{0.6}{
\begin{tikzpicture}
\draw [very thick] (0,0)--(2,0);
\draw [very thick] (0,1)--(2,1);
\draw [very thick] (0,0)--(0,1);
\draw [very thick] (1,0)--(1,1);
\draw [very thick] (2,0)--(2,1);
\filldraw[black] (0.5,0.5) circle (2pt);
\filldraw[black] (1.5,0.5) circle (2pt);
\end{tikzpicture}}}
\end{matrix}{}_{\,D-2}
=
\begin{matrix}
\text{\scalebox{0.6}{
\begin{tikzpicture}
\draw [very thick] (0,0)--(2,0);
\draw [very thick] (0,1)--(2,1);
\draw [very thick] (0,0)--(0,1);
\draw [very thick] (1,0)--(1,1);
\draw [very thick] (2,0)--(2,1);
\end{tikzpicture}}}
\end{matrix}_{\,D-2}
+
\begin{matrix}
\text{\scalebox{0.6}{
\begin{tikzpicture}
\draw [very thick,white] (0.4,0)--(0.4,1);
\draw [very thick,white] (0.6,0)--(0.6,1);
\filldraw[black] (0.5,0.5) circle (2pt);
\end{tikzpicture}}}
\end{matrix}\,,
\\ \label{eq:(2,1,1)}
(2,1,1):&
\hspace{10mm}\begin{matrix}
\text{\scalebox{0.6}{
\begin{tikzpicture}
\draw [very thick] (0,0)--(1,0);
\draw [very thick] (0,1)--(1,1);
\draw [very thick] (0,0)--(0,1);
\draw [very thick] (1,0)--(1,1);
\filldraw[black] (0.5,0.5) circle (2pt);
\end{tikzpicture}}}
\end{matrix}{}_{\,D-2}
\times
\begin{matrix}
\text{\scalebox{0.6}{
\begin{tikzpicture}
\draw [very thick] (0,0)--(2,0);
\draw [very thick] (0,1)--(2,1);
\draw [very thick] (0,0)--(0,1);
\draw [very thick] (1,0)--(1,1);
\draw [very thick] (2,0)--(2,1);
\filldraw[black] (0.5,0.5) circle (2pt);
\filldraw[black] (1.5,0.5) circle (2pt);
\end{tikzpicture}}}
\end{matrix}{}_{\,D-2}
=
\begin{matrix}
\text{\scalebox{0.6}{
\begin{tikzpicture}
\draw [very thick] (0,0)--(3,0);
\draw [very thick] (0,1)--(3,1);
\draw [very thick] (0,0)--(0,1);
\draw [very thick] (1,0)--(1,1);
\draw [very thick] (2,0)--(2,1);
\draw [very thick] (3,0)--(3,1);
\end{tikzpicture}}}
\end{matrix}_{\,D-2}
+
\begin{matrix}
\text{\scalebox{0.6}{
\begin{tikzpicture}
\draw [very thick] (0,0)--(2,0);
\draw [very thick] (0,1)--(2,1);
\draw [very thick] (0,-1)--(0,1);
\draw [very thick] (0,-1)--(1,-1);
\draw [very thick] (1,-1)--(1,1);
\draw [very thick] (2,0)--(2,1);
\end{tikzpicture}}}
\end{matrix}_{\,D-2}
+2\,
\begin{matrix}
\text{\scalebox{0.6}{
\begin{tikzpicture}
\draw [very thick] (0,0)--(1,0);
\draw [very thick] (0,1)--(1,1);
\draw [very thick] (0,0)--(0,1);
\draw [very thick] (1,0)--(1,1);
\end{tikzpicture}}}
\end{matrix}_{\,D-2}\,,
\\
(1,1,1,1):&
\hspace{10mm}
\begin{matrix}
\text{\scalebox{0.6}{
\begin{tikzpicture}
\draw [very thick] (0,0)--(4,0);
\draw [very thick] (0,1)--(4,1);
\draw [very thick] (0,0)--(0,1);
\draw [very thick] (1,0)--(1,1);
\draw [very thick] (2,0)--(2,1);
\draw [very thick] (3,0)--(3,1);
\draw [very thick] (4,0)--(4,1);
\filldraw[black] (0.5,0.5) circle (2pt);
\filldraw[black] (1.5,0.5) circle (2pt);
\filldraw[black] (2.5,0.5) circle (2pt);
\filldraw[black] (3.5,0.5) circle (2pt);
\end{tikzpicture}}}
\end{matrix}_{\,D-2}
=
\begin{matrix}
\text{\scalebox{0.6}{
\begin{tikzpicture}
\draw [very thick] (0,0)--(4,0);
\draw [very thick] (0,1)--(4,1);
\draw [very thick] (0,0)--(0,1);
\draw [very thick] (1,0)--(1,1);
\draw [very thick] (2,0)--(2,1);
\draw [very thick] (3,0)--(3,1);
\draw [very thick] (4,0)--(4,1);
\end{tikzpicture}}}
\end{matrix}_{\,D-2}
+
\begin{matrix}
\text{\scalebox{0.6}{
\begin{tikzpicture}
\draw [very thick] (0,0)--(2,0);
\draw [very thick] (0,1)--(2,1);
\draw [very thick] (0,0)--(0,1);
\draw [very thick] (1,0)--(1,1);
\draw [very thick] (2,0)--(2,1);
\end{tikzpicture}}}
\end{matrix}_{\,D-2}+
\begin{matrix}
\text{\scalebox{0.6}{
\begin{tikzpicture}
\draw [very thick,white] (0.4,0)--(0.4,1);
\draw [very thick,white] (0.6,0)--(0.6,1);
\filldraw[black] (0.5,0.5) circle (2pt);
\end{tikzpicture}}}
\end{matrix}\,,
\\[3mm]
&
\hspace{10mm}
\begin{matrix}
\text{\scalebox{0.6}{
\begin{tikzpicture}
\draw [very thick] (0,0)--(2,0);
\draw [very thick] (0,1)--(2,1);
\draw [very thick] (0,-1)--(2,-1);
\draw [very thick] (0,-1)--(0,1);
\draw [very thick] (1,-1)--(1,1);
\draw [very thick] (2,-1)--(2,1);
\filldraw[black] (0.5,0.5) circle (2pt);
\filldraw[black] (1.5,0.5) circle (2pt);
\filldraw[black] (0.5,-0.5) circle (2pt);
\filldraw[black] (1.5,-0.5) circle (2pt);
\end{tikzpicture}}}
\end{matrix}{}_{\,D-2}
=
\begin{matrix}
\text{\scalebox{0.6}{
\begin{tikzpicture}
\draw [very thick] (0,0)--(2,0);
\draw [very thick] (0,1)--(2,1);
\draw [very thick] (0,2)--(2,2);
\draw [very thick] (0,0)--(0,2);
\draw [very thick] (1,0)--(1,2);
\draw [very thick] (2,0)--(2,2);
\end{tikzpicture}}}
\end{matrix}{}_{\,D-2}
\,+
\begin{matrix}
\text{\scalebox{0.6}{
\begin{tikzpicture}
\draw [very thick] (0,0)--(2,0);
\draw [very thick] (0,1)--(2,1);
\draw [very thick] (0,0)--(0,1);
\draw [very thick] (1,0)--(1,1);
\draw [very thick] (2,0)--(2,1);
\end{tikzpicture}}}
\end{matrix}{}_{\,D-2}+
\begin{matrix}
\text{\scalebox{0.6}{
\begin{tikzpicture}
\draw [very thick,white] (0.4,0)--(0.4,1);
\draw [very thick,white] (0.6,0)--(0.6,1);
\filldraw[black] (0.5,0.5) circle (2pt);
\end{tikzpicture}}}
\end{matrix}\,.
\end{align}

\item $L=5$: Singlet states at this level can be built out of two spin-two and one spin-one particle, out of one spin-two and three spin-one particles, and out of five spin-one particles. From the permutation symmetry of these singlet states, we can obtain the $SO(D-2)$ irreps of the states at this level:
\begin{align}
(2,2,1):&
\hspace{10mm}
\begin{matrix}
\text{\scalebox{0.6}{
\begin{tikzpicture}
\draw [very thick] (0,0)--(1,0);
\draw [very thick] (0,1)--(1,1);
\draw [very thick] (0,-1)--(1,-1);
\draw [very thick] (0,-1)--(0,1);
\draw [very thick] (1,-1)--(1,1);
\filldraw[black] (0.5,0.5) circle (2pt);
\filldraw[black] (0.5,-0.5) circle (2pt);
\end{tikzpicture}}}
\end{matrix}{}_{\,D-2}
\times
\begin{matrix}
\text{\scalebox{0.6}{
\begin{tikzpicture}
\draw [very thick] (0,0)--(1,0);
\draw [very thick] (0,1)--(1,1);
\draw [very thick] (0,0)--(0,1);
\draw [very thick] (1,0)--(1,1);
\filldraw[black] (0.5,0.5) circle (2pt);
\end{tikzpicture}}}
\end{matrix}{}_{\,D-2}
=
\begin{matrix}
\text{\scalebox{0.6}{
\begin{tikzpicture}
\draw [very thick] (0,0)--(1,0);
\draw [very thick] (0,1)--(1,1);
\draw [very thick] (0,-1)--(1,-1);
\draw [very thick] (0,-2)--(1,-2);
\draw [very thick] (0,-2)--(0,1);
\draw [very thick] (1,-2)--(1,1);
\end{tikzpicture}}}
\end{matrix}{}_{\,D-2}
+
\begin{matrix}
\text{\scalebox{0.6}{
\begin{tikzpicture}
\draw [very thick] (0,0)--(2,0);
\draw [very thick] (0,1)--(2,1);
\draw [very thick] (0,-1)--(0,1);
\draw [very thick] (1,-1)--(1,1);
\draw [very thick] (2,0)--(2,1);
\draw [very thick] (0,-1)--(1,-1);
\end{tikzpicture}}}
\end{matrix}{}_{\,D-2}
+
\begin{matrix}
\text{\scalebox{0.6}{
\begin{tikzpicture}
\draw [very thick] (0,0)--(1,0);
\draw [very thick] (0,1)--(1,1);
\draw [very thick] (0,0)--(0,1);
\draw [very thick] (1,0)--(1,1);
\end{tikzpicture}}}
\end{matrix}
{}_{\,D-2}\,,
\\
(2,1,1,1):&
\hspace{10mm}
\begin{matrix}
\text{\scalebox{0.6}{
\begin{tikzpicture}
\draw [very thick] (0,0)--(1,0);
\draw [very thick] (0,1)--(1,1);
\draw [very thick] (0,0)--(0,1);
\draw [very thick] (1,0)--(1,1);
\filldraw[black] (0.5,0.5) circle (2pt);
\end{tikzpicture}}}
\end{matrix}{}_{\,D-2}
\times
\begin{matrix}
\text{\scalebox{0.6}{
\begin{tikzpicture}
\draw [very thick] (0,0)--(2,0);
\draw [very thick] (0,1)--(2,1);
\draw [very thick] (0,-1)--(0,1);
\draw [very thick] (1,-1)--(1,1);
\draw [very thick] (2,0)--(2,1);
\draw [very thick] (0,-1)--(1,-1);
\filldraw[black] (0.5,0.5) circle (2pt);
\filldraw[black] (0.5,-0.5) circle (2pt);
\filldraw[black] (1.5,0.5) circle (2pt);
\end{tikzpicture}}}
\end{matrix}{}_{\,D-2}
=
\begin{matrix}
\text{\scalebox{0.6}{
\begin{tikzpicture}
\draw [very thick] (0,0)--(2,0);
\draw [very thick] (0,1)--(2,1);
\draw [very thick] (0,-2)--(0,1);
\draw [very thick] (1,-2)--(1,1);
\draw [very thick] (2,0)--(2,1);
\draw [very thick] (0,-1)--(1,-1);
\draw [very thick] (0,-2)--(1,-2);
\end{tikzpicture}}}
\end{matrix}{}_{\,D-2}
+
\begin{matrix}
\text{\scalebox{0.6}{
\begin{tikzpicture}
\draw [very thick] (0,0)--(3,0);
\draw [very thick] (0,1)--(3,1);
\draw [very thick] (0,-1)--(0,1);
\draw [very thick] (1,-1)--(1,1);
\draw [very thick] (2,0)--(2,1);
\draw [very thick] (3,0)--(3,1);
\draw [very thick] (0,-1)--(1,-1);
\end{tikzpicture}}}
\end{matrix}{}_{\,D-2}
+
\begin{matrix}
\text{\scalebox{0.6}{
\begin{tikzpicture}
\draw [very thick] (0,0)--(2,0);
\draw [very thick] (0,1)--(2,1);
\draw [very thick] (0,2)--(2,2);
\draw [very thick] (0,0)--(0,2);
\draw [very thick] (1,0)--(1,2);
\draw [very thick] (2,0)--(2,2);
\end{tikzpicture}}}
\end{matrix}{}_{\,D-2}
\\ \nonumber
&\hspace{50mm}
+
2\,\begin{matrix}
\text{\scalebox{0.6}{
\begin{tikzpicture}
\draw [very thick] (0,0)--(2,0);
\draw [very thick] (0,1)--(2,1);
\draw [very thick] (0,0)--(0,1);
\draw [very thick] (1,0)--(1,1);
\draw [very thick] (2,0)--(2,1);
\end{tikzpicture}}}
\end{matrix}{}_{\,D-2}
+
2\,\begin{matrix}
\text{\scalebox{0.6}{
\begin{tikzpicture}
\draw [very thick] (0,0)--(1,0);
\draw [very thick] (0,1)--(1,1);
\draw [very thick] (0,-1)--(1,-1);
\draw [very thick] (0,-1)--(0,1);
\draw [very thick] (1,-1)--(1,1);
\end{tikzpicture}}}
\end{matrix}{}_{\,D-2}
+
\begin{matrix}
\text{\scalebox{0.6}{
\begin{tikzpicture}
\draw [very thick,white] (0.4,0)--(0.4,1);
\draw [very thick,white] (0.6,0)--(0.6,1);
\filldraw[black] (0.5,0.5) circle (2pt);
\end{tikzpicture}}}
\end{matrix}\,,
\\
(1,1,1,1,1):&
\hspace{10mm}
\begin{matrix}
\text{\scalebox{0.6}{
\begin{tikzpicture}
\draw [very thick] (0,0)--(3,0);
\draw [very thick] (0,1)--(3,1);
\draw [very thick] (0,-2)--(0,1);
\draw [very thick] (1,-2)--(1,1);
\draw [very thick] (2,0)--(2,1);
\draw [very thick] (3,0)--(3,1);
\draw [very thick] (0,-1)--(1,-1);
\draw [very thick] (0,-2)--(1,-2);
\filldraw[black] (0.5,0.5) circle (2pt);
\filldraw[black] (0.5,-0.5) circle (2pt);
\filldraw[black] (0.5,-1.5) circle (2pt);
\filldraw[black] (1.5,0.5) circle (2pt);
\filldraw[black] (2.5,0.5) circle (2pt);
\end{tikzpicture}}}
\end{matrix}{}_{\,D-2}
=
\begin{matrix}
\text{\scalebox{0.6}{
\begin{tikzpicture}
\draw [very thick] (0,0)--(3,0);
\draw [very thick] (0,1)--(3,1);
\draw [very thick] (0,-2)--(0,1);
\draw [very thick] (1,-2)--(1,1);
\draw [very thick] (2,0)--(2,1);
\draw [very thick] (3,0)--(3,1);
\draw [very thick] (0,-1)--(1,-1);
\draw [very thick] (0,-2)--(1,-2);
\end{tikzpicture}}}
\end{matrix}{}_{\,D-2}
+
\begin{matrix}
\text{\scalebox{0.6}{
\begin{tikzpicture}
\draw [very thick] (0,0)--(1,0);
\draw [very thick] (0,1)--(1,1);
\draw [very thick] (0,-1)--(1,-1);
\draw [very thick] (0,-2)--(1,-2);
\draw [very thick] (0,-2)--(0,1);
\draw [very thick] (1,-2)--(1,1);
\end{tikzpicture}}}
\end{matrix}{}_{\,D-2}
+
\begin{matrix}
\text{\scalebox{0.6}{
\begin{tikzpicture}
\draw [very thick] (0,0)--(2,0);
\draw [very thick] (0,1)--(2,1);
\draw [very thick] (0,-1)--(0,1);
\draw [very thick] (1,-1)--(1,1);
\draw [very thick] (2,0)--(2,1);
\draw [very thick] (0,-1)--(1,-1);
\end{tikzpicture}}}
\end{matrix}{}_{\,D-2}\,.
\end{align}
\end{itemize}
With the aid of a computer, one can build up the spectrum to much higher levels if desired. A generating function for the number $a_L(D)$ of states is given by
\begin{align}
\label{genFunaL}
\sum_{L=0}^\infty
a_L(D)q^L=
[z^0](1-z)\prod_{\ell=1}^\infty
\prod_{m=-\ell}^\ell
\frac{1}{(1-q^\ell z^m)^{D-2}}\,.
\end{align}
Because of the absence of negative directions in the commutation relations \eqref{ccCommutator}, all states automatically have positive norm. But what is by no means guaranteed is the presence of $D$-dimensional Lorentz symmetry. In string theory, Lorentz invariance under lightcone quantization manifests itself non-trivially in the fact that at each massive level, the $SO(D-2)$ irreps in which the states sit recombine exactly into little group $SO(D-1)$ irreps. Let us now test whether this same property holds true for the $d=3$ BG model, starting at the first massive level, $L=4$.

There is a straightforward algorithmic procedure for checking whether a set of irreps recombine. For the largest $SO(D-2)$ irreps at a given level must necessarily be present as irreps in a tentative $SO(D-1)$ recombination. One can then subtract off the $SO(D-2)$ content of those largest $SO(D-1)$ irreps and iterate until all irreps have been accounted for.

In the case of level $L=4$, the largest irreps are the $[4]_{D-2}$ and $[2,2]_{D-2}$ irreps. The corresponding $SO(D-1)$ irreps decompose into $SO(D-2)$ irreps as
\begin{align}
\label{[4]splitting}
\begin{matrix}
\text{\scalebox{0.6}{
\begin{tikzpicture}
\draw [very thick] (0,0)--(4,0);
\draw [very thick] (0,1)--(4,1);
\draw [very thick] (0,0)--(0,1);
\draw [very thick] (1,0)--(1,1);
\draw [very thick] (2,0)--(2,1);
\draw [very thick] (3,0)--(3,1);
\draw [very thick] (4,0)--(4,1);
\end{tikzpicture}}}
\end{matrix}{}_{\,D-1}
\,=\,&
\begin{matrix}
\text{\scalebox{0.6}{
\begin{tikzpicture}
\draw [very thick] (0,0)--(4,0);
\draw [very thick] (0,1)--(4,1);
\draw [very thick] (0,0)--(0,1);
\draw [very thick] (1,0)--(1,1);
\draw [very thick] (2,0)--(2,1);
\draw [very thick] (3,0)--(3,1);
\draw [very thick] (4,0)--(4,1);
\end{tikzpicture}}}
\end{matrix}{}_{\,D-2}
\,+
\begin{matrix}
\text{\scalebox{0.6}{
\begin{tikzpicture}
\draw [very thick] (0,0)--(3,0);
\draw [very thick] (0,1)--(3,1);
\draw [very thick] (0,0)--(0,1);
\draw [very thick] (1,0)--(1,1);
\draw [very thick] (2,0)--(2,1);
\draw [very thick] (3,0)--(3,1);
\end{tikzpicture}}}{}_{\,D-2}
\end{matrix}
\,+
\begin{matrix}
\text{\scalebox{0.6}{
\begin{tikzpicture}
\draw [very thick] (0,0)--(2,0);
\draw [very thick] (0,1)--(2,1);
\draw [very thick] (0,0)--(0,1);
\draw [very thick] (1,0)--(1,1);
\draw [very thick] (2,0)--(2,1);
\end{tikzpicture}}}
\end{matrix}{}_{\,D-2}
\,+
\begin{matrix}
\text{\scalebox{0.6}{
\begin{tikzpicture}
\draw [very thick] (0,0)--(1,0);
\draw [very thick] (0,1)--(1,1);
\draw [very thick] (0,0)--(0,1);
\draw [very thick] (1,0)--(1,1);
\end{tikzpicture}}}
\end{matrix}{}_{\,D-2}
+\begin{matrix}
\text{\scalebox{0.6}{
\begin{tikzpicture}
\draw [very thick,white] (0.4,0)--(0.4,1);
\draw [very thick,white] (0.6,0)--(0.6,1);
\filldraw[black] (0.5,0.5) circle (2pt);
\end{tikzpicture}}}
\end{matrix}\,,
\\[2mm]
\label{[2,2]splitting}
\begin{matrix}
\text{\scalebox{0.6}{
\begin{tikzpicture}
\draw [very thick] (0,0)--(2,0);
\draw [very thick] (0,1)--(2,1);
\draw [very thick] (0,2)--(2,2);
\draw [very thick] (0,0)--(0,2);
\draw [very thick] (1,0)--(1,2);
\draw [very thick] (2,0)--(2,2);
\end{tikzpicture}}}
\end{matrix}{}_{\,D-1}
=\,&
\begin{matrix}
\text{\scalebox{0.6}{
\begin{tikzpicture}
\draw [very thick] (0,0)--(2,0);
\draw [very thick] (0,1)--(2,1);
\draw [very thick] (0,2)--(2,2);
\draw [very thick] (0,0)--(0,2);
\draw [very thick] (1,0)--(1,2);
\draw [very thick] (2,0)--(2,2);
\end{tikzpicture}}}
\end{matrix}{}_{\,D-2}
+
\begin{matrix}
\text{\scalebox{0.6}{
\begin{tikzpicture}
\draw [very thick] (0,0)--(2,0);
\draw [very thick] (0,1)--(2,1);
\draw [very thick] (0,1)--(0,-1);
\draw [very thick] (1,1)--(1,-1);
\draw [very thick] (0,-1)--(1,-1);
\draw [very thick] (2,1)--(2,0);
\end{tikzpicture}}}
\end{matrix}{}_{\,D-2}
+
\begin{matrix}
\text{\scalebox{0.6}{
\begin{tikzpicture}
\draw [very thick] (0,0)--(2,0);
\draw [very thick] (0,1)--(2,1);
\draw [very thick] (0,0)--(0,1);
\draw [very thick] (1,0)--(1,1);
\draw [very thick] (2,0)--(2,1);
\end{tikzpicture}}}
\end{matrix}{}_{\,D-2}\,.
\end{align}
Subtracting the right-hand sides of \eqref{[4]splitting} and \eqref{[2,2]splitting} from the $L=4$ spectrum, the remaining $SO(D-2)$ irreps fit inside one $[2]_{D-1}$ irrep plus a scalar, with the former splitting into lower irreps as
\begin{align}
\begin{matrix}
\text{\scalebox{0.6}{
\begin{tikzpicture}
\draw [very thick] (0,0)--(2,0);
\draw [very thick] (0,1)--(2,1);
\draw [very thick] (0,0)--(0,1);
\draw [very thick] (1,0)--(1,1);
\draw [very thick] (2,0)--(2,1);
\end{tikzpicture}}}
\end{matrix}{}_{\,D-1}
\,=
\begin{matrix}
\text{\scalebox{0.6}{
\begin{tikzpicture}
\draw [very thick] (0,0)--(2,0);
\draw [very thick] (0,1)--(2,1);
\draw [very thick] (0,0)--(0,1);
\draw [very thick] (1,0)--(1,1);
\draw [very thick] (2,0)--(2,1);
\end{tikzpicture}}}
\end{matrix}{}_{\,D-2}
\,+
\begin{matrix}
\text{\scalebox{0.6}{
\begin{tikzpicture}
\draw [very thick] (0,0)--(1,0);
\draw [very thick] (0,1)--(1,1);
\draw [very thick] (0,0)--(0,1);
\draw [very thick] (1,0)--(1,1);
\end{tikzpicture}}}
\end{matrix}{}_{\,D-2}+\begin{matrix}
\text{\scalebox{0.6}{
\begin{tikzpicture}
\draw [very thick,white] (0.4,0)--(0.4,1);
\draw [very thick,white] (0.6,0)--(0.6,1);
\filldraw[black] (0.5,0.5) circle (2pt);
\end{tikzpicture}}}
\end{matrix}\,.
\end{align}
In summary, we have seen that recombination does indeed take place at level $L=4$, with
\begin{flalign}
SO(D-1)\text{ irreps at level }L=4:
\hspace{10mm}
\begin{matrix}
\text{\scalebox{0.6}{
\begin{tikzpicture}
\draw [very thick] (0,0)--(2,0);
\draw [very thick] (0,1)--(2,1);
\draw [very thick] (0,2)--(2,2);
\draw [very thick] (0,0)--(0,2);
\draw [very thick] (1,0)--(1,2);
\draw [very thick] (2,0)--(2,2);
\end{tikzpicture}}}
\end{matrix}{}_{\,D-1}
+
\begin{matrix}
\text{\scalebox{0.6}{
\begin{tikzpicture}
\draw [very thick] (0,0)--(4,0);
\draw [very thick] (0,1)--(4,1);
\draw [very thick] (0,0)--(0,1);
\draw [very thick] (1,0)--(1,1);
\draw [very thick] (2,0)--(2,1);
\draw [very thick] (3,0)--(3,1);
\draw [very thick] (4,0)--(4,1);
\end{tikzpicture}}}
\end{matrix}{}_{\,D-1}
+
\begin{matrix}
\text{\scalebox{0.6}{
\begin{tikzpicture}
\draw [very thick] (0,0)--(2,0);
\draw [very thick] (0,1)--(2,1);
\draw [very thick] (0,0)--(0,1);
\draw [very thick] (1,0)--(1,1);
\draw [very thick] (2,0)--(2,1);
\end{tikzpicture}}}
\end{matrix}{}_{\,D-1}
+
\begin{matrix}
\text{\scalebox{0.6}{
\begin{tikzpicture}
\draw [very thick,white] (0.4,0)--(0.4,1);
\draw [very thick,white] (0.6,0)--(0.6,1);
\filldraw[black] (0.5,0.5) circle (2pt);
\end{tikzpicture}}}
\end{matrix}\,. &&
\end{flalign}
Similarly, at level $L=5$, using the facts that
\begin{align}
\begin{matrix}
\text{\scalebox{0.6}{
\begin{tikzpicture}
\draw [very thick] (0,0)--(1,0);
\draw [very thick] (0,1)--(1,1);
\draw [very thick] (0,-1)--(1,-1);
\draw [very thick] (0,-2)--(1,-2);
\draw [very thick] (0,-2)--(0,1);
\draw [very thick] (1,-2)--(1,1);
\end{tikzpicture}}}
\end{matrix}{}_{\,D-1}
=\,&
\begin{matrix}
\text{\scalebox{0.6}{
\begin{tikzpicture}
\draw [very thick] (0,0)--(1,0);
\draw [very thick] (0,1)--(1,1);
\draw [very thick] (0,-1)--(1,-1);
\draw [very thick] (0,-2)--(1,-2);
\draw [very thick] (0,-2)--(0,1);
\draw [very thick] (1,-2)--(1,1);
\end{tikzpicture}}}
\end{matrix}{}_{\,D-2}
+
\begin{matrix}
\text{\scalebox{0.6}{
\begin{tikzpicture}
\draw [very thick] (0,0)--(1,0);
\draw [very thick] (0,1)--(1,1);
\draw [very thick] (0,-1)--(1,-1);
\draw [very thick] (0,-1)--(0,1);
\draw [very thick] (1,-1)--(1,1);
\end{tikzpicture}}}
\end{matrix}{}_{\,D-2}\,,
\\[2mm]
\begin{matrix}
\text{\scalebox{0.6}{
\begin{tikzpicture}
\draw [very thick] (0,0)--(3,0);
\draw [very thick] (0,1)--(3,1);
\draw [very thick] (0,-2)--(0,1);
\draw [very thick] (1,-2)--(1,1);
\draw [very thick] (2,0)--(2,1);
\draw [very thick] (3,0)--(3,1);
\draw [very thick] (0,-1)--(1,-1);
\draw [very thick] (0,-2)--(1,-2);
\end{tikzpicture}}}
\end{matrix}{}_{D-1}
=\,&
\begin{matrix}
\text{\scalebox{0.6}{
\begin{tikzpicture}
\draw [very thick] (0,0)--(3,0);
\draw [very thick] (0,1)--(3,1);
\draw [very thick] (0,-2)--(0,1);
\draw [very thick] (1,-2)--(1,1);
\draw [very thick] (2,0)--(2,1);
\draw [very thick] (3,0)--(3,1);
\draw [very thick] (0,-1)--(1,-1);
\draw [very thick] (0,-2)--(1,-2);
\end{tikzpicture}}}
\end{matrix}{}_{D-2}
+
\begin{matrix}
\text{\scalebox{0.6}{
\begin{tikzpicture}
\draw [very thick] (0,0)--(2,0);
\draw [very thick] (0,1)--(2,1);
\draw [very thick] (0,-2)--(0,1);
\draw [very thick] (1,-2)--(1,1);
\draw [very thick] (2,0)--(2,1);
\draw [very thick] (0,-1)--(1,-1);
\draw [very thick] (0,-2)--(1,-2);
\end{tikzpicture}}}
\end{matrix}{}_{D-2}
+
\begin{matrix}
\text{\scalebox{0.6}{
\begin{tikzpicture}
\draw [very thick] (0,0)--(3,0);
\draw [very thick] (0,1)--(3,1);
\draw [very thick] (0,-1)--(0,1);
\draw [very thick] (1,-1)--(1,1);
\draw [very thick] (2,0)--(2,1);
\draw [very thick] (3,0)--(3,1);
\draw [very thick] (0,-1)--(1,-1);
\end{tikzpicture}}}
\end{matrix}{}_{D-2}
+
\begin{matrix}
\text{\scalebox{0.6}{
\begin{tikzpicture}
\draw [very thick] (0,0)--(2,0);
\draw [very thick] (0,1)--(2,1);
\draw [very thick] (0,1)--(0,-1);
\draw [very thick] (1,1)--(1,-1);
\draw [very thick] (0,-1)--(1,-1);
\draw [very thick] (2,1)--(2,0);
\end{tikzpicture}}}
\end{matrix}{}_{\,D-2}
+
\begin{matrix}
\text{\scalebox{0.6}{
\begin{tikzpicture}
\draw [very thick] (0,0)--(1,0);
\draw [very thick] (0,1)--(1,1);
\draw [very thick] (0,-1)--(1,-1);
\draw [very thick] (0,-2)--(1,-2);
\draw [very thick] (0,-2)--(0,1);
\draw [very thick] (1,-2)--(1,1);
\end{tikzpicture}}}
\end{matrix}{}_{\,D-2}
+
\begin{matrix}
\text{\scalebox{0.6}{
\begin{tikzpicture}
\draw [very thick] (0,0)--(1,0);
\draw [very thick] (0,1)--(1,1);
\draw [very thick] (0,-1)--(1,-1);
\draw [very thick] (0,-1)--(0,1);
\draw [very thick] (1,-1)--(1,1);
\end{tikzpicture}}}
\end{matrix}{}_{\,D-2}\,,
\end{align}
one finds that recombination occurs, with
\begin{flalign}
SO(D-1)\text{ irreps at level }L=5:
\hspace{10mm}
\begin{matrix}
\text{\scalebox{0.6}{
\begin{tikzpicture}
\draw [very thick] (0,0)--(3,0);
\draw [very thick] (0,1)--(3,1);
\draw [very thick] (0,-2)--(0,1);
\draw [very thick] (1,-2)--(1,1);
\draw [very thick] (2,0)--(2,1);
\draw [very thick] (3,0)--(3,1);
\draw [very thick] (0,-1)--(1,-1);
\draw [very thick] (0,-2)--(1,-2);
\end{tikzpicture}}}
\end{matrix}{}_{D-1}
+
\begin{matrix}
\text{\scalebox{0.6}{
\begin{tikzpicture}
\draw [very thick] (0,0)--(2,0);
\draw [very thick] (0,1)--(2,1);
\draw [very thick] (0,2)--(2,2);
\draw [very thick] (0,0)--(0,2);
\draw [very thick] (1,0)--(1,2);
\draw [very thick] (2,0)--(2,2);
\end{tikzpicture}}}
\end{matrix}{}_{\,D-1}
+
\begin{matrix}
\text{\scalebox{0.6}{
\begin{tikzpicture}
\draw [very thick] (0,0)--(1,0);
\draw [very thick] (0,1)--(1,1);
\draw [very thick] (0,-1)--(1,-1);
\draw [very thick] (0,-2)--(1,-2);
\draw [very thick] (0,-2)--(0,1);
\draw [very thick] (1,-2)--(1,1);
\end{tikzpicture}}}
\end{matrix}{}_{\,D-1}
+
\begin{matrix}
\text{\scalebox{0.6}{
\begin{tikzpicture}
\draw [very thick] (0,0)--(2,0);
\draw [very thick] (0,1)--(2,1);
\draw [very thick] (0,0)--(0,1);
\draw [very thick] (1,0)--(1,1);
\draw [very thick] (2,0)--(2,1);
\end{tikzpicture}}}
\end{matrix}{}_{\,D-1}\,. &&
\end{flalign}
With the aid of a computer, recombination can be checked to be satisfied at yet higher levels of $L$. The recombined $SO(D-1)$ irreps are tabulated up to $L=11$ in Appendix \ref{appendix:Irreps3d}. The presence of negative terms for $L=2$ and $L=3$, marked in red, indicates a failure of recombination. We observe that these failures take place only for the tachyonic level $L=2$ and for the massless level $L=3$.

\subsection{DDF incompleteness and a negative-norm linear combination}
\label{subsec:negative}
The DDF operators introduced in this section by no means generate the entire set of states satisfying the conformal constraints. One class of counter-examples arise from operators in which each term contains a longitudinal operator. Consider, for example, each of the three operators
\begin{align}
\label{pureU}
(U_{21})^\dagger-
(U_{11})^\dagger
(U_{10})^\dagger\,,
\hspace{10mm}
(U_{22})^\dagger-
\frac{1}{\sqrt{2}}
\big((U_{11})^\dagger\big)^2\,,
\hspace{10mm}
(T_{11}^j)^\dagger
\big((U_{21})^\dagger-(U_{11})^\dagger (U_{10})^\dagger\big)\,.
\end{align}
When acting on a vacuum state with allowed momentum, each of these three operators generates a state annihilated by the conformal lowering operators. And from such operators, one can build level-matched worldvolume singlets that generate states that are also annihilated by the rotation generators. Such longitudinal states satisfying all constraints are also present in string theory, where they are null and can be quotiented out, meaning that they do not add any physical states to the spectrum.

In string theory in $D=26$ dimensions, the no-ghost theorem is equivalent to a statement of DDF completeness after quotienting out longitudinal states. Below 26 dimensions, there are additional positive-norm states, so-called Brower states, that survive the Virasoro constraints, and above 26 dimensions ghost states survive.

For the $d=3$ BG model, the finite conformal constraints are not sufficient to produce DDF completeness in any number of dimensions. There are states that are annihilated by all conformal constraints and which carry negative norm for any value $D \geq 3$, for example
\begin{align}
\Big[
(b_{111}^0)^\dagger(b_{11-1}^1)^\dagger
-(b_{110}^0)^\dagger(b_{110}^1)^\dagger+(b_{11-1}^0)^\dagger(b_{111}^1)^\dagger
\Big]\ket{0;p_A}\,,
\end{align}
where $p_A=p_0-k_0=(0,...,0,1)$. And at increasing level $N$, the number of such negative-norm states proliferates. To develop any meaningful notion of covariant quantization, the finite conformal constraints will need to be supplemented by additional constraints, as we discussed in Subsection \ref{subsec:Realization} and will touch on again at the end of Section \ref{sec:discussion}.

There is a separate issue with the current DDF construction, and one that cannot be fixed by supposing additional constraints beyond the finite conformal constraints. For a linear combination of a DDF state and its rotated image can have a negative norm. Take for example the worldvolume singlet in the (2,1,1) multiplet listed in equation \eqref{eq:(2,1,1)} with all three transverse indices equal to one:
\begin{align}
\label{PsiState}
\ket{\Psi}
=
\bigg[
(A_{22}^1)^\dagger
\big((A_{1-1}^1)^\dagger\big)^2
&-\sqrt{2}\,
(A_{21}^1)^\dagger
(A_{10}^1)^\dagger
(A_{1-1}^1)^\dagger
+\sqrt{\frac{2}{3}}
(A_{20}^1)^\dagger
\Big(
\big((A_{10}^1)^\dagger\big)^2
+
(A_{11}^1)^\dagger
(A_{1-1}^1)^\dagger
\Big)
\\ \nonumber
&
-\sqrt{2}\,
(A_{2-1}^1)^\dagger
(A_{10}^1)^\dagger
(A_{11}^1)^\dagger
+
(A_{2-2}^1)^\dagger
\big((A_{11}^1)^\dagger\big)^2
\bigg]
\ket{0;p_0} \,.
\end{align}
If we let $R_\pi$ denote the operator that implements rotation by 180${}^\circ$ in the plane spanned by the first and last spatial target space axes, then, on writing out the state \eqref{PsiState} in terms of the $(b_{n\ell m}^\mu)^\dagger$ creation operators, and using the facts that
\begin{align}
R_\pi (b_{n\ell m}^1)^\dagger R_\pi^{-1}
=- (b_{n\ell m}^1)^\dagger\,,
\hspace{10mm}
R_\pi (b_{n\ell m}^{D-1})^\dagger R_\pi^{-1}
=- (b_{n\ell m}^{D-1})^\dagger\,,
\hspace{10mm}
R_\pi (b_{n\ell m}^0)^\dagger R_\pi^{-1}
= (b_{n\ell m}^0)^\dagger\,,
\end{align}
one finds for any $D\geq 3$ that
\begin{align}
\label{innerProducts}
\left<\Psi|\Psi\right>
=10=
\left<\Psi|R_\pi^\dagger R_\pi|\Psi\right>\,,
\hspace{10mm}
\left<\Psi|R_\pi|\Psi\right>=\frac{130}{3}\,,
\end{align}
and from these inner products it follows that
\begin{align}
\label{eq:negative}
\lVert\, \ket{\Psi}-R_\pi \ket{\Psi}\,\rVert ^2= -\frac{200}{3}\,.
\end{align}
This behavior contrasts with the DDF states of string theory, where the norms of sums over DDF states of different Lorentz frames stay non-negative for spacetime dimensions $D\leq 26$. This issue underscores the point that massive-level irrep recombination is required by but not sufficient for Lorentz covariance. If the higher-$d$ Fubini-Veneziano formalism actually does permit unitarity and Lorentz covariance to come together at some distinguished value of $D$, then the present DDF construction will need to be modified further. One could investigate wider constructions that are not built solely using top-level oscillators $b_{n\ell m}^\mu$ with $n=\ell$, and indeed one can insert by hand non-top-level oscillators to cancel negative-norm components of linear combinations like \eqref{eq:negative} on a case-by-case basis, but there is currently no general principle to suggest that the issue admits a universal remedy.

\section{Spectrum for $d>3$}
\label{sec:dgeq3}

In this section we will attempt to extend the $d=3$ DDF construction of the previous section to higher values of $d$. The recursive construction of DDF operators in the last section hinged on the fact that the conformal lowering operators lower the spin of the transverse and longitudinal operators (with an additional contact term present in the latter case) as shown in equation \eqref{LTUcommutators}. This fact carries over unchanged for $d>3$ so that one too can recursively build DDF operators of the form \eqref{cAnsatz}, although the coefficients and precise summation limits grow increasingly messy to write out in full. What this argument shows is that for any $d$ we can define a notion of DDF operators $A_{\ell j}^i$ with the same features and deficiencies as the $d=3$ DDF operators. As for $d=3$, these operators carry a spacetime index $i$ that only runs over $D-2$ transverse, spatial directions, and they are built from top-level oscillators with $n=\ell$. 

In this section we will study the spectra built from the DDF operators $A_{\ell j}^i$ for $d>3$. As in equation \eqref{grading}, the spectrum is graded according to the sum $L$ of $\ell$ quantum numbers, and the constant term in the radial Hamiltonian is determined from the location of the first pole in the BG amplitude at $s=-d$:
\begin{align}
H_\text{pos}  = P^2+ 
\sum_{\ell=1}^\infty
\sum_{j=1}^{g(d,\ell)}
\ell
\sum_{i=1}^{D-2}
(A_{\ell j}^i)^\dagger\, A^i_{\ell j}-d
\equiv
P^2 +\widehat{L} -d
\,.
\end{align}
Two general properties of the DDF spectra so constructed are:

--- All odd-$L$ levels are empty when $d$ is even. This follows from the fact that worldvolume singlets are constructed by contracting DDF operators with the invariant tensors, which are the Kronecker and Levi-Civita symbols, both of which have an even number of indices when $d$ is even.

--- The spectra at tachyonic levels are universal for all $d$. Phrased differently, given some fixed value $L_\ast$, the same irreps will appear at level $L=L_\ast$ for all $d>L_\ast$. This follows from the fact that the Levi-Civita symbol is unavailable for levels $L<d$, so that worldvolume singlets are built solely from the Kronecker symbol, whose contractions are insensitive to $d$.

\subsection{DDF spectrum for $d=4$}

From the general formula \eqref{g(d,ell)} for the number of spin-$\ell$ spherical harmonics in $d$ dimensions, we see that for $d=4$ this number equals
\begin{align}
g(4,\ell)=(\ell+1)^2\,.
\end{align}
The square on the right-hand side reflects the fact that spin-$\ell$ spherical harmonics in $d=4$ dimensions can be built from two copies of spin-$\frac{\ell}{2}$ representations of $SU(2)$, in accordance with the isomorphism
\begin{align}
\label{d4isomorphism}
SO(4) \simeq \frac{SU(2)\times SU(2)}{\mathbb{Z}_2}\,.
\end{align}
One can use this isomorphism to build up the $d=4$ BG spectrum using standard $SU(2)$ quantum numbers by allowing half-integer spin. At the first non-empty excited level $L=2$, in the basis $\ket{m_L,m_R;m_L',m_R'}$, a worldvolume singlet is built from two spin-one particles in the linear combination
\begin{align}
\frac{1}{2}\bigg(
\left|\frac{1}{2},\frac{1}{2};
-\frac{1}{2},-\frac{1}{2}
\right>
-\left|\frac{1}{2},-\frac{1}{2};
-\frac{1}{2},\frac{1}{2}
\right>
-\left|-\frac{1}{2},\frac{1}{2};
\frac{1}{2},-\frac{1}{2}
\right>
+\left|-\frac{1}{2},-\frac{1}{2};
\frac{1}{2},\frac{1}{2}
\right>
\bigg)\,.
\end{align}
The next non-empty excited level is the massless level $L=4$. At this level, a worldvolume singlet can be built from two spin-two particles, from one spin-two and two spin-one particles, or from four spin-one particles in different ways with three types of symmetries under $S_4$. Retaining the notation where a dot inside a Young tableau indicates a traceful representation while an absent dot indicates a traceless representation, the index symmetries and representations of these worldvolume singlets are given by
\begin{align}
(2,2):&
\hspace{10mm}
\begin{matrix}
\text{\scalebox{0.6}{
\begin{tikzpicture}
\draw [very thick] (0,0)--(2,0);
\draw [very thick] (0,1)--(2,1);
\draw [very thick] (0,0)--(0,1);
\draw [very thick] (1,0)--(1,1);
\draw [very thick] (2,0)--(2,1);
\filldraw[black] (0.5,0.5) circle (2pt);
\filldraw[black] (1.5,0.5) circle (2pt);
\end{tikzpicture}}}
\end{matrix}{}_{\,D-2}
=
\begin{matrix}
\text{\scalebox{0.6}{
\begin{tikzpicture}
\draw [very thick] (0,0)--(2,0);
\draw [very thick] (0,1)--(2,1);
\draw [very thick] (0,0)--(0,1);
\draw [very thick] (1,0)--(1,1);
\draw [very thick] (2,0)--(2,1);
\end{tikzpicture}}}
\end{matrix}_{\,D-2}
+
\begin{matrix}
\text{\scalebox{0.6}{
\begin{tikzpicture}
\draw [very thick,white] (0.4,0)--(0.4,1);
\draw [very thick,white] (0.6,0)--(0.6,1);
\filldraw[black] (0.5,0.5) circle (2pt);
\end{tikzpicture}}}
\end{matrix}\,,
\\
(2,1,1):&
\hspace{10mm}\begin{matrix}
\text{\scalebox{0.6}{
\begin{tikzpicture}
\draw [very thick] (0,0)--(1,0);
\draw [very thick] (0,1)--(1,1);
\draw [very thick] (0,0)--(0,1);
\draw [very thick] (1,0)--(1,1);
\filldraw[black] (0.5,0.5) circle (2pt);
\end{tikzpicture}}}
\end{matrix}{}_{\,D-2}
\times
\begin{matrix}
\text{\scalebox{0.6}{
\begin{tikzpicture}
\draw [very thick] (0,0)--(2,0);
\draw [very thick] (0,1)--(2,1);
\draw [very thick] (0,0)--(0,1);
\draw [very thick] (1,0)--(1,1);
\draw [very thick] (2,0)--(2,1);
\filldraw[black] (0.5,0.5) circle (2pt);
\filldraw[black] (1.5,0.5) circle (2pt);
\end{tikzpicture}}}
\end{matrix}{}_{\,D-2}
=
\begin{matrix}
\text{\scalebox{0.6}{
\begin{tikzpicture}
\draw [very thick] (0,0)--(3,0);
\draw [very thick] (0,1)--(3,1);
\draw [very thick] (0,0)--(0,1);
\draw [very thick] (1,0)--(1,1);
\draw [very thick] (2,0)--(2,1);
\draw [very thick] (3,0)--(3,1);
\end{tikzpicture}}}
\end{matrix}_{\,D-2}
+
\begin{matrix}
\text{\scalebox{0.6}{
\begin{tikzpicture}
\draw [very thick] (0,0)--(2,0);
\draw [very thick] (0,1)--(2,1);
\draw [very thick] (0,-1)--(0,1);
\draw [very thick] (0,-1)--(1,-1);
\draw [very thick] (1,-1)--(1,1);
\draw [very thick] (2,0)--(2,1);
\end{tikzpicture}}}
\end{matrix}_{\,D-2}
+2\,
\begin{matrix}
\text{\scalebox{0.6}{
\begin{tikzpicture}
\draw [very thick] (0,0)--(1,0);
\draw [very thick] (0,1)--(1,1);
\draw [very thick] (0,0)--(0,1);
\draw [very thick] (1,0)--(1,1);
\end{tikzpicture}}}
\end{matrix}_{\,D-2}\,,
\\
(1,1,1,1):&
\hspace{10mm}
\begin{matrix}
\text{\scalebox{0.6}{
\begin{tikzpicture}
\draw [very thick] (0,0)--(4,0);
\draw [very thick] (0,1)--(4,1);
\draw [very thick] (0,0)--(0,1);
\draw [very thick] (1,0)--(1,1);
\draw [very thick] (2,0)--(2,1);
\draw [very thick] (3,0)--(3,1);
\draw [very thick] (4,0)--(4,1);
\filldraw[black] (0.5,0.5) circle (2pt);
\filldraw[black] (1.5,0.5) circle (2pt);
\filldraw[black] (2.5,0.5) circle (2pt);
\filldraw[black] (3.5,0.5) circle (2pt);
\end{tikzpicture}}}
\end{matrix}_{\,D-2}
=
\begin{matrix}
\text{\scalebox{0.6}{
\begin{tikzpicture}
\draw [very thick] (0,0)--(4,0);
\draw [very thick] (0,1)--(4,1);
\draw [very thick] (0,0)--(0,1);
\draw [very thick] (1,0)--(1,1);
\draw [very thick] (2,0)--(2,1);
\draw [very thick] (3,0)--(3,1);
\draw [very thick] (4,0)--(4,1);
\end{tikzpicture}}}
\end{matrix}_{\,D-2}
+
\begin{matrix}
\text{\scalebox{0.6}{
\begin{tikzpicture}
\draw [very thick] (0,0)--(2,0);
\draw [very thick] (0,1)--(2,1);
\draw [very thick] (0,0)--(0,1);
\draw [very thick] (1,0)--(1,1);
\draw [very thick] (2,0)--(2,1);
\end{tikzpicture}}}
\end{matrix}_{\,D-2}+
\begin{matrix}
\text{\scalebox{0.6}{
\begin{tikzpicture}
\draw [very thick,white] (0.4,0)--(0.4,1);
\draw [very thick,white] (0.6,0)--(0.6,1);
\filldraw[black] (0.5,0.5) circle (2pt);
\end{tikzpicture}}}
\end{matrix}\,,
\\[3mm]
&
\hspace{10mm}
\begin{matrix}
\text{\scalebox{0.6}{
\begin{tikzpicture}
\draw [very thick] (0,0)--(2,0);
\draw [very thick] (0,1)--(2,1);
\draw [very thick] (0,-1)--(2,-1);
\draw [very thick] (0,-1)--(0,1);
\draw [very thick] (1,-1)--(1,1);
\draw [very thick] (2,-1)--(2,1);
\filldraw[black] (0.5,0.5) circle (2pt);
\filldraw[black] (1.5,0.5) circle (2pt);
\filldraw[black] (0.5,-0.5) circle (2pt);
\filldraw[black] (1.5,-0.5) circle (2pt);
\end{tikzpicture}}}
\end{matrix}{}_{\,D-2}
=
\begin{matrix}
\text{\scalebox{0.6}{
\begin{tikzpicture}
\draw [very thick] (0,0)--(2,0);
\draw [very thick] (0,1)--(2,1);
\draw [very thick] (0,2)--(2,2);
\draw [very thick] (0,0)--(0,2);
\draw [very thick] (1,0)--(1,2);
\draw [very thick] (2,0)--(2,2);
\end{tikzpicture}}}
\end{matrix}{}_{\,D-2}
\,+
\begin{matrix}
\text{\scalebox{0.6}{
\begin{tikzpicture}
\draw [very thick] (0,0)--(2,0);
\draw [very thick] (0,1)--(2,1);
\draw [very thick] (0,0)--(0,1);
\draw [very thick] (1,0)--(1,1);
\draw [very thick] (2,0)--(2,1);
\end{tikzpicture}}}
\end{matrix}{}_{\,D-2}+
\begin{matrix}
\text{\scalebox{0.6}{
\begin{tikzpicture}
\draw [very thick,white] (0.4,0)--(0.4,1);
\draw [very thick,white] (0.6,0)--(0.6,1);
\filldraw[black] (0.5,0.5) circle (2pt);
\end{tikzpicture}}}
\end{matrix}\,,
\\[3mm]
&
\hspace{10mm}
\begin{matrix}
\text{\scalebox{0.6}{
\begin{tikzpicture}
\draw [very thick] (0,0)--(1,0);
\draw [very thick] (0,1)--(1,1);
\draw [very thick] (0,2)--(1,2);
\draw [very thick] (0,3)--(1,3);
\draw [very thick] (0,4)--(1,4);
\draw [very thick] (0,0)--(0,4);
\draw [very thick] (1,0)--(1,4);
\filldraw[black] (0.5,0.5) circle (2pt);
\filldraw[black] (0.5,1.5) circle (2pt);
\filldraw[black] (0.5,2.5) circle (2pt);
\filldraw[black] (0.5,3.5) circle (2pt);
\end{tikzpicture}}}
\end{matrix}{}_{\,D-2}
=
\begin{matrix}
\text{\scalebox{0.6}{
\begin{tikzpicture}
\draw [very thick] (0,0)--(1,0);
\draw [very thick] (0,1)--(1,1);
\draw [very thick] (0,2)--(1,2);
\draw [very thick] (0,3)--(1,3);
\draw [very thick] (0,4)--(1,4);
\draw [very thick] (0,0)--(0,4);
\draw [very thick] (1,0)--(1,4);
\end{tikzpicture}}}
\end{matrix}{}_{\,D-2}
\,.
\end{align}
Proceeding to the next occupied level, the first occupied massive level $L=6$, the number of ways of constructing worldvolume singlets increases further:
\begin{align}
(3,3):
\hspace{3mm}&
\begin{matrix}
\text{\scalebox{0.6}{
\begin{tikzpicture}
\draw [very thick] (0,0)--(2,0);
\draw [very thick] (0,1)--(2,1);
\draw [very thick] (0,0)--(0,1);
\draw [very thick] (1,0)--(1,1);
\draw [very thick] (2,0)--(2,1);
\filldraw[black] (0.5,0.5) circle (2pt);
\filldraw[black] (1.5,0.5) circle (2pt);
\end{tikzpicture}}}
\end{matrix}{}_{\,D-2}\,,
\hspace{44mm}
(3,2,1):
\hspace{3mm}
\begin{matrix}
\text{\scalebox{0.6}{
\begin{tikzpicture}
\draw [very thick] (0,0)--(1,0);
\draw [very thick] (0,1)--(1,1);
\draw [very thick] (0,0)--(0,1);
\draw [very thick] (1,0)--(1,1);
\filldraw[black] (0.5,0.5) circle (2pt);
\end{tikzpicture}}}
\end{matrix}{}_{\,D-2}
\times
\begin{matrix}
\text{\scalebox{0.6}{
\begin{tikzpicture}
\draw [very thick] (0,0)--(1,0);
\draw [very thick] (0,1)--(1,1);
\draw [very thick] (0,0)--(0,1);
\draw [very thick] (1,0)--(1,1);
\filldraw[black] (0.5,0.5) circle (2pt);
\end{tikzpicture}}}
\end{matrix}{}_{\,D-2}
\times
\begin{matrix}
\text{\scalebox{0.6}{
\begin{tikzpicture}
\draw [very thick] (0,0)--(1,0);
\draw [very thick] (0,1)--(1,1);
\draw [very thick] (0,0)--(0,1);
\draw [very thick] (1,0)--(1,1);
\filldraw[black] (0.5,0.5) circle (2pt);
\end{tikzpicture}}}
\end{matrix}{}_{\,D-2}\,,
\\[3mm]
(3,1,1,1):
\hspace{3mm}&
\begin{matrix}
\text{\scalebox{0.6}{
\begin{tikzpicture}
\draw [very thick] (0,0)--(1,0);
\draw [very thick] (0,1)--(1,1);
\draw [very thick] (0,0)--(0,1);
\draw [very thick] (1,0)--(1,1);
\filldraw[black] (0.5,0.5) circle (2pt);
\end{tikzpicture}}}
\end{matrix}{}_{\,D-2}
\times
\begin{matrix}
\text{\scalebox{0.6}{
\begin{tikzpicture}
\draw [very thick] (0,0)--(3,0);
\draw [very thick] (0,1)--(3,1);
\draw [very thick] (0,0)--(0,1);
\draw [very thick] (1,0)--(1,1);
\draw [very thick] (2,0)--(2,1);
\draw [very thick] (3,0)--(3,1);
\filldraw[black] (0.5,0.5) circle (2pt);
\filldraw[black] (1.5,0.5) circle (2pt);
\filldraw[black] (2.5,0.5) circle (2pt);
\end{tikzpicture}}}
\end{matrix}{}_{\,D-2}\,,
\hspace{20mm}
(2,2,2):
\hspace{3mm}
\begin{matrix}
\text{\scalebox{0.6}{
\begin{tikzpicture}
\draw [very thick] (0,0)--(3,0);
\draw [very thick] (0,1)--(3,1);
\draw [very thick] (0,0)--(0,1);
\draw [very thick] (1,0)--(1,1);
\draw [very thick] (2,0)--(2,1);
\draw [very thick] (3,0)--(3,1);
\filldraw[black] (0.5,0.5) circle (2pt);
\filldraw[black] (1.5,0.5) circle (2pt);
\filldraw[black] (2.5,0.5) circle (2pt);
\end{tikzpicture}}}
\end{matrix}{}_{\,D-2}\,,
\\[3mm]
(2,2,1,1):
\hspace{3mm}&
2\,\begin{matrix}
\text{\scalebox{0.6}{
\begin{tikzpicture}
\draw [very thick] (0,0)--(2,0);
\draw [very thick] (0,1)--(2,1);
\draw [very thick] (0,0)--(0,1);
\draw [very thick] (1,0)--(1,1);
\draw [very thick] (2,0)--(2,1);
\filldraw[black] (0.5,0.5) circle (2pt);
\filldraw[black] (1.5,0.5) circle (2pt);
\end{tikzpicture}}}
\end{matrix}{}_{\,D-2}
\times
\begin{matrix}
\text{\scalebox{0.6}{
\begin{tikzpicture}
\draw [very thick] (0,0)--(2,0);
\draw [very thick] (0,1)--(2,1);
\draw [very thick] (0,0)--(0,1);
\draw [very thick] (1,0)--(1,1);
\draw [very thick] (2,0)--(2,1);
\filldraw[black] (0.5,0.5) circle (2pt);
\filldraw[black] (1.5,0.5) circle (2pt);
\end{tikzpicture}}}
\end{matrix}{}_{\,D-2}\,,
\hspace{3mm}
2\,\begin{matrix}
\text{\scalebox{0.6}{
\begin{tikzpicture}
\draw [very thick] (0,0)--(1,0);
\draw [very thick] (0,1)--(1,1);
\draw [very thick] (0,-1)--(1,-1);
\draw [very thick] (0,-1)--(0,1);
\draw [very thick] (1,-1)--(1,1);
\filldraw[black] (0.5,0.5) circle (2pt);
\filldraw[black] (0.5,-0.5) circle (2pt);
\end{tikzpicture}}}
\end{matrix}{}_{\,D-2}
\times
\begin{matrix}
\text{\scalebox{0.6}{
\begin{tikzpicture}
\draw [very thick] (0,0)--(1,0);
\draw [very thick] (0,1)--(1,1);
\draw [very thick] (0,-1)--(1,-1);
\draw [very thick] (0,-1)--(0,1);
\draw [very thick] (1,-1)--(1,1);
\filldraw[black] (0.5,0.5) circle (2pt);
\filldraw[black] (0.5,-0.5) circle (2pt);
\end{tikzpicture}}}
\end{matrix}{}_{\,D-2}
\\[3mm]
(2,1,1,1,1):
\hspace{3mm}&
\begin{matrix}
\text{\scalebox{0.6}{
\begin{tikzpicture}
\draw [very thick] (0,0)--(1,0);
\draw [very thick] (0,1)--(1,1);
\draw [very thick] (0,0)--(0,1);
\draw [very thick] (1,0)--(1,1);
\filldraw[black] (0.5,0.5) circle (2pt);
\end{tikzpicture}}}
\end{matrix}{}_{\,D-2}
\times
\begin{matrix}
\text{\scalebox{0.6}{
\begin{tikzpicture}
\draw [very thick] (0,0)--(4,0);
\draw [very thick] (0,1)--(4,1);
\draw [very thick] (0,0)--(0,1);
\draw [very thick] (1,0)--(1,1);
\draw [very thick] (2,0)--(2,1);
\draw [very thick] (3,0)--(3,1);
\draw [very thick] (4,0)--(4,1);
\filldraw[black] (0.5,0.5) circle (2pt);
\filldraw[black] (1.5,0.5) circle (2pt);
\filldraw[black] (2.5,0.5) circle (2pt);
\filldraw[black] (3.5,0.5) circle (2pt);
\end{tikzpicture}}}
\end{matrix}_{\,D-2}\,,
\hspace{3mm}
\begin{matrix}
\text{\scalebox{0.6}{
\begin{tikzpicture}
\draw [very thick] (0,0)--(1,0);
\draw [very thick] (0,1)--(1,1);
\draw [very thick] (0,0)--(0,1);
\draw [very thick] (1,0)--(1,1);
\filldraw[black] (0.5,0.5) circle (2pt);
\end{tikzpicture}}}
\end{matrix}{}_{\,D-2}
\times
\begin{matrix}
\text{\scalebox{0.6}{
\begin{tikzpicture}
\draw [very thick] (0,0)--(3,0);
\draw [very thick] (0,1)--(3,1);
\draw [very thick] (0,-1)--(0,1);
\draw [very thick] (1,-1)--(1,1);
\draw [very thick] (2,0)--(2,1);
\draw [very thick] (3,0)--(3,1);
\draw [very thick] (0,-1)--(1,-1);
\filldraw[black] (0.5,0.5) circle (2pt);
\filldraw[black] (1.5,0.5) circle (2pt);
\filldraw[black] (2.5,0.5) circle (2pt);
\filldraw[black] (0.5,-0.5) circle (2pt);
\end{tikzpicture}}}
\end{matrix}_{\,D-2}\,,
\\ \nonumber
&
\begin{matrix}
\text{\scalebox{0.6}{
\begin{tikzpicture}
\draw [very thick] (0,0)--(1,0);
\draw [very thick] (0,1)--(1,1);
\draw [very thick] (0,0)--(0,1);
\draw [very thick] (1,0)--(1,1);
\filldraw[black] (0.5,0.5) circle (2pt);
\end{tikzpicture}}}
\end{matrix}{}_{\,D-2}
\times
\begin{matrix}
\text{\scalebox{0.6}{
\begin{tikzpicture}
\draw [very thick] (0,0)--(2,0);
\draw [very thick] (0,1)--(2,1);
\draw [very thick] (0,-1)--(2,-1);
\draw [very thick] (0,-1)--(0,1);
\draw [very thick] (1,-1)--(1,1);
\draw [very thick] (2,-1)--(2,1);
\filldraw[black] (0.5,0.5) circle (2pt);
\filldraw[black] (1.5,0.5) circle (2pt);
\filldraw[black] (0.5,-0.5) circle (2pt);
\filldraw[black] (1.5,-0.5) circle (2pt);
\end{tikzpicture}}}
\end{matrix}{}_{\,D-2}\,,
\hspace{3mm}
\begin{matrix}
\text{\scalebox{0.6}{
\begin{tikzpicture}
\draw [very thick] (0,0)--(1,0);
\draw [very thick] (0,1)--(1,1);
\draw [very thick] (0,0)--(0,1);
\draw [very thick] (1,0)--(1,1);
\filldraw[black] (0.5,0.5) circle (2pt);
\end{tikzpicture}}}
\end{matrix}{}_{\,D-2}
\times
\begin{matrix}
\text{\scalebox{0.6}{
\begin{tikzpicture}
\draw [very thick] (0,0)--(2,0);
\draw [very thick] (0,1)--(2,1);
\draw [very thick] (0,-2)--(0,1);
\draw [very thick] (1,-2)--(1,1);
\draw [very thick] (2,0)--(2,1);
\draw [very thick] (0,-1)--(1,-1);
\draw [very thick] (0,-2)--(1,-2);
\filldraw[black] (0.5,0.5) circle (2pt);
\filldraw[black] (0.5,-0.5) circle (2pt);
\filldraw[black] (0.5,-1.5) circle (2pt);
\filldraw[black] (1.5,0.5) circle (2pt);
\end{tikzpicture}}}
\end{matrix}{}_{\,D-2}\,,
\\
(1,1,1,1,1,1):
\hspace{3mm}&
\begin{matrix}
\text{\scalebox{0.6}{
\begin{tikzpicture}
\draw [very thick] (0,0)--(6,0);
\draw [very thick] (0,1)--(6,1);
\draw [very thick] (0,0)--(0,1);
\draw [very thick] (1,0)--(1,1);
\draw [very thick] (2,0)--(2,1);
\draw [very thick] (3,0)--(3,1);
\draw [very thick] (4,0)--(4,1);
\draw [very thick] (5,0)--(5,1);
\draw [very thick] (6,0)--(6,1);
\filldraw[black] (0.5,0.5) circle (2pt);
\filldraw[black] (1.5,0.5) circle (2pt);
\filldraw[black] (2.5,0.5) circle (2pt);
\filldraw[black] (3.5,0.5) circle (2pt);
\filldraw[black] (4.5,0.5) circle (2pt);
\filldraw[black] (5.5,0.5) circle (2pt);
\end{tikzpicture}}}
\end{matrix}_{\,D-2}\,,
\hspace{3mm}
\begin{matrix}
\text{\scalebox{0.6}{
\begin{tikzpicture}
\draw [very thick] (0,0)--(4,0);
\draw [very thick] (0,1)--(4,1);
\draw [very thick] (0,-1)--(0,1);
\draw [very thick] (1,-1)--(1,1);
\draw [very thick] (2,-1)--(2,1);
\draw [very thick] (3,0)--(3,1);
\draw [very thick] (4,0)--(4,1);
\draw [very thick] (0,-1)--(2,-1);
\filldraw[black] (0.5,0.5) circle (2pt);
\filldraw[black] (1.5,0.5) circle (2pt);
\filldraw[black] (2.5,0.5) circle (2pt);
\filldraw[black] (3.5,0.5) circle (2pt);
\filldraw[black] (0.5,-0.5) circle (2pt);
\filldraw[black] (1.5,-0.5) circle (2pt);
\end{tikzpicture}}}
\end{matrix}_{\,D-2}\,,
\hspace{3mm}
\begin{matrix}
\text{\scalebox{0.6}{
\begin{tikzpicture}
\draw [very thick] (0,0)--(3,0);
\draw [very thick] (0,1)--(3,1);
\draw [very thick] (2,0)--(2,1);
\draw [very thick] (0,-3)--(0,1);
\draw [very thick] (1,-3)--(1,1);
\draw [very thick] (3,0)--(3,1);
\draw [very thick] (0,-1)--(1,-1);
\draw [very thick] (0,-2)--(1,-2);
\draw [very thick] (0,-3)--(1,-3);
\filldraw[black] (0.5,0.5) circle (2pt);
\filldraw[black] (1.5,0.5) circle (2pt);
\filldraw[black] (2.5,0.5) circle (2pt);
\filldraw[black] (0.5,-0.5) circle (2pt);
\filldraw[black] (0.5,-1.5) circle (2pt);
\filldraw[black] (0.5,-2.5) circle (2pt);
\end{tikzpicture}}}
\end{matrix}_{\,D-2}\,,
\hspace{3mm}
\begin{matrix}
\text{\scalebox{0.6}{
\begin{tikzpicture}
\draw [very thick] (0,1)--(0,-2);
\draw [very thick] (1,1)--(1,-2);
\draw [very thick] (2,1)--(2,-2);
\draw [very thick] (0,1)--(2,1);
\draw [very thick] (0,0)--(2,0);
\draw [very thick] (0,-1)--(2,-1);
\draw [very thick] (0,-2)--(2,-2);
\filldraw[black] (0.5,0.5) circle (2pt);
\filldraw[black] (1.5,0.5) circle (2pt);
\filldraw[black] (0.5,-0.5) circle (2pt);
\filldraw[black] (1.5,-0.5) circle (2pt);
\filldraw[black] (0.5,-1.5) circle (2pt);
\filldraw[black] (1.5,-1.5) circle (2pt);
\end{tikzpicture}}}
\end{matrix}_{\,D-2}\,.
\end{align}
$L=6$ being a massive level, the little group is $SO(D-1)$. And multiplying out the irreps with the Littlewood-Richardson rule and separating trace pieces, one discovers that in fact the spectrum does recombine into $SO(D-1)$ irreps, namely those listed in equation \eqref{d4L6} in Appendix \ref{appendix:Irreps4d}. As shown in that same appendix, irrep recombination can be observed empirically to hold for the next levels also.

\subsection{Recombination failure and success for $d>4$}

The DDF constructions for $d=3$ and $d=4$ can straightforwardly be extended to $d>4$. One qualitative difference does appear for $d>4$ in that the worldvolume sign factor $\sigma_{n\ell}$ for the normal mode commutator \eqref{bbCommutator} can be positive also in instances where $n\neq \ell$. E.g. for $d=5$, $\sigma_{n\ell}=+1$ whenever $\ell \neq n-2$; and for $d=6$, $\sigma_{n\ell}=+1$ for $\ell=n$ \emph{and} for $\ell=n-4$. Hence, one could consider the possibility of additional DDF operators not built exclusively from $\ell=n$ oscillators, although we will not pursue this possibility in this paper but will restrict ourselves to the minimal construction where the DDF sector is built from top-level oscillators only.

In Appendix \ref{appendix:Irreps} we list the states built up according to this minimal DDF construction for levels $L\leq 11$ for $d\leq 8$. The states are obtained by the same procedure as we detailed more explicitly for $d=3$ and $d=4$: 

--- Consider all integer partitions $\ell_1+\ell_2+...$ of $L$ for which the tensor product of spin-$\ell_1$, spin-$\ell_2$, ... representations of $SO(d)$ contains a singlet.

--- From the index symmetry of the singlets, determine the traceful $GL(D-2)$ representation associated to each fixed value of spin $\ell_i$.

--- Multiply out the $GL(D-2)$ representations and decompose into traceless pieces to obtain a sum over $SO(D-2)$ irreps.

--- Recombine the $SO(D-2)$ irreps into $SO(D-1)$ irreps when possible. 

A failure of recombination is equivalent to the statement that the $SO(D-2)$ irreps can only be written as a sum of $SO(D-1)$ irreps if some of the latter carry negative coefficients. Such negative terms are marked in red in Appendix \ref{appendix:Irreps}. 

For the massive levels with $L>d$, positive recombination is a necessary requirement for Lorentz covariance. We observe that at all checked levels for even $d$, this requirement is satisfied. For odd $d>3$, however, this check fails. For $d=5$, there is a single negative-coefficient scalar irrep at $L=7$, while massive level recombination otherwise appears to be satisfied. And for $d=7$, two irreps with negative coefficients appear at level $L=9$. Further tests of irrep recombination suggest a general pattern where for $d=3+2n_d$ with $n_d\in \mathbb{N}_0$, irrep recombination fails at the massive levels $L=d+2n_L$ with $1\leq n_L \leq \lceil n_d/2\rceil $.

Since the observed massive-level recombination failures all transpire at odd levels of $L$, one possible remedy would be to consider, instead of a spectrum built of $SO(d)$ worldvolume singlets, an alternative spectrum built from $O(d)$ worldvolume singlets, indicative of unoriented branes. However, such a proposed explanation suffers from the deficiency of not reducing at $d=1$ to the known baseline of open string theory, whose spectrum does carry physical states at odd levels. Moreover, an $O(d)$ projection would eliminate all the odd levels of $d=3$, where recombination does succeed, and would provide no account for the fact that among all the massive odd levels for $d=5$, the recombination failure is confined to a single negative scalar irrep at $L=7$.

A more tantalizing explanation is that the stated DDF construction is incomplete and lacks additional content that grows with $d$. But this paper will refrain from further speculations in this direction.

\section{Hyperbolic bulk formulation for odd $d$}
\label{sec:hyperbolic}
In order to derive the Brower-Goddard dual model via a vacuum-to-vacuum matrix element in Section \ref{sec:Derivation}, we needed a logarithmic Fubini-Veneziano operator. In string theory, a logarithmic propagator for the spacetime fields is obtained from a standard, local two-derivative theory on the worldsheet. But for even $d>2$, such a propagator requires a higher-derivative worldvolume theory, and for odd $d>2$ a non-local kinetic term is needed. In the present section, however, we will see how the non-local dynamics admit an interpretation as the effective boundary dynamics of a local theory on a hyperbolic bulk extension of the worldvolume.

The idea of interpreting non-local dynamics as the boundary behavior of a higher-dimensional local theory is by no means new and makes up the heart of the \emph{Caffarelli-Silvestre extension theorem} \cite{Caffarelli:2007eci}. The purpose of this section is to use this idea to re-derive the raw Hilbert space oscillators $a_{n\ell j}^\mu$ under this alternate viewpoint and see how the precise commutator coefficients $\kappa_{n\ell}$ in \eqref{kappanell} emerge under the hyperbolic bulk perspective, where the dynamical objects of the BG theory are identified with open branes subject to Neumann boundary conditions. 

The idea of worldvolume theories containing factors of AdS in their geometry is also well-attested historically \cite{Aharony:1998xz,Bachas:2000fr,Karch:2000gx}, and on a mathematical level, many of the equations in this section are familiar AdS/CFT formulas and we will recover (up to a normalization convention) several formulas from Ref. \cite{Andrade:2011dg}, which studied scalar fields with Neumann boundary conditions in global AdS. 

In the present case, however, we still take the target space to be Minkowski spacetime, and the hyperbolic formulation we will study in this section applies to string theory too, where it simply amounts to locally choosing the auxiliary metric to be AdS${}_2$. The manipulations of the present section therefore do not constitute evidence that the BG model must be interpreted literally as a theory of hyperbolic bulk-extended worldvolumes, though they do provide evidence that the BG model admits a local formulation and that the odd-$d$ models should be interpreted as models for open branes. This interpretation is pursued further in the next section where we will develop five-point monodromy and KLT relations for the model.

In this section we first specify the bulk action and regularization procedure that will enable us to recover the oscillators and commutators that we obtained from the BG amplitudes in Section \ref{sec:Derivation}. Then we compute the boundary and bulk correlators, before working out the normal mode expansion, and finally we determine the associated normal mode commutators.

\subsection{Bulk action and regularization}
Under the bulk-extended perspective, we interpret the Fubini-Veneziano operator as the limiting value of a bulk field $\Phi^\mu(y,x)$ valued over $\mathbb{R}\times\mathbb{R}^d$,
\begin{align}
Q^\mu(x) = \Phi^\mu(0,x)\,.
\end{align}
We take the dynamics of the bulk fields to be governed by a standard, local two-derivative action in AdS:
\begin{align}
S_0 = \frac{1}{2\gamma_d}
\int_0^\infty dy \int_{\mathbb{R}^d}d^dx\,y^{1-d}
\Big[
\partial_y\Phi\cdot
\partial_y\Phi
+
\sum_{a=1}^d
\partial_a \Phi
\cdot
\partial_a \Phi
\Big]\,,
\end{align}
where the action has been normalized by a convenient factor of
\begin{align}
\gamma_d = 2\pi^{d/2}\Gamma(1-\frac{d}{2})\,.
\end{align}
Varying the action produces the bulk equation of motion:
\begin{align}
0 = \partial_y(y^{1-d}\partial_y\Phi)
+y^{1-d}\nabla_x^2\Phi
= y^{1-d}\mathcal{L}_d \Phi\,,
\hspace{15mm}
\mathcal{L}_d
\equiv 
\partial_y^2+\frac{1-d}{y}\partial_y+\nabla_x^2
\,.
\end{align}
A subtlety present for the hyperbolic bulk formulation of the BG model with $d>2$ is that the bulk on-shell action diverges if it is extended all the way to the $y=0$ boundary. To see this, note that imposing a cutoff at $y=\epsilon$ results in an on-shell action given by the boundary term
\begin{align}
\label{Sepsilon}
S_\epsilon\big|_\text{on-shell}
=-\frac{1}{2\gamma_d}
\int d^dx\, \epsilon^{1-d}\,
\Phi \cdot \partial_y \Phi\,\big|_{y=\epsilon}\,.
\end{align}
Meanwhile, the solution to the equation of motion, which we explicitly compute in Subsection \ref{subsec:normal}, can be shown to admit an expansion at small $y$ of the form
\begin{align}
\Phi^\mu
=
\sum_{k\geq 0}a_k^\mu(x)\,y^{2k}
+
y^d\sum_{k\geq 0}b_k^\mu(x)\,y^{2k}\,.
\end{align}
The first coefficient is $a_0^\mu(x)=Q^\mu(x)$. The cutoff on-shell action \eqref{Sepsilon} therefore admits a finite $\epsilon \rightarrow 0$ limit for $d=1$ but blows up as $\epsilon^{2-d}$ for $d>2$. To obtain a finite $\epsilon\rightarrow 0$ limit, one can introduce the following local counterterms on the boundary surface at $y=\epsilon$, whose induced metric and Laplacian are given by $h_{ab}=\epsilon^{-2}\delta_{ab}$ and $\nabla^2_h=\epsilon^2\nabla^2_x$, 
\begin{align}
S_\text{c.t.}
=\frac{1}{2\gamma_d}
\sum_{k=1}^{\frac{d-1}{2}}
\alpha_k
\int_{y=\epsilon}
d^dx\,\sqrt{h}\,\Phi\cdot (\nabla_h^2)^k \Phi\,,
\end{align}
where the coefficients can be computed recursively from the relations
\begin{align}
\alpha_1=\frac{1}{d-2}\,,
\hspace{15mm}
\alpha_k=\frac{1}{d-2k}
\sum_{i=1}^{k-1}\alpha_i\alpha_{k-i}\,.
\end{align}
The reader is referred to Ref. \cite{Papadimitriou:2010as} for more details on how to determine these counter-terms. Based on the inclusion of such counterterms, one can conveniently define an operator $R_\epsilon$ that acts on functions on the hyperbolic bulk as
\begin{align}
R_\epsilon[f]
=
-\frac{1}{\gamma_d} 
\Big[\epsilon^{1-d}\partial_y
-\sum_{k=1}^{\frac{d-1}{2}}
\alpha_k\,\epsilon^{2k-d}
(\nabla^2_x)^k\Big]f(y,x)\big|_{y\rightarrow \epsilon}\,.
\end{align}
We will use this operator in computing finite, regulated correlators, in the next subsection. See \cite{Gubser:2019uyf} for a discussion of the requisite counter-terms in the non-local type of theory induced on the boundary.

\subsection{Correlators}
We will now show that the bulk dynamics introduced in the previous subsection produces a logarithmic propagator for the $Q^\mu$ boundary field:
\begin{align}
\label{QQ}
\left<Q^\mu(x)\,Q^\nu(x')\right>_c
=-\eta^{\mu\nu}
\log\frac{|x-x'|^2}{R^2}\,,
\end{align}
where $R$ is an unspecified length scale. We first compute the connected bulk-boundary correlator between $\Phi$ and $Q^\mu$. Integration by parts with respect to the action $S=S_0+S_\text{c.t.}$ gives
\begin{align}
0=\int D\Phi\,
\frac{\delta}{\delta \Phi^\mu(y,x)}\,Q^\nu(x')\,e^{-S}\,,
\hspace{10mm}
0 = \int D\Phi
\frac{\delta}{\delta Q^\mu(x)}
\,Q^\nu(x')\,e^{-S}\,,
\end{align}
from which one finds that
\begin{align}
\label{diffEq}
\mathcal{L}_d
\left<\Phi^\mu(y,x)\,Q^\nu(x')\right>_c=\,&0
\hspace{10mm}
\text{ for }y>0\,,
\\[2mm]
\label{boundaryConds}
\lim_{\epsilon\rightarrow 0}
R_\epsilon\big[\left<\Phi^\mu(y,x)\,Q^\nu(x')\right>_c
\big]=\,&\eta^{\mu\nu}\delta^{(d)}(x-x')\,.
\end{align}
The differential equation \eqref{diffEq} subject to the boundary condition \eqref{boundaryConds} has a simple solution given up to an additive constant, which we can label $\log R^2$, as
\begin{align}
\label{PhiQ}
\left<\Phi^\mu(y,x)\,Q^\nu(x')\right>_c
= - \eta^{\mu\nu}\log \frac{|x-x'|^2+y^2}{R^2}\,.
\end{align}
Taking the $y\rightarrow 0$ limit of \eqref{PhiQ} produces the advertised result \eqref{QQ}.

\subsection{Bulk-bulk correlator}

While the bulk-boundary correlator of the previous subsection provides a quick path to deriving the logarithmic boundary correlator, with a bit more work one can derive bulk-bulk correlators, which in fact admit simple analytic closed-form expressions and provide an opportunity to quantify the differences between correlations for harmonic extensions of the boundary fields and for fluctuating bulk fields.

The harmonic extension $\Phi_\text{h}^\mu(y,x)$ of $Q^\mu(x)$ is the unique solution to the bulk equation of motion with boundary conditions that $\lim_{y\rightarrow 0}\Phi_\text{h}^\mu(y,x)=Q^\mu(x)$ and no power-law divergences at infinity. The general solution can be expressed as a convolution
\begin{align}
\label{PhihFormula}
\Phi_\text{h}^\mu(y,x)
=\int_{\mathbb{R}^d}
d^dx'K^{(d)}(y,x;x')\,Q^\mu(x')\,,
\end{align}
where $K^{(d)}$ is the solution to the bulk equation of motion with a delta-function limit,
\begin{align}
\label{Keq}
\mathcal{L}_d  K^{(d)}(y>0,x;x')=0\,,
\hspace{10mm}
\lim_{y\rightarrow 0}
K^{(d)}(y,x;x')=\delta^{(d)}(x-x')\,.
\end{align}
Solving $\eqref{Keq}$, one recovers the well-known AdS/CFT bulk-to-boundary propagator \cite{Freedman:1998tz},
\begin{align}
K^{(d)}(y,x;x')
=
\frac{\Gamma(d)}{\pi^{d/2}\Gamma(d/2)}
\Big(\frac{y}{|x-x'|^2+y^2}\Big)^d\,.
\end{align}
To determine the two-point correlator for the harmonic extension, one can apply the formula \eqref{PhihFormula} and invoke the boundary correlator \eqref{QQ} to find the formula
\begin{align}
\left<\Phi_\text{h}^\mu(y,x)\,
\Phi_\text{h}^\nu(y',x')\right>_c
=\,&
\eta^{\mu\nu}\,G_\text{h}(y,x;y',x')\,,
\\[2mm]
G_\text{h}(y,x;y',x')=\,&\int d^dx_1\int d^dx_2\,
K^{(d)}(y,x;x_1)\,
K^{(d)}(y',x';x_2)
\bigg(- \log\frac{|x_1-x_2|^2}{R^2}\bigg)
\\ \nonumber
=\,&\int d^dx_2
K^{(d)}(y',x';x_2)
\bigg(- \log\frac{|x-x_2|^2+y^2}{R^2}\bigg)\,.
\end{align}
The integral can in fact be carried out analytically. Introducing the notation
\begin{align}
R_\pm^2 = |x-x'|^2+(y\pm y')^2\,,
\end{align}
the odd-$d$ two-point function of the harmonic extension evaluates to
\begin{align}
\label{phihphih}
G_\text{h}(y,x;y',x')
= 
- \log \frac{R_+^2}{R^2}
+\sum_{k=1}^{\frac{d-1}{2}}
c_k (\frac{yy'}{R_+^2})^{k}\,,
\hspace{10mm}
c_k = \frac{4^k\Gamma(\frac{d-1}{2})\Gamma(d-k)}{2k\Gamma(d-1)\Gamma(\frac{d+1}{2}-k)}\,.
\end{align}
This equation was also obtained earlier in Refs. \cite{yang2019sharp,tian2021family}; see also \cite{Casher:2003gc} for more details on harmonic scalars in hyperbolic space and \cite{Bros:2010wa} for a derivation of the dS analog of equation \eqref{phihphih}. 

Let us next consider the Green's function for the Neumann field $\Phi_\text{N}^\mu$,
\begin{align}
\left<\Phi_\text{N}^\mu(y,x)\,
\Phi_\text{N}^\nu(y',x')\right>_c = \eta^{\mu\nu}\,G_\text{N}(y,x;y',x')\,.
\end{align}
Since the fluctuations about the harmonic extension obey a homogeneous Dirichlet condition, we can obtain the Neumann Green's function from the equation
\begin{align}
G_\text{N}
=
G_\text{h}
+G_\text{D}^{(d)}\,,
\end{align}
where $G_\text{D}^{(d)}$ is the Dirichlet Green's function satisfying the equation
\begin{align}
-y^2\,\mathcal{L}_d\,G_D^{(d)}(y,x;y',x')
=\gamma_d\,y^{d+1}\,\delta(y-y')\,\delta^{(d)}(x-x')\,,
\end{align}
subject to the Dirichlet boundary condition 
\begin{align}
\lim_{y\rightarrow 0}\,G_\text{D}^{(d)}(y,x;y',x')=0\,.
\end{align}
Solving this Dirichlet problem and adding the solution to $G_\text{h}$, we find that
\begin{align}
\label{phiNphiN}
G_\text{N}(y,x;y',x')
= -\frac{1}{2} \log \frac{R_+^2R_-^2}{R^4}
+\frac{1}{2}\sum_{k=1}^{\frac{d-1}{2}}
c_k (yy')^k
\Big[\frac{1}{(R_+)^{2k}}+\frac{(-1)^k}{(R_-)^{2k}}\Big]
\,.
\end{align}
See Refs. \cite{Solodukhin:1998ec,Haba:2006hw,cohl2012fourier,Fichet:2021xfn} for more details on Dirichlet and Neumann Green's functions in hyperbolic space. 

Since both bulk correlators \eqref{phihphih} and \eqref{phiNphiN} tend to \eqref{QQ} as $y$ and $y'$ tend to zero, these equations do not select either type of bulk extension as providing a preferred hyperbolic description of the BG model.

\subsection{Normal modes}
\label{subsec:normal}
In backwards engineering the raw Hilbert space needed to reproduce the BG dual model of Section \ref{sec:Derivation}, we uncovered a set of oscillators $a_{n\ell j}^\mu$ carrying a radial index $n$ and spherical harmonic labels $\ell$ and $j$, with $\ell$ subject to the conditions that $0\leq \ell \leq n$ and $n-\ell \in 2\mathbb{N}_0$. In this subsection, we will see how these conditions are recovered from the bulk perspective. 

To this end, let us introduce new bulk coordinates given by
\begin{align}
r= \rho \sin\theta\,,
\hspace{10mm}
y=\rho\cos\theta\,,
\hspace{10mm}
\rho = \sqrt{r^2+y^2}\,,
\hspace{10mm}
t= \log \rho\,.
\end{align}
In these coordinates, the bulk equation of motion is given as
\begin{align}
\label{eom}
0 = 
\bigg(
\partial_t^2
+\frac{1}{(\tan \theta)^{d-1}}
\partial_\theta
(\tan \theta)^{d-1}
\partial_\theta
+\frac{1}{(\sin\theta)^2}
\nabla_{S^{d-1}}^2
\bigg)
\Phi\,.
\end{align}
To identify the normal modes of this equation, we can first write down a solution ansatz that factorizes into factors associated to the different variables. The eigenfunctions of the Laplacian on the unit sphere $S^{d-1}$ are the spherical harmonics $Y_{\ell j}(\Omega)$ with $\nabla^2_{S^{d-1}}
Y_{\ell j}=-\ell(\ell+d-2)Y_{\ell j}$, the eigenfunctions of the $\partial_t^2$ operator are decaying and increasing exponentials, which we can parametrize with a non-negative number $n$ (which will later be constrained to be an integer), while we label the as yet undetermined $\theta$-dependent factor of the eigenmode as $F(\theta)$. Our solution ansatzes are thereby given as
\begin{align}
u_{n\ell j}(t,\theta,\Omega)=e^{-n t}F(\theta)Y_{\ell j}(\Omega)\,,
\hspace{15mm}
v_{n\ell j}(t,\theta,\Omega)=e^{n t}F(\theta)Y_{\ell j}^\ast(\Omega)\,.
\end{align}
Letting $w_d(\theta)=(\tan\theta)^{d-1}$, the equation of motion \eqref{eom} then reduces to
\begin{align}
0=\bigg(\frac{d}{d\theta}w_d(\theta)\frac{d}{d\theta}
+
w_d(\theta)\,n^2-w_d(\theta)\frac{\ell(\ell+d-2)}{\sin^2\theta}\bigg)F(\theta)\,.
\end{align}
The general solution to this equation that is regular at $\theta=0$ can be written as
\begin{align}
F(\theta)=(\sin\theta)^\ell\,{}_2F_1\Big[\Big\{\frac{\ell-n}{2},
\frac{\ell+n}{2}\Big\}
;
\Big\{\ell+\frac{d}{2}\Big\};
(\sin\theta)^2
\Big]\,.
\end{align}
Alternatively, using the  connection formula for the hypergeometric function, the solution can be written as
\begin{align}
\frac{F(\theta)}{(\sin\theta)^\ell}=\,&
A_{n\ell}\,
{}_2F_1\Big[\Big\{
\frac{\ell-n}{2},
\frac{\ell+n}{2}\Big\}
;\Big\{1-\frac{d}{2}\Big\};\cos^2\theta\Big]
\\ \nonumber
&+
B_{n\ell}\,
(\cos\theta)^d\,
{}_2F_1\Big[\Big\{
\frac{\ell+n+d}{2},
\frac{\ell-n+d}{2}\Big\}
;\Big\{1+\frac{d}{2}\Big\};\cos^2\theta]\,,
\end{align}
where the two sets of coefficients are given by
\begin{align}
\label{AandB}
A_{n\ell} = \frac{\Gamma(\ell+\frac{d}{2})\Gamma(\frac{d}{2})}{\Gamma(\frac{\ell+d+n}{2})\Gamma(\frac{\ell+d-n}{2})}\,,
\hspace{15mm}
B_{n\ell} = \frac{\Gamma(\ell+\frac{d}{2})\Gamma(-\frac{d}{2})}{\Gamma(\frac{\ell-n}{2})\Gamma(\frac{\ell+n}{2})}\,.
\end{align}
Imposing Neumann boundary conditions for the regulated theory amounts to requiring that
\begin{align}
0=\lim_{\epsilon \rightarrow 0}R_\epsilon[ v_{n\ell j}]
\hspace{5mm}
\Leftrightarrow
\hspace{5mm}
0=B_{n\ell}\,.
\end{align}
From the formula for $B_{n\ell}$ in \eqref{AandB}, we see that Neumann boundary conditions amount to the condition that $n-\ell \in 2\mathbb{N}_0$.

\subsection{Commutators}
Adding together the bulk normal modes derived in the previous subsection and including also the zero mode, and turning to a quantized theory by associating creation or annihilation operators to each mode, we obtain the following bulk field mode expansion, which furnishes the bulk expansion of the Fubini-Veneziano operator of Section \ref{sec:Derivation},
\begin{align}
\Phi^\mu(t,\theta,\Omega)
=q^\mu-2iP^\mu t
+i \sum_{n=1}^\infty
\sum_{\substack{0 \leq \ell \leq n \\ n-\ell \in 2\mathbb{N}_0}}
\sum_j [u_{n\ell j}\,a_{n\ell j}^\mu-v_{n\ell j}\,(a_{n\ell j}^\mu)^\dagger]\,.
\end{align}
In this subsection, we will re-derive the oscillator commutation relations from the present hyperbolic bulk perspective. Our starting point is to introduce a conjugate momentum
\begin{align}
\Pi_\mu(t,\theta,\Omega)
\equiv \frac{\partial \mathcal{L}}{\partial (\partial_t \Phi^\mu)}
=\frac{w_d(\theta)}{\gamma_d}\eta_{\mu\nu}\,
\partial_t\Phi^\nu\,,
\end{align}
and to impose the equal-time canonical commutation relation
\begin{align}
\label{canonical}
[\Phi^\mu(t,\theta,\Omega),
\Pi^\nu(t,\theta',\Omega')
]
=\eta^{\mu\nu}\,
\delta(\theta-\theta')\,
\delta_{S^{d-1}}(\Omega,\Omega')\,.
\end{align}
To extract from this relation the commutator relation for the normal modes, one can introduce a renormalized symplectic form defined, for any functions $\varphi_1$ and $\varphi_2$ on the hyperbolic bulk, by
\begin{align}
\label{OmegaDef}
 \Omega_\text{ren}
(\varphi_1,\varphi_2)
\equiv [\epsilon^0]
\frac{1}{\gamma_d}
\int_0^{\theta_\epsilon}
d\theta
\int d\Omega\,w_d(\theta)
[\varphi_1\partial_t\varphi_2
-\varphi_2\partial_t\varphi_1
]\,,
\hspace{10mm}
\theta_\epsilon \equiv \text{arccos}(\epsilon)\,.
\end{align}
This symplectic form allows us to express concisely how the normal mode operators are given in terms of the bulk field:
\begin{align}
\label{aEqs}
a^\mu_{n\ell j}
= \frac{i}{\mathcal{N}_{n\ell}}
\Omega_\text{ren}(v_{n\ell j},\Phi^\mu)\,,
\hspace{15mm}
(a^\mu_{n\ell j})^\dagger
= \frac{i}{\mathcal{N}_{n\ell}}
\Omega_\text{ren}(u_{n\ell j},\Phi^\mu)\,,
\end{align}
where the normalization constants $\mathcal{N}_{n\ell}$ are determined from the normal mode solutions of the previous subsection with $B_{n\ell}=0$,
\begin{align}
F_{n\ell}(\theta) \equiv (\sin\theta)^\ell{}_2F_1\Big[\Big\{
\frac{\ell-n}{2},
\frac{\ell+n}{2}\Big\}
;\Big\{1-\frac{d}{2}\Big\};\cos^2\theta\Big]\,,
\end{align}
via the following regularized integral:
\begin{align}
\label{Nformula}
\mathcal{N}_{n\ell}
=\frac{2n}{\gamma_d}
\,[\epsilon^0]
\int_0^{\theta_\epsilon}
d\theta\,w_d(\theta)\,F_{n\ell}(\theta)^2\,.
\end{align}
Another advantage to the definition \eqref{OmegaDef} of the symplectic form is that, through the use of the canonical commutator relation \eqref{canonical}, a short calculation shows that it leads to the simple identity
\begin{align}
[\Omega_\text{ren}(\varphi_1,\Phi^\mu),
\Omega_\text{ren}(\varphi_2,\Phi^\nu)]
=\eta^{\mu\nu}
\Omega_\text{ren}(\varphi_1,\varphi_2)\,.
\label{OmegaId1}
\end{align}
Another identity that can be checked straightforwardly is the following:
\begin{align}
\Omega_\text{ren}(u_{n\ell j},v_{n'\ell'j'})
=\delta_{nn'}\,\delta_{\ell\ell'}\,\delta_{jj'}\,\mathcal{N}_{n\ell}\,.
\label{OmegaId2}
\end{align}
From the formulas \eqref{aEqs} for the normal mode oscillators, taking the commutator and applying equations \eqref{OmegaId1} and  \eqref{OmegaId2}, we find that 
\begin{align}
[a_{n\ell j}^\mu,(a_{n'\ell'j'}^\nu)^\dagger]
=\eta^{\mu\nu}
\frac{\delta_{nn'}\,\delta_{\ell \ell'}\,\delta_{j j'}}{\mathcal{N}_{n\ell}}\,.
\end{align}
Actually carrying out the renormalized integral \eqref{Nformula} reveals that $\mathcal{N}_{n\ell}=1/\kappa_{n\ell}$ with $\kappa_{n\ell}$ given in equation \eqref{kappanell}. We thereby see that the commutator relation \eqref{aadgger}, which was posited in Section \ref{sec:Derivation} purely as a means to backwards engineer the Brower-Goddard amplitude, emerges naturally in a local theory on AdS.

\section{BG Amplitudes and Causal Diamonds}
\label{sec:5ptAmps}

In this section we will evaluate the five-point BG amplitude by carrying out the associated Koba-Nielsen type integral. Mathematically, the integral has already been evaluated in \cite{Derkachev:2020xib}, where, however, the integral manifested itself as a two-loop QFT integral rather than as a tree-level worldvolume dual model integral. Our purpose in recomputing the integral here is to elucidate the structure of the amplitudes and obtain a representation that is explicitly symmetric in the external momenta. In particular, we will find that the odd-$d$ amplitudes admit a decomposition in terms of causal diamond integrals, each admitting a closed-form expression in terms of matrix hypergeometric functions, plus simpler correction terms.

The idea of carving up the BG integration domain into causal diamonds was inspired in part by the appearance of such diamonds as an integration domain in the context of Caron-Huot's Lorentzian inversion formula \cite{Caron-Huot:2017vep}. Each of the causal diamond integrals will be associated to a causal ordering of the vertex operator insertion points. Writing out insertion points $x$ and $y$ in terms of zero components and $(d-1)$-dimensional vectors,
\begin{align}
x=(x^0,\vec{x})\,,
\hspace{15mm}
y=(y^0,\vec{y})\,,
\end{align}
we use the symbols $x \prec y$ to denote that $x$ is in the causal past of $y$, which means that
\begin{align}
\label{orderingDef}
x \prec y \hspace{10mm}
\Leftrightarrow
\hspace{10mm}
x^0<y^0
\land
|x^0-y^0|^2
>|\vec{x}-\vec{y}|^2\,.
\end{align}
The sum over different causal orderings will turn out to play a role similar to the sum over ordered partial amplitudes in $d=1$ string theory, with the important difference that for $d>1$ the amplitude receives an additional contribution not associated to any causal orderings. We will also see that the causal diamond integrals admit of relations similar to the monodromy and KLT relations of string theory. 

The content of this section is ordered as follows: Subsection \ref{four-point} first evaluates the four-point BG Koba-Nielsen integral and determines its decomposition into causal diamond integrals plus simpler rational corrections as a warm-up before Subsection \ref{subsec:d=3} computes the five-point BG Koba-Nielsen integral by effectuating that same type of decomposition into causal diamond integrals plus corrections; Subsection \ref{subsec:generald} establishes recursive identities relating BG amplitudes with worldvolume dimensions $d$ and $d+2$ and thereby obtains analytic formulas for the BG amplitudes at general odd $d$; Subsection \ref{subsec:monodromy} formulates the BG analogs of the monodromy relations of string partial amplitudes; and Subsection \ref{subsec:KLT} presents formulas relating higher-$d$ BG amplitudes to lower-$d$ causal diamond integrals.

\subsection{Four-point partial BG amplitude for odd $d$}
\label{four-point}
The four-point Brower-Goddard amplitude admits a partial amplitude decomposition obtained by partitioning the integration domain $(\mathbb{R}^d)^4$ for the full amplitude \eqref{intgeneral} according to a prescription given in terms of conformal cross ratios \cite{Bjerrum-Bohr:2024wyw,Jepsen:2025baw}. Under this prescription, the partial amplitude is given by
\begin{align}
\label{A4partial}
\mathcal{A}^\text{($d$,partial)}_4[1234]= \int_{D_{1234}^{(E)}}  d\Omega_4^{(d)}\,\prod_{i=1}^{3}\prod_{j=i+1}^4|x_j-x_i|^{2k_i\cdot k_j} \,,
\end{align}
where the integration domain for a partial amplitude is given by the Euclidean lens
\begin{align}
D_{1234}^{(E)}
= \bigg\{
x_1,x_2,x_3,x_4\in\mathbb{R}^d\,\,\,\bigg|\,\,\,
\frac{|x_{13}|\,|x_{24}|}{|x_{12}|\,|x_{34}|}
\text{ or }
\frac{|x_{24}|\,|x_{13}|}{|x_{23}|\,|x_{41}|}
\text{ is the biggest cross-ratio}
\bigg\}\,.
\end{align}
For odd values of $d$, the integral can be evaluated analytically to produce an explicit formula for the partial amplitude as a meromorphic piece given in terms of gamma functions plus a rational correction \cite{Bjerrum-Bohr:2024wyw}.

Our goal in this subsection is to work out a geometric description of this decomposition and show how, up to a sign factor, the meromorphic piece can be identified with a Lorentzian integral over a causal diamond obtained from a causal ordering of the four operator insertion points as
\begin{align}
\label{DLorentzian}
D_{1234}^{(L)}
= \bigg\{
x_1,x_2,x_3,x_4\in\mathbb{R}^{1,d-1}\,\,\,\bigg|\,\,\,
x_1 \prec x_2 \prec x_3 \prec x_4
\bigg\}\,.
\end{align}
As a first step, let us perform the gauge-fixing choice $x_1=0$, $x_2=x$, $x_3=\hat{e}_1=(1,0,...,0)$, $x_4=\infty$  for the integration variables in \eqref{A4partial}. Furthermore, let us write $x=(x_0,\vec{r})$ and define $v\equiv |\vec{r}|^2$. Carrying out the angular integral for $\vec{r}$, we find that
\begin{align}
\label{partialxv}
\mathcal{A}_4^\text{($d$,partial)}=
\frac{\pi^{\frac{d-1}{2}}}{\Gamma(\frac{d-1}{2})}
\int_0^1 dx_0 
\int_0^{U(x_0)} dv\,v^{\frac{d-3}{2}}\,
\Big(x_0^2+v\Big)^{-d-s/2}
\Big((1-x_0)^2+v\Big)^{-d-t/2}
\,,
\end{align}
where the upper bound of the $v$ integral is set by the function
\begin{align}
U(x_0) \equiv \text{min}\{1-x_0^2,1-(1-x_0)^2\}\,.
\end{align}

\begin{figure}
    \centering
\includegraphics[width=0.45\columnwidth]{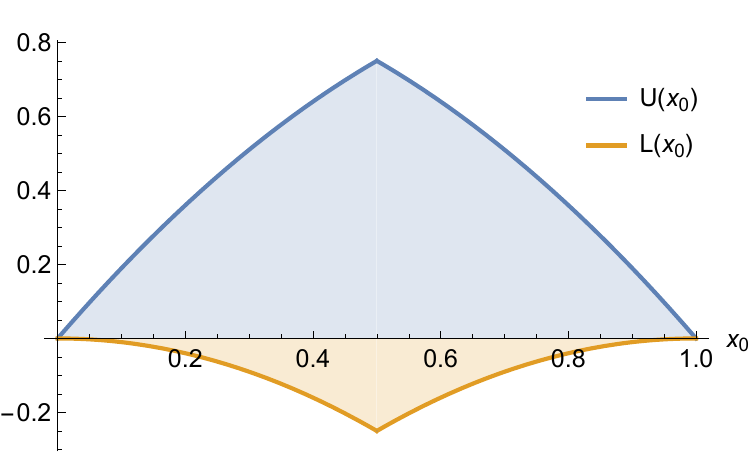}
\caption{Integration domains for the BG four-point partial amplitude. The blue region is the Euclidean lens, whose integral produces the partial amplitude $\mathcal{A}_4^\text{($d$,partial)}$. The orange region is the Lorentzian causal diamond, whose integral produces the meromorphic piece $A_4^\text{($d$,Lor.)}$ up to a sign. The full integral over the orange plus the blue regions produces the rational piece $A_4^\text{($d$,completed)}$.}
\label{fig:4ptDomains} 
\end{figure} 

The upper bound $U(x_0)$ is precisely such that the insides of the two parentheses in \eqref{partialxv} remain less than one. We can similarly derive a lower bound $L(x_0)$ such that the insides remain greater than zero:
\begin{align}
L(x_0) \equiv 
\text{max}\{-x_0^2,-(1-x_0)^2\}\,.
\end{align}
We can now extend the integration region for $v$ all the way down to $L(x_0)$ provided we subtract again the integral over the extra added domain, in accordance with the elementary fact that
\begin{align}
\label{addSubtract}
\int_0^{U(x_0)}dv
=
\int_{L(x_0)}^{U(x_0)}dv
-
\int_{L(x_0)}^0dv\,.
\end{align}
The integral over the second, negative term is (up to a sign) precisely the advertised Lorentzian causal diamond integral, while we may think of the first term as a kind of `completed' integration domain, and so, denoting the integrals over these regions as $\mathcal{A}^\text{($d$,Lor.)}_4$ and $\mathcal{A}_4^\text{($d$,completed)}$, we may write 
\begin{align}
\mathcal{A}_4^\text{($d$,partial)}
=\mathcal{A}_4^\text{($d$,completed)}+(-1)^{\frac{d-1}{2}}\mathcal{A}^\text{($d$,Lor.)}_4\,,
\end{align}
where the $d$-dependent sign factor arises from the factor of $v^{\frac{d-3}{2}}$ in \eqref{partialxv} as $v$ is continued to negative values. This decomposition is depicted graphically on Figure \ref{fig:4ptDomains}. A convenient fact about the completed integral is that in the variables
\begin{align}
P \equiv x_0^2+v \,,
\hspace{15mm}
Q \equiv (1-x_0)^2+v \,,
\end{align}
the integration domain is simply the unit square. The Jacobian determinant for the change of variables is simply one half, and we find that
\begin{align}
\label{completedSquareBracket}
\mathcal{A}_4^\text{($d$,completed)}=\,&
\frac{\pi^{\frac{d-1}{2}}}{2\Gamma(\frac{d-1}{2})}
\int_0^1dP\int_0^1dQ\,
\Big[
\frac{2P+2Q+2PQ-P^2-Q^2-1}{4}
\Big]^{\frac{d-3}{2}}
\,
P^{-d-s/2}\,Q^{-d-t/2}
\,.
\end{align}
When $d$ is an odd integer, the square bracket power can be expanded out into a finite sum over powers of $P$ and $Q$, and the integrals can be evaluated straightforwardly to produce a rational function of $s$ and $t$. In fact, in section four of Ref. \cite{Davydychev:2022dcw} one can find a generating function for the square bracket in \eqref{completedSquareBracket}, which through term-by-term integration leads to the following general odd-$d$ answer:
\begin{align}
\label{A4completed}
\mathcal{A}_4^\text{($d$,completed)}=\,&
-\frac{2(-\pi)^{\frac{d-1}{2}}\Gamma(\frac{d-2}{2})^2}{\sqrt{\pi}\Gamma(\frac{4-d}{2})}
\sum_{\substack{p,q,r\geq 0\\
p+q+r=d-3
}}
\frac{1}{p!q!r!(\frac{4-d}{2})_p(\frac{4-d}{2})_q(\frac{4-d}{2})_r(s+2d-2-2p)(t+2d-2-2q)}
\,.
\end{align}
The Lorentzian contribution to the partial amplitude, meanwhile, is given by
\begin{align}
\mathcal{A}^\text{($d$,Lor.)}_4=\,& \int_{D_{1234}^{(L)}}  d\Omega_4^{(d)}\,\prod_{i=1}^{3}\prod_{j=i+1}^4|x_j^{(L)}-x_i^{(L)}|^{2k_i\cdot k_j}
\\ \nonumber
=\,&
\frac{2\pi^{\frac{d-1}{2}}}{\Gamma(\frac{d-1}{2})}
\int_0^1
dx_0
\int_0^{\text{min}(x_0,1-x_0)}
dr\,r^{d-2}\,\big(x_0^2-r^2\big)^{-d-s/2}\big((1-x_0)^2-r^2\big)^{-d-t/2}\,.
\end{align}
An advantage to this Lorentzian representation over the Euclidean version is that we can now factorize the terms in the two brackets by switching to variables
\begin{align}
q_+ \equiv x_0+r\,,
\hspace{15mm}
q_- \equiv x_0 -r\,.
\end{align}
The integration domain in these variables is the triangular region $\int_0^1 dq_+ \int_0^{q_+} dq_-$, and the Jacobian determinant again equals just a factor of one half. We find then that
\begin{align}
\mathcal{A}^\text{($d$,Lor.)}_4=
\frac{\pi^{\frac{d-1}{2}}}{\Gamma(\frac{d-1}{2})}
\int_0^1
dq_+
\int_0^{q_+}
dq_-
\,(\frac{q_+-q_-}{2})^{d-2}\,(q_-q_+)^{-d-s/2}((1-q_-)(1-q_+))^{-d-t/2}\,.
\end{align}
To fully factorize the integrals, one can change variable from $q_-$ to $p \equiv q_-/q_+$ and expand out the factor of $(1-pq_+)^{-d-t/2}$ as an infinite series using the binomial theorem. Carrying out the two integrals first produces beta functions and one can then evaluate the infinite series to produce a ${}_3F_2$ hypergeometric function with unit argument, whereby one finds that
\begin{align}
\mathcal{A}^\text{($d$,Lor.)}_4=\,&
\frac{\pi^{\frac{d-1}{2}}
\Gamma(-s-d)\,
\Gamma(-\frac{t}{2}-d+1)\,
\Gamma(-\frac{s}{2}-d+1)\,
\Gamma(d-1)}{2^{d-2}\Gamma(\frac{d-1}{2})\,\Gamma(-s-\frac{t}{2}-2d+1)\,\Gamma(-\frac{s}{2})}
\times
\\ \nonumber &
{}_3F_2[
\{
-s-d,\frac{t}{2}+d,
-\frac{s}{2}-d+1\}
;\{
-s-\frac{t}{2}-2d+1,
-\frac{s}{2}\};
1
]
\end{align}
The hypergeometric function is well-poised and has unit argument and therefore simplifies via
Dixon's identity \cite[\href{https://dlmf.nist.gov/16.4.E4}{Eq. (16.4.4)}]{NIST:DLMF}:
\begin{align}
{}_3F_2\big[\{A,B,C\};\{A-B+1,A-C+1\};1\big]
=\frac{
\Gamma(\frac{A}{2}+1)\,
\Gamma(A-B+1)\,
\Gamma(A-C+1)\,
\Gamma(\frac{1}{2}A-B-C+1)
}{
\Gamma(A+1)\,
\Gamma(\frac{1}{2}A-B+1)\,
\Gamma(\frac{1}{2}A-C+1)\,
\Gamma(A-B-C+1)
}\,.
\end{align}
Using this identity and simplifying the gamma functions, we arrive at the following formula for the Lorentzian causal diamond integral
\begin{align}
\mathcal{A}_4^\text{($d$,Lor.)}=\,&
\frac{\pi^{\frac{d-2}{2}}\Gamma(-\frac{s+d}{2})\,\Gamma(-\frac{t+d}{2})\,\Gamma(-\frac{s+2d-2}{2})\,\Gamma(-\frac{t+2d-2}{2})}{2\Gamma(-\frac{s+t+2d}{2})\,\Gamma(-\frac{s+t+3d-2}{2})}\,.
\end{align}
This Lorentzian contribution, although written in a different form, matches the meromorphic piece of the uncorrected partial amplitude in \cite{Bjerrum-Bohr:2024wyw} up to a sign convention, while the formula for $A_4^\text{(completed)}$ in \eqref{A4completed}, though written differently, is mathematically identical to the rational correction terms of \cite{Bjerrum-Bohr:2024wyw}. In the case of $d=3$, these two types of contributions are given by
\begin{align}
\mathcal{A}_4^\text{($d$,Lor.)}\big|_{d=3}
=\frac{2\pi\Gamma(-s-4)\Gamma(-t-4)}{\Gamma(-s-t-7)}\,,
\hspace{15mm}
\mathcal{A}_4^\text{($d$,completed)}\big|_{d=3}=\frac{2\pi}{(s+4)(t+4)}\,.
\end{align}
Incidentally, on summing over the partial amplitudes to obtain the full four-point amplitude, the $\mathcal{A}_4^\text{(completed)}$ pieces cancel so that the full amplitude is equal to a sum over causal diamond integrals:
\begin{align}
A_4^{(d)} =\,&
\mathcal{A}_4^\text{($d$,partial)}(s,t)+
\mathcal{A}_4^\text{($d$,partial)}(t,u)+
\mathcal{A}_4^\text{($d$,partial)}(u,s)
\nonumber \\[-4.5pt]
\\[-4.5pt] \nonumber 
=\,&
(-1)^{\frac{d-1}{2}}\Big(
\mathcal{A}_4^\text{($d$,Lor.)}(s,t)+
\mathcal{A}_4^\text{($d$,Lor.)}(t,u)+
\mathcal{A}_4^\text{($d$,Lor.)}(u,s)\Big)\,.
\end{align}

\subsection{Five-point BG amplitude for $d=3$}
\label{subsec:d=3}
In this subsection, we will evaluate the five-point BG-Koba-Nielsen integral using the same method that in the previous subsection was used to evaluate the four-point integral. For the gauge choice 
\begin{align}
\label{5ptGauge}
x_1 = 0\,, \hspace{5mm}
x_2=x\,, \hspace{5mm}
x_3=y\,, \hspace{5mm}
x_4=\hat{e}_1\,, \hspace{5mm}
x_5=\infty\,,
\end{align}
the integral we are going to evaluate in this subsection is given by
\begin{align}
\label{5ptIntegral}
A_5^{(3)}
=
\int_{\mathbb{R}^3}d^3x
\int_{\mathbb{R}^3}d^3y\,
\mathcal{I}_5\,,
\hspace{15mm}
\mathcal{I}_5\equiv
|x|^{2k_1\cdot k_2}
|x-y|^{2k_2\cdot k_3}
|\hat{e}_1-y|^{2k_3\cdot k_4}
|y|^{2k_1\cdot k_3}
|\hat{e}_1-x|^{2k_2\cdot k_4}\,.
\end{align}
As previously, let us write $x=(x_0,\vec{x})$ and $y=(y_0,\vec{y})$. We also introduce the notation
\begin{align}
\label{vxvyw}
v_x\equiv|\vec{x}|^2\,,
\hspace{15mm}
v_y\equiv |\vec{y}|^2\,,
\hspace{15mm}
w = \vec{x}\cdot\vec{y}\,.
\end{align}
Noting that the integral \eqref{5ptIntegral} is invariant under combined rotations of $\vec{x}$ and $\vec{y}$, we can change from variables $x$ and $y$ to $x_0$, $y_0$, $v_x$, $v_y$, and $w$ and simply multiply by $2\pi$ to account for this rotational symmetry. Since however $v_x$, $v_y$, and $w$ arose from inner products of vectors, they cannot be integrated freely but must be constrained so as to satisfy the Cauchy-Schwarz inequality,
\begin{align}
\label{DeltaIneq}
\Delta \equiv v_xv_y-w^2 \geq 0\,.
\end{align}
Additionally, $v_x$ and $v_y$ must be positive. But on imposing \eqref{DeltaIneq}, we need only require that $v_x>0$, and $v_y>0$ will follow. We can therefore introduce an integration domain given by
\begin{align}
D^{(E)}=\big\{
x_0,y_0,v_x,v_y,w \in \mathbb{R}\,\,\,
\big|\,\,\,
v_x > 0\land \Delta >0 
\big\}\,,
\end{align}
and, taking into account the Jacobian determinant $\frac{1}{2\sqrt{\Delta}}$ for variable change, we find that
\begin{align}
\label{A5vw}
A_5^{(3)} =\pi \int_{D^{(E)}} \frac{dx_0\,dy_0\,dv_x\,dv_y\,dw}{\sqrt{\Delta}}
\,\mathcal{I}_5
\,.
\end{align}
Proceeding as in the four-point evaluation, we can now add and subtract a specific contribution to the integration domain so as to re-express the five-point amplitude as the sum of a `completed' integral and a Lorentzian integral:
\begin{align}
A_5^{(3)} = A_5^\text{(3,completed)}+A_5^\text{(3,Lor.)}\,.
\end{align}
where the two contributions are given by the integrals over a completed and a Lorentzian domain. The Lorentzian domain is obtained by continuing $v_x$ and $v_y$ to negative values so that the Euclidean norms become Lorentzian. We are still imposing $\Delta>0$, so setting $v_x$ to be negative implies that $v_y$ is also negative. Additionally, as in the four-point evaluation, we are not extending $v_x$ and $v_y$ to arbitrary negative values but only to the set of negative values consistent with all the difference norms $|x_i-x_j|^2$ remaining positive, which is equivalent to imposing the following five inequalities:
\begin{align}
x_0^2>|v_x|\,,
\hspace{5mm}
(y_0-x_0)^2>|v_x|+|v_y|+2w\,,
\hspace{5mm}
(1-y_0)^2>|v_y|\,,
\hspace{5mm}
y_0^2>|v_y|\,,
\hspace{5mm}
(1-x_0)^2>|v_x|\,.
\end{align}
The Lorentzian domain then is given by
\begin{align}
D^{(L)} \equiv \big\{
x_0,y_0,v_x,v_y,w \in \mathbb{R}\,\,\,
\big|\,\,\,
v_x < 0\land \Delta >0 \land \text{all }|x_i-x_j|^2>0
\big\}\,.
\end{align}
This domain is the union of all five-point causal diamonds. The completed domain meanwhile is given by
\begin{align}
D^{(C)} \equiv \big\{
x_0,y_0,v_x,v_y,w \in \mathbb{R}\,\,\,
\big|\,\,\,
\Delta >0 \land \text{all }|x_i-x_j|^2>0
\big\}\,.
\end{align}
For these definitions, the two Lorentzian and completed contributions are given explicitly by
\begin{align}
\label{LorAndCom}
A_5^\text{(3,Lor.)}=\pi \int_{D^{(L)}}\frac{dx_0\,dy_0\,dv_x\,dv_y\,dw}{\sqrt{\Delta}}\,\mathcal{I}_5\,,
\hspace{15mm}
A_5^\text{(3,completed)} =\pi \int_{D^{(C)}}\frac{dx_0\,dy_0\,dv_x\,dv_y\,dw}{\sqrt{\Delta}}
\,\text{sgn}(v_x)
\,\mathcal{I}_5\,.
\end{align}
The reason the sgn$(v_x)$ factor is naturally introduced to $A_5^\text{(completed)}$ rather than reversing the overall sign of the Lorentzian contribution is that $v_x$ and $v_y$ carry the same sign for $\Delta>0$. Hence $v_x$ and $v_y$ must be continued to negative values together. This can be achieved by rescaling $v_y$ by $v_x$, but then the measure picks up an extra odd factor of $v_x$. 

We will now proceed to evaluate the two contributions \eqref{LorAndCom} in turn, whereby we will arrive at the answer
\begin{align}
\label{A5d3Ans}
A_5^{(3)}
=
\sum_{\sigma \in S_5/D_5}
A_{\sigma(1)\sigma(2)\sigma(3)\sigma(4)\sigma(5)}^\text{(3,Lor.)}
+\frac{\prod\limits_{1\leq i < j \leq 5}\Gamma(k_i\cdot k_j+1)}{16\pi^{3/2}}
\Big[\sum_{1\leq i<j \leq 5}\cos(2\pi k_i\cdot k_j)-4\Big]
\,,
\end{align}
where the ordered Lorentzian contributions $A_{\sigma(1)\sigma(2)\sigma(3)\sigma(4)\sigma(5)}^\text{(3,Lor.)}$ are given below in  \eqref{A5MatrixHyper}.

\subsubsection{Evaluating the Lorentzian piece}
\label{subsub:A5Lor}
In this sub-subsection we evaluate the Lorentzian contribution $A_5^\text{(3,Lor.)}$. We noted above that $D^{(L)}$ is given by the union of causal diamonds. We can therefore partition the Lorentzian domain according to the causal ordering \eqref{orderingDef}. Introducing sub-domains associated to a given causal ordering, 
\begin{align}
\label{DL5orentzian}
D_\sigma^{(L)}
= \bigg\{
x_1,x_2,x_3,x_4,x_5\in\mathbb{R}^{1,2}\,\,\,\bigg|\,\,\,
x_{\sigma(1)} \prec x_{\sigma(2)} \prec x_{\sigma(3)} \prec x_{\sigma(4)} \prec x_{\sigma(5)}
\bigg\}\,,
\end{align}
we define $A^\text{(3,Lor.)}_\sigma$ for a given ordering $\sigma$ as the Lorentzian BG integral over the sub-domain $D_\sigma^{(L)}$:
\begin{align}
A^\text{(3,Lor.)}_\sigma=\,& \int_{D_\sigma^{(L)}}  d\Omega_5^{(3)}\,\prod_{i=1}^{4}\prod_{j=i+1}^5|x_j^{(L)}-x_i^{(L)}|^{2k_i\cdot k_j}\,.
\end{align}
Through the sum over all orderings, we recover the total Lorentzian contribution to the five-point amplitude:
\begin{align}
A_5^\text{(3,Lor.)}
=
\frac{1}{10}\sum_{\sigma \in S_5}
A^\text{(3,Lor.)}_\sigma\,,
\end{align}
where the prefactor of $\frac{1}{10}$ serves to cancel over-counting. Alternatively one can restrict the sum over $\sigma$ to non-cyclic, non-inversion permutations.

For the ordering $\sigma=(12345)$, the integration domain after gauge-fixing $x_1=0$, $x_4=\hat{e}_1$, and $x_5=\infty$, is given by the set
\begin{align}
\mathcal{D} \equiv \Big\{
x,y\in\mathbb{R}^{1,2}
\,\,\,\Big|\,\,\,
0<x^0<y^0<1\, \land
|\vec{x}|<x^0\, \land
|\vec{y}-\vec{x}|<y^0-x^0\, \land
|\vec{y}|<1-y^0
\Big\}\,.
\end{align}
One way to evaluate the Lorentzian integral over this domain is to use a trick of embedding Lorentz vectors into symmetric matrices (see e.g. \cite{2002:Vasiliev}). To this end, define matrices
\begin{align}
X = \left(
\begin{matrix}
x^0+x^1 & x^2 \\
x^2 & x^0 -x^1
\end{matrix}
\right)\,,
\hspace{15mm}
Y = \left(
\begin{matrix}
y^0+y^1 & y^2 \\
y^2 & y^0 -y^1
\end{matrix}
\right)\,,
\end{align}
where $x^2$ and $y^2$ are the second spatial components of the vectors $x$ and $y$, not squared norms. The determinants of these matrices equal their respective Lorentzian norms:
\begin{align}
\det X = (x^0)^2-(x^1)^2-(x^2)^2\,,
\hspace{15mm}
\det Y = (y^0)^2-(y^1)^2-(y^2)^2\,.
\end{align}
 The eigenvalues of $X$ are $x^0\pm |\vec{x}|$, which means that
\begin{align}
\text{$x$ is in the future lightcone of the origin}
\hspace{5mm}
\Leftrightarrow
\hspace{5mm}
\text{both eigenvalues of $X$ are positive}.
\end{align}
Therefore, if we introduce an ordering of matrices,
\begin{align}
Y > X \hspace{5mm}\Leftrightarrow\hspace{5mm} Y-X  \text{ has positive eigenvalues}\,,
\end{align}
the causal ordering $0 \prec x \prec y \prec \hat{e}_1$ translates into the matrix inequalities $0< X < Y < I_2$. If we additionally introduce an integration measure over symmetric matrices given by
\begin{align}
d^3X = dX_{11}\,dX_{12}\,dX_{22}\,,
\end{align}
then the ordered causal diamond integral can be written as the following ordered matrix integral:
\begin{align}
\label{A5orderedMatrixInt}
A^\text{(3,Lor.)}_{(12345)}
= \frac{1}{4}\int\limits_{0<X<Y<I_2}
\hspace{-5mm}
d^3X\,d^3Y
\big(\det X\big)^{k_1\cdot k_2}
\big(\det (Y-X)\big)^{k_2\cdot k_3}
\big(\det (I_2-Y)\big)^{k_3\cdot k_4}
\big(\det Y\big)^{k_1\cdot k_3}
\big(\det (I_2-X)\big)^{k_2\cdot k_4}\,.
\end{align}
As it happens, the exact ordered matrix integral \eqref{A5orderedMatrixInt} was evaluated in \cite{diaz2010bimatrix}, where the answer was expressed in terms of \emph{matrix beta integrals} and the ${}_3F_2^{(2)}$ \emph{matrix hypergeometric series}. The matrix beta integral is defined via the following symmetric-matrix integral:
\begin{align}
B_2(a,b)
=\int_{0<Z<I_2} d^3Z\,\det(Z)^{a-3/2}\det(I_2-Z)^{b-3/2}\,.
\end{align}
This integral admits an exact evaluation in terms of the Euler beta or gamma functions:
\begin{align}
B_2(a,b)
=
B(a,b)\,
B\big(a-\frac{1}{2},b-\frac{1}{2}\big)\,
B\big(\frac{1}{2},a+b-1\big)
=
\frac{
\sqrt{\pi}\,
\Gamma(a)\,
\Gamma(b)\,
\Gamma(a-\frac{1}{2})\,
\Gamma(b-\frac{1}{2})
}{
\Gamma(a+b)\,\Gamma(a+b-\frac{1}{2})
}\,.
\end{align}
Meanwhile, the ${}_3F_2^{(\alpha)}$ hypergeometric series is defined as
\begin{align}
\label{hyperDef}
{}_3F_2^{(\alpha)}[\{a_1,a_2,a_3\};\{b_1,b_2\};Z]
=
\sum_{r=0}^\infty\sum_{s=0}^r
\frac{1}{(r+s)!}\frac{
(a_1)_r\,
(a_2)_r\,
(a_3)_r
(a_1-\frac{1}{\alpha})_s\,
(a_2-\frac{1}{\alpha})_s\,
(a_3-\frac{1}{\alpha})_s}{
(b_1)_r\,
(b_2)_r\,
(b_1-\frac{1}{\alpha})_s\,
(b_2-\frac{1}{\alpha})_s
}C^{(\alpha)}_{(r,s)}(Z)
\,,
\end{align}
where $C_{(r,s)}^{(\alpha)}(Z)$ is the \emph{Jack polynomial} of the symmetric two-by-two matrix $Z$. One way to define the polynomial is via the coefficient of a power series, namely
\begin{align}
C^{(\alpha)}_{(r,s)}(Z) = \frac{(r+s)!\big(1+\alpha(r-s)\big)(\det Z)^s}{s!(1+\frac{1}{\alpha})_r}[u^{r-s}]\frac{1}{\big(\det(I_2-uZ)\big)^{1/\alpha}}\,.
\end{align}
For the case when $Z$ is the identity matrix, which is the case relevant to the five-point BG amplitude, a simple explicit formula is available:
\begin{align}
\frac{C^{(\alpha)}_{(r,s)}(I_2)}{(r+s)!}
=\frac{\alpha(r-s)+1}{s!\,(1+\frac{1}{\alpha})_r}\,
\frac{(\frac{2}{\alpha})_{r-s}}{(r-s)!}
\,.
\end{align}
With these definitions in place, we can now state the  ordered matrix integral of \cite{diaz2010bimatrix} that provides an explicit formula for the five-point BG causal diamond integral:
\begin{align}
\label{A5MatrixHyper}
&A^\text{(3,Lor.)}_{(12345)}
=\frac{1}{4}\,
B_2\big(k_1\cdot k_2+\frac{3}{2},
k_2\cdot k_3+\frac{3}{2}\big)\,
B_2\big(
k_3\cdot k_4+\frac{3}{2},
k_1\cdot k_2+k_1\cdot k_3+k_2\cdot k_3+3
\big)\,\times
\\ \nonumber
&
{}_3F_2^{(2)}
\Big[
\Big\{\hspace{-0.3mm}
-\hspace{-0.3mm}k_2\cdot k_4,
k_1\cdot k_2+\frac{3}{2},
k_1\cdot k_2+k_1\cdot k_3+k_2\cdot k_3+3
\Big\};
\Big\{
k_2\cdot (k_1+k_3)+3,
k_1\cdot k_2+k_3\cdot(k_1+k_2+k_4)+\frac{9}{2}
\Big\}
;I_2
\Big]\,.
\end{align}

\subsubsection{Evaluating the completed piece}

Now let us evaluate the completed integral contribution $A_5^\text{(3,completed)}$ to the five-point amplitude. We first introduce the shorthand $q_{ij}\equiv |x_i-x_j|^2$, which for our gauge choice \eqref{5ptGauge} means that
\begin{align}
q_{12}=\,&x_0^2+v_x\,,
\nonumber \\
q_{13}=\,&y_0^2+v_y\,,
\nonumber  \\
\label{qdef}
q_{23}=\,&(x_0-y_0)^2+v_x+v_y-2w\,,
\\ \nonumber 
q_{24}=\,&(1-x_0)^2+v_x\,,
\\ \nonumber 
q_{34}=\,&(1-y_0)^2+v_y\,.
\end{align}
For ease of notation it will be convenient to assign a unit value to the symbols $q_{ij}$ that are not listed above:
\begin{align}
1=q_{14}=q_{15}=q_{25}=q_{35}=q_{45}\,.
\end{align}
Let us now change integration variables from $x_0$, $y_0$, $v_x$, $v_y$, $w$ to $q_{12}$, $q_{13}$, $q_{23}$, $q_{24}$, $q_{34}$. Defining
\begin{align}
d^5q \equiv 2\,
\frac{dq_{12}\,dq_{13}\,dq_{23}\,dq_{24}\,dq_{34}}{
q_{12}\,
q_{13}\,
q_{23}\,
q_{24}\,
q_{34}
}\,,
\end{align}
the completed contribution can be written as
\begin{align}
\label{qForm}
A_5^\text{(3,completed)}
=
\frac{\pi}{16}
\int_{\mathbb{R}_+^5}
d^5q\,
\frac{\text{sgn}(v_x)\,\Theta(\Delta)}{\sqrt{\Delta}}
\prod q_{ij}^{k_i\cdot k_j+1}\,,
\end{align}
where $\Theta(\Delta)$ is a Heaviside step function enforcing the constraint $\Delta>0$. The key obstacle to computing the integral \eqref{qForm} consists in the fact that the $q_{ij}$ variables couple together in two ways: through the factor sgn$(v_x)/\sqrt{\Delta}$ and through the constraint $\Delta >0$. But there are tricks to bypass these obstacles.

For the constraint $\Delta>0$, it can be observed that extending the integral domain to also include the region $\Delta <0$ merely adds a purely imaginary piece. This means that we can simply discard the constraint $\Delta>0$ altogether, provided we take the real part of the extended integral:
\begin{align}
A_5^\text{(3,completed)}
=
\text{Re}\Big[
\frac{\pi}{16}
\int_{q_{ij}>0}
d^5q
\frac{\text{sgn}(v_x)}{\sqrt{\Delta}}
\prod q_{ij}^{k_i\cdot k_j+1}
\Big]\,.
\end{align}
As for the remaining obstacle posed by the factor sgn$(v_x)/\sqrt{\Delta}$, one way to deal with it is based on the observation that $8\Delta$ can be interpreted as the determinant of the symmetric matrix with vanishing diagonal entries and off-diagonal entries given by $q_{ij}$. That is to say, suppose we define
\begin{align}
\label{Qdet}
Q
=\left(
\begin{matrix}
0 & q_{12} & q_{13} & q_{14} & q_{15} \\
q_{12} & 0 & q_{23} & q_{24} & q_{25} \\
q_{13} & q_{23} & 0 & q_{34} & q_{35} \\
q_{14} & q_{24} & q_{34} & 0 & q_{45} \\
q_{15} & q_{25} & q_{35} & q_{45} & 0 \\
\end{matrix}
\right)\,,
\hspace{10mm}
Q_\text{g.f}=\left(
\begin{matrix}
0 & q_{12} & q_{13} & 1 & 1 \\
q_{12} & 0 & q_{23} & q_{24} & 1 \\
q_{13} & q_{23} & 0 & q_{34} & 1 \\
1 & q_{24} & q_{34} & 0 & 1 \\
1 & 1 & 1 & 1 & 0 \\
\end{matrix}
\right)\,,
\end{align}
then we have that
\begin{align}
\det Q_\text{g.f} = 8v_xv_y-8w^2= 8 \Delta\,.
\end{align}
This observation suggests we re-express the factor $1/\sqrt{\Delta}$ as a Gaussian integral with a kernel given by $Q_\text{g.f}$. But we still have to deal with the subtlety of the sign factor. To do so, we recall the integral identity
\begin{align}
\int_{-\infty}^\infty
dz\,e^{-i\lambda z^2/2}
=
\sqrt{\frac{2\pi}{|\lambda|}}
e^{-i \pi\, \text{sgn}(\lambda)/4}\,.
\end{align}
From this equation we see how the phase of the Gaussian integral with kernel $Q_\text{g.f}$ is determined by the signs of the eigenvalues of $Q_\text{g.f}$. Letting
\begin{align}
n_+(Q_\text{g.f})=\# \text{ positive eigenvalues of }Q_\text{g.f}\,, 
\hspace{10mm}
n_-(Q_\text{g.f})=\# \text{ negative eigenvalues of }Q_\text{g.f}\,,
\end{align}
we have the following Gaussian integration identity
\begin{align}
\label{xiInt}
    \int_{\mathbb{R}^5}d^5\xi
\exp\big[-i\xi^\intercal\, Q_\text{g.f}\,\xi /2\big]
= \frac{(2\pi)^{5/2}}{\sqrt{8|\Delta|}}
\exp\Big[i\pi\frac{n_-(Q_\text{g.f})-n_+(Q_\text{g.f})}{4} \Big]\,.
\end{align}
To apply this identity, it behooves us then to determine the signs of the eigenvalues of $Q_\text{g.f}$. Since eigenvalues are insensitive to re-orderings of rows and columns, we are free to consider instead the matrix $Q_\text{reordered}$ with rows and columns re-ordered as (1,4,5,2,3). This matrix is given explicitly as
\begin{align}
Q_\text{reordered}=
\left(
    \begin{matrix}
A & B
\\
B^\intercal & C
\end{matrix}
\right)\,,
\hspace{10mm}
A \equiv
\left(
\begin{matrix}
0 & 1 & 1 \\
1 & 0 & 1 \\
1 & 1 & 0
\end{matrix}\right)\,,
\hspace{10mm}
B \equiv
\left(
\begin{matrix}
q_{12} & q_{13}  \\
q_{24} & q_{34}  \\
1 & 1 
\end{matrix}\right)\,,
\hspace{10mm}
C \equiv
\left(
\begin{matrix}
0 & q_{23}\\
q_{23} & 0 
\end{matrix}\right)\,.
\end{align}
By Sylvester's law of inertia, the numbers of positive, negative, and zero eigenvalues remain the same under a congruence transformation. In other words, for any invertible matrix $P$, $Q_\text{reordered}$ and $P\, Q_\text{reordered}\, P^\intercal$ have the same sign distribution for their eigenvalues. Let us use this law for the congruence transformation given by
\begin{align}
P \equiv 
\left(
\begin{matrix}
    I_3 & 0
    \\
 -B^\intercal A^{-1}   & I_2
\end{matrix}
\right)\,,
\hspace{10mm}
P\, Q_\text{reordered}\, P^\intercal
=
\left(
\begin{matrix}
A & 0
\\
0 & C-B^\intercal A^{-1} B
\end{matrix}
\right)\,,
\hspace{10mm}
C-B^\intercal A^{-1} B=
-2\left(
\begin{matrix}
v_x & w
\\
w & v_y
\end{matrix}
\right)\,.
\end{align}
The matrix $A$ has eigenvalues $\{2,-1,-1\}$ and we see that $C-B^\intercal A^{-1} B$ has determinant $4\Delta$ and trace $-2(v_x+v_y)$. Hence, $C-B^\intercal A^{-1} B$ has one positive and one negative eigenvalue for $\Delta<0$, two positive eigenvalues for $\Delta>0$ and $v_x<0$, and two negative eigenvalues for $\Delta>0$ and $v_x>0$. Therefore the sign distribution of the eigenvalues of $Q_\text{g.f.}$ is as shown in the table below.
\begin{center}
\begin{tabular}{ c|c|c } 
region & $\textcolor{white}{\bigg|}n_-(Q_\text{g.f.})\textcolor{white}{\bigg|}$ & $\textcolor{white}{\bigg|}n_+(Q_\text{g.f.})\textcolor{white}{\bigg|}$
\\
 \hline  $v_x>0\land \Delta> 0 \textcolor{white}{\bigg|}$ & 4 & 1
\\
 \hline  $v_x<0\land \Delta> 0\textcolor{white}{\bigg|}$ & 2 & 3
\\
 \hline $\Delta < 0\textcolor{white}{\bigg|}$ & 3 & 2
\end{tabular}
\end{center}
The phase factors these signs induce in the Gaussian $\xi$ integral according to equation \eqref{xiInt} can give rise to the needed sgn$(v_x)$ factor for $\Delta>0$ if we simply multiply by an extra factor of $e^{-3\pi i/4}$, since
\begin{align}
e^{-3\pi i/4}
\exp\Big[i\pi\frac{4-1}{4}\Big]=+1\,,
\hspace{15mm}
e^{-3\pi i/4}
\exp\Big[i\pi\frac{2-3}{4}\Big]=-1\,.
\end{align}
Keeping track of overall normalization factors, we have found then that
\begin{align}
\label{A5withPhase}
A_5^\text{(3,completed)}
=
\frac{1}{32\pi^{3/2}}
\text{Re}\bigg[
e^{-3\pi i/4}
J
\bigg]\,,
\hspace{10mm}
J \equiv \int_{\mathbb{R}_+^5}
d^5q\int_{\mathbb{R}^5}d^5\xi\,
\exp\big(-i\sum_{1\leq i<j\leq 5}q_{ij}\xi_i\xi_j\big)
\prod_{1\leq i<j \leq 5}q_{ij}^{k_i\cdot k_j+1}\,.
\end{align}
At last then we have brought $A_5^\text{(completed)}$ into a form where we can integrate over the $q_{ij}$ variables individually. Rather than doing so immediately however, it is convenient to first bring the integral into a form that is manifestly symmetric in the external momenta. To this end, let us for each $i\in\{1,...,5\}$ set
\begin{align}
\xi_i = \chi_i\,r_i\,,
\end{align}
where $r_i\in\mathbb{R}_+$ and $\chi_i\in\{-1,1\}$. We then have ten integration variables that each run over the positive numbers, namely the five $r_i$ variables and the five $q_{ij}$ variables. To obtain the desired manifest index symmetry, we change to ten variables $u_{ij}$ given by
\begin{align}
\nonumber u_{12}=\,& q_{12}\,r_1\,r_2\,, \\
\nonumber u_{13}=\,& q_{13}\,r_1\,r_3\,, \\
\nonumber u_{14}=\,& r_1\,r_4\,, \\
\nonumber u_{15}=\,& r_1\,r_5\,, \\
\nonumber u_{23}=\,& q_{23}\,r_2\,r_3\,, 
\\[-2.5mm]
\\[-2.5mm]
\nonumber u_{24}=\,& q_{24}\,r_2\,r_4\,, \\
\nonumber u_{25}=\,& r_2\,r_5\,, \\
\nonumber u_{34}=\,& q_{34}\,r_3\,r_4\,, \\
\nonumber u_{35}=\,& r_3\,r_5\,, \\
\nonumber u_{45}=\,& r_4\,r_5\,.
\end{align}
One can check that the measure transforms as
\begin{align}
\prod_{1\leq i < j \leq 5} \frac{du_{ij}}{u_{ij}}
=2\, \frac{dq_{12}\,dq_{13}\,dq_{23}\,dq_{24}\,dq_{34}}{q_{12}\,q_{13}\,q_{23}\,q_{24}\,q_{34}}
\prod_{i=1}^5 \frac{dr_i}{r_i}\,.
\end{align}
From this fact, and using the on-shell conditions for the momenta, one finds that
\begin{align}
J = 
\sum_{\chi\in\{\pm 1\}^5}
\prod_{1\leq i < j \leq 5}
\int_{\mathbb{R}_+}
du_{ij}\,
u_{ij}^{k_i\cdot k_j}\exp\big[- i \chi_i\, \chi_j\, u_{ij}\big]\,.
\end{align}
The integrals have factored completely and can each be evaluated via the formula
\begin{align}
\int_0^\infty du\,u^{t}\,e^{\pm i u}
=\Gamma(t+1)\,e^{\pm i\pi (t+1)/2}\,,
\end{align}
resulting in the integrated formula
\begin{align}
J =  \Big[\prod_{1\leq i < j \leq 5}\Gamma(k_i\cdot k_j +1)\Big]
\sum_{\chi\in\{\pm 1\}^5}
\exp\Big[-\frac{i\pi}{2}\sum_{1\leq i<j \leq 5}\chi_i\,\chi_j\, (k_i\cdot k_j +1)\Big]\,.
\end{align}
The $\chi$ sum runs over 32 configurations. We can split these configurations into three cases: A) all $\chi_i$ have the same sign, B) four $\chi_i$ have one sign while one $\chi_j$ has the other sign, and C) three $\chi_i$ have one sign while two $\chi_j$ have the other sign. Thus 
\begin{align}
\sum_{\chi\in\{\pm 1\}^5}
\exp\Big[-\frac{i\pi}{2}\sum_{1\leq i<j \leq 5}\chi_i\,\chi_j\, (k_i\cdot k_j +1)\Big]
= S_A + S_B+ S_C
\,.
\end{align}
The first partial sum is given by
\begin{align}
S_A=2\exp\Big[
-\frac{i\pi}{2}
\sum_{1\leq i < j \leq 5}(k_i\cdot k_j+1)
\Big]=
2\exp\Big[
-\frac{i\pi}{2}
(-\frac{15}{2}+10)
\Big]
=2\,e^{3i\pi/4}\,.
\end{align}
The second partial sum, with a one-four sign distribution of $\chi_i$'s, is given by
\begin{align}
S_B=\,&
2\exp\Big[
-\frac{i\pi}{2}\Big(
-(k_1\cdot\sum_{j=2}^5k_j+4)+\sum_{2\leq j < l \leq 5}(k_j\cdot k_l+1)
\Big)\Big]
+\text{four permutations}\,.
\end{align}
One can use the on-shell condition to show that $\sum_{2\leq j < l \leq 5}k_j\cdot k_l=-9/2$, and from this one finds that
\begin{align}
S_B=10\,e^{-i\pi/4}\,.
\end{align}
And the third partial sum, with a two-three sign distribution of $\chi_i$'s,  is given by
\begin{align}
S_C=\,&
2\exp\Big[
-\frac{i\pi}{2}\Big(
(k_1\cdot k_2+k_3\cdot k_4+k_3\cdot k_5+k_4\cdot k_5+4)-(k_1+k_2)\cdot (k_3+k_4+k_5)-6
\Big)\Big]
+\text{nine permutations}\,.
\end{align}
The on-shell conditions can be used to eliminate $k_3$, $k_4$, and $k_5$, and one finds that
\begin{align}
S_C=
2\exp\Big[
-\frac{i\pi}{2}\Big(
4k_1\cdot k_2+\frac{5}{2}\Big)\Big]
+\text{nine permutations}\,.
\end{align}
Adding together the three partial sums and including the phase factor $e^{-3\pi i/4}$ from \eqref{A5withPhase}, we therefore have that
\begin{align}
e^{-3\pi i/4}\,
(S_A+S_B+S_C)
=
2\Big[1-5+\sum_{1\leq i<j \leq 5}e^{-2\pi i k_i\cdot k_j}\Big]\,.
\end{align}
On taking the real part and including the pre-factors, we therefore arrive at the final answer for the completed contribution to the five-point amplitude: 
\begin{align}
\label{A5ComAns}
A_5^\text{(3,completed)}
=
\frac{\prod\limits_{1\leq i < j \leq 5}\Gamma(k_i\cdot k_j+1)}{16\pi^{3/2}}
\Big[\sum_{1\leq i<j \leq 5}\cos(2\pi k_i\cdot k_j)-4\Big]\,.
\end{align}
It is unclear if, as at four points, there exists a natural or canonical way of distributing this completed piece across the ordered Lorentizan pieces $A_\sigma^{\text{(3,Lor.)}}$ so as to produce a sensible notion of five-point partial amplitudes.

\subsection{Five-point BG amplitudes for general odd $d$}
\label{subsec:generald}
Having computed the BG five-point amplitude for $d=3$, it turns out it does not require a lot more effort to obtain the amplitude for higher odd values of $d$ also. For the four-point BG recursion relations described in \cite{Jepsen:2025baw}, which relate BG amplitudes across same-parity values of $d$,  can be generalized to five-point scattering. To see how this comes about, we first write down the general-$d$ version of equation \eqref{A5vw}, which expresses the BG Koba-Nielsen integral in radial and dot product variables $v_x$, $v_y$, $w$ given in \eqref{vxvyw}. Using also the notation $q_{ij}$ introduced in \eqref{qdef}, we have that
\begin{align}
\label{A5d}
&A_5^{(d)} =
\frac{2^{d-3}\pi^{d-2}}{\Gamma(d-2)} \int_{D^{(E)}} dx_0\,dy_0\,dv_x\,dv_y\,dw\,\Delta^{\frac{d-4}{2}}\,
q_{12}^{k_1\cdot k_2}\,
q_{13}^{k_1\cdot k_3}\,
q_{23}^{k_2\cdot k_3}\,
q_{24}^{k_2\cdot k_4}\,
q_{34}^{k_3\cdot k_4}
\,,
\end{align}
where, as before, $\Delta = v_xv_y-w^2$, or, when expressed in terms of $q_{ij}$ variables,
\begin{align}
\label{DeltaDeterminant}
\Delta = \frac{1}{8}\,\det\left(
\begin{matrix}
0 & q_{12} & q_{13} & 1 & 1 \\
q_{12} & 0 & q_{23} & q_{24} & 1 \\
q_{13} & q_{23} & 0 & q_{34} & 1 \\
1 & q_{24} & q_{34} & 0 & 1 \\
1 & 1 & 1 & 1 & 0 \\
\end{matrix}\right)\,.
\end{align}
The key observation now is that $A_5^{(d)}$ only depends on $d$ through a simple prefactor and through the factor of $\Delta^{\frac{d-4}{2}}$. But as \eqref{DeltaDeterminant} shows, $\Delta$ is simply a cubic polynomial in $q_{ij}$ variables. Therefore, the effect of incrementing the value of $d$ by two amounts to multiplying the integrand of \eqref{A5d} by a cubic polynomial in $q_{ij}$ variables, which on integration produces a linear combination of $A_5^{(d)}$ amplitudes with shifted momentum dot products. 

Concretely, then, if we define momentum shift operators $\mathcal{S}_{ij}$ that shift exactly one momentum dot product while leaving all others unchanged, and we put these operators into a matrix, 
\begin{align}
\mathcal{S}_{ij}: k_i \cdot k_j \rightarrow k_i\cdot k_j+1
\,,
\hspace{15mm}
\mathcal{S}=\left(
\begin{matrix}
0 & \mathcal{S}_{12} & \mathcal{S}_{13} & 1 & 1 \\
\mathcal{S}_{12} & 0 & \mathcal{S}_{23} & \mathcal{S}_{24} & 1 \\
\mathcal{S}_{13} & \mathcal{S}_{23} & 0 & \mathcal{S}_{34} & 1 \\
1 & \mathcal{S}_{24} & \mathcal{S}_{34} & 0 & 1 \\
1 & 1 & 1 & 1 & 0 \\
\end{matrix}\right)\,,
\end{align}
then the following same-parity recursion relation subsists between the five-point BG amplitudes
\begin{align}
\label{A5recursion}
A_5^{(d+2)}=\,&\frac{\pi^2}{2(d-1)(d-2)}\,\det(\mathcal{S})\,A_5^{(d)}\,.
\end{align}
For a description of the analogous recursion relation under the QFT loop-diagram interpretation of the BG Koba-Nielsen integral, see \cite{Lee:2010wea,Loebbert:2024fsj}.

Just as for $d=3$, the higher odd-$d$ BG amplitudes can also be decomposed into a sum over causal diamond integrals $A^\text{($d$,Lor.)}_{(12345)}$ plus a completed piece:
\begin{align}
A_5^{(d)}
=
\sum_{\sigma \in S_5/D_5}
A_{\sigma(1)\sigma(2)\sigma(3)\sigma(4)\sigma(5)}^\text{($d$,Lor.)}
+A^\text{($d$,completed)}
\,,
\end{align}
and the recursion relation \eqref{A5recursion} holds true term by term for the Lorentzian and completed amplitude contributions, since the above argument is insensitive to the integration domain, and so applies equally when the domain is $D^{(L)}$ or $D^{(C)}$. 

Using the recursion relations or performing a direct computation following the same steps as in Sub-subsection \ref{subsub:A5Lor}, one can determine the general-$d$ five-point causal diamond integral. Letting 
\begin{align}
\mathfrak{B}_d(x,y)
\equiv
\frac{
\Gamma(x+1)\,\Gamma(x+\frac{d}{2})\,\Gamma(y+1)\,\Gamma(y+\frac{d}{2})
}{
\Gamma(x+y+d)\,\Gamma(x+y+\frac{d}{2}+1)
}
\,,
\end{align}
one finds that the integral evaluates to 
\begin{align}
\label{A5MatrixHyperGeneral}
A^\text{($d$,Lor.)}_{(12345)}
=\,&
\frac{\pi^{d-2}}{4}\,
\mathfrak{B}_d(s_{12},s_{23})\,
\mathfrak{B}_d(s_{34},s_{45})\,
{}_3F_2^{(\frac{2}{d-2})}
\Big[
\Big\{
-s_{24},s_{12}+\frac{d}{2},s_{45}+\frac{d}{2}
\Big\};
\Big\{
s_{12}+s_{23}+d,s_{34}+s_{45}+d
\Big\}
;I_2
\Big]\,,
\end{align}
where, to present the answer a bit more compactly, we introduced a shorthand for momentum dot products,
\begin{align}
s_{ij} \equiv k_i \cdot k_j\,.
\end{align}
Meanwhile, the general odd-$d$ completed contribution to the five-point amplitude is given by
\begin{align}
A^\text{($d$,completed)}
= 
- \pi^{d-\frac{9}{2}}\frac{
\prod_{1\leq i < j \leq 5}
\Gamma(s_{ij}+1)
}{16\,\Gamma(d-2)}
\Big[
4-\sum_{1\leq i < j \leq 5}
\cos(2\pi s_{ij})
\Big]
P^{(d)}(s_{ij})\,,
\end{align}
where $P^{(d)}(s_{ij})$ is a polynomial in the external momenta. To give a precise definition of this polynomial, let us introduce the following two short-hands:
\begin{align}
q^\nu \equiv \prod_{1\leq i < j \leq 5}q_{ij}^{\nu_{ij}}\,,
\hspace{15mm}
\sum_\nu \equiv \prod_{1\leq i < j \leq 5}
\Big[
\sum_{\nu_{ij}=0}^{d-1}\Big]\,.
\end{align}
The polynomial $P^{(d)}(s_{ij})$ can then be defined through the extraction of $q^\nu$ coefficients of a power of $\frac{1}{2}\det Q$ with $Q$ defined in \eqref{Qdet}, according to a precise formula that reads
\begin{align}
 P^{(d)}(s_{ij})
 =\sum_\nu \,[q^\nu]\,\Big(\frac{\det Q}{2}\Big)^{\frac{d-3}{2}}
 \hspace{-2mm}
 \prod_{1\leq i < j \leq 5}(s_{ij}+1)_{\nu_{ij}}\,.
\end{align}
For $d=1$, the completed piece is identically zero: $A^{(1\text{,completed})}=0$. Meanwhile, to evaluate the string limit of the Lorentzian piece, we note that when the parameter $\alpha$, known as the Jack parameter, in the definition of the hypergeometric function of matrix argument given in equation \eqref{hyperDef} equals minus two, the matrix hypergeometric function reduces to a regular hypergeometric function according to the identity
\begin{align}
{}_3F_2^{(-2)}[\{a,b,c\};\{p,q\};I_2]
={}_3F_2[\{2a,2b,2c\};\{2p,2q\};1]\,.
\end{align}
Setting $d=1$ in the general-$d$ formula for the causal diamond integral \eqref{A5MatrixHyperGeneral}, we therefore recover the known open string partial amplitude:
\begin{align}
A_{(12345)}^\text{(1,Lor.)}
=\,&
B(2s_{12}+1,
2s_{23}+1)\,
B(2s_{34}+1,
2s_{45}+1)\times\\ \nonumber
&
{}_3F_2\Big[
\Big\{
-2s_{24},
2s_{12}+1,
2s_{45}+1\Big\};
\Big\{
2s_{12}+2s_{23}+2,
2s_{34}+2s_{45}+2
\Big\};1
\Big]\,.
\end{align}
As a counterpart to the recursion relation \eqref{A5recursion} that expresses a BG amplitude in terms of other amplitudes at a lower value of $d$, there also exists a recursion that does the opposite. Let us define a weighted shift operator given by
\begin{align}
\mathcal{D}_{ij} \equiv s_{ij}\,\mathcal{S}_{ij}^{-1}\,,
\hspace{10mm}
\text{e.g.: }\mathcal{D}_{12}
A_5^{(d)}(s_{12},s_{13},s_{23},s_{24},s_{34})
=
s_{12}\,A_5^{(d)}(s_{12}-1,s_{13},s_{23},s_{24},s_{34})\,.
\end{align}
Then one can check that any BG amplitude can be written as a linear combination of shifted BG amplitudes in two dimensions higher according to the formula
\begin{align}
\label{loweringId}
A_5^{(d-2)}
=\frac{1}{\pi^2}
\bigg(
(\mathcal{D}_{12}+
\mathcal{D}_{23}+
\mathcal{D}_{24})
(\mathcal{D}_{13}+
\mathcal{D}_{23}+
\mathcal{D}_{34})
-(\mathcal{D}_{23})^2
\bigg)
A_5^{(d)}\,.
\end{align}
The identity also holds true individually for the Lorentzian and completed pieces $A_5^\text{($d$,Lor.)}$ and $A_5^\text{($d$,completed)}$. As a check, one can verify that for the $d=3$ completed piece we determined in equation \eqref{A5ComAns}, the lowering relation does indeed produce zero at $d=1$:
\begin{align}
&\hspace{23mm}\bigg(
(\mathcal{D}_{12}+
\mathcal{D}_{23}+
\mathcal{D}_{24})
(\mathcal{D}_{13}+
\mathcal{D}_{23}+
\mathcal{D}_{34})
-(\mathcal{D}_{23})^2
\bigg)
A_5^\text{(3,completed)}
\\ \nonumber
&=
\frac{
(s_{14}+1)
(s_{14}+2)
(s_{25}+1)
(s_{35}+1)
(s_{15}+s_{45}-2)(s_{15}+s_{25}+s_{35}+s_{45}+3)}{s_{15}s_{45}(s_{15}-1)(s_{45}-1)}
A_5^\text{(3,completed)}
\,,
\end{align}
which vanishes since by the on-shell conditions $s_{15}+s_{25}+s_{35}+s_{45}+3=0$.

\subsection{Five-point BG monodromy relations}
\label{subsec:monodromy}
It was mentioned at the beginning of this section that, mathematically, the five-point BG integral had already been evaluated in Ref. \cite{Derkachev:2020xib}. To write down their version of the final answer, it will be useful to define a function $\mathcal{K}^{(d)}(x,y)$ given by
\begin{align}
\mathcal{K}^{(d)}(x,y) \equiv \frac{2\sin(\pi x)\sin(\pi y)}{\sin\big(\pi(x+y+\frac{d-2}{2})\big)}\,.
\end{align}
This function relates the four-point BG amplitude to its Lorentzian contribution:
\begin{align}
A^{(d)}_4(s,t) =\mathcal{K}^{(d)}(-\frac{s}{2}-d,-\frac{t}{2}-d)\,A_4^\text{($d$,Lor.)}(s,t)
\,.
\end{align}
If we now define an ordered kinematic function given by
\begin{align}
W_{(12345)}=\mathcal{K}^{(d)}(k_1\cdot k_2,k_2\cdot k_3)\,\mathcal{K}^{(d)}(k_3\cdot k_4,k_4\cdot k_5)\,,
\end{align}
then the integration result of \cite{Derkachev:2020xib} can be expressed in the notation of the present paper as
\begin{align}
\label{A5decomp}
A_5^{(d)} =\,&
W_{(12345)}\,A_{(12345)}^\text{($d$,Lor.)}
+
W_{(13425)}\,A_{(13425)}^\text{($d$,Lor.)}
+
W_{(14235)}\,A_{(14235)}^\text{($d$,Lor.)}\,.
\end{align}
It bears emphasizing that this formula is valid for even and odd $d$ alike, with $A_{(14235)}^\text{($d$,Lor.)}$ defined via equation \eqref{A5MatrixHyperGeneral}.

Since \cite{Derkachev:2020xib} studied the five-point BG integral in the context of a QFT loop-level Feynman diagram rather than the context of a five-point partial amplitude, their formula does not exhibit manifest symmetry under permutations of the external momenta. But on the other hand, compared to \eqref{A5d3Ans}, it possesses an improved economy of presentation in that the answer is given as a sum over three rather than 12 matrix hypergeometric functions. The existence of such an economical reduction can be viewed as evidence of a kind of five-point BG amplitude relations. Indeed, if we define an ordered kinematic prefactor given by
\begin{align}
\mathcal{K}_{(12345)}
\equiv 
\frac{4
\cos(\pi s_{12})
\cos(\pi s_{45})
\cos\big(\pi (s_{14}-s_{25})\big)
}{
\sin(\pi s_{13})
\sin(\pi s_{14})
\sin(\pi s_{25})
\sin(\pi s_{35})
\cos\big(\pi (s_{12}+s_{23})\big)
\cos\big(\pi (s_{34}+s_{45})\big)
}\,,
\end{align}
then one can verify mathematically that the odd-$d$ causal diamond integrals are related as follows:
\begin{align}
\label{KArelation}
\mathcal{K}_{(12345)}\,A_{(12345)}^\text{($d$,Lor.)}
+
\mathcal{K}_{(13425)}\,A_{(13425)}^\text{($d$,Lor.)}
+
\mathcal{K}_{(14235)}\,A_{(14235)}^\text{($d$,Lor.)}
= \pi^{d-\frac{9}{2}}\frac{
\prod_{1\leq i < j \leq 5}
\Gamma(s_{ij}+1)
}{\Gamma(d-2)}
\,
P^{(d)}(s_{ij})\,.
\end{align}
For $d=1$, the right-hand side of \eqref{KArelation} vanishes, and the equation, together with \eqref{A5decomp}, reduces to the open string theory monodromy relations that reduce the number of independent partial five-point amplitudes to two \cite{Bjerrum-Bohr:2009ulz}. For odd $d>1$, the monodromy relations are instead inhomogeneous and so the reduction to two independent partial amplitudes is only true up to an additive correction given by gamma functions and polynomials in the kinematic invariants.

For even values of $d$, the full amplitude can be reduced further down to a dressed sum over just two causal diamonds. For if we introduce the ordered kinematic function given by
\begin{align}
H_{(12345)}
=1
&+\cot(\pi s_{12})\cot(\pi s_{34})
+\cot(\pi s_{23})\cot(\pi s_{45})
+\cot(\pi s_{34})\cot(\pi s_{15})
\nonumber \\ 
&+\cot(\pi s_{45})\cot(\pi s_{12})
+\cot(\pi s_{15})\cot(\pi s_{23})\,,
\end{align}
then one can show that for every even $d\geq 2$, it holds true that
\begin{align}
A_5^{(d)}=\frac{4A_{(12345)}^\text{($d$,Lor.)}}{H_{(12345)}}
+\frac{4A_{(13524)}^\text{($d$,Lor.)}}{H_{(13524)}}\,.
\end{align}
For details on the structure underlying the $d=2$ case of this equation, see \cite{Mizera:2016jhj,Mizera:2017cqs}.

\subsection{Five-point BG KLT relations}
\label{subsec:KLT}
Open and closed string amplitudes are related via KLT relations \cite{Kawai:1985xq}. For the bosonic string at five points, these relations can be expressed via the equation
\begin{align}
A_{(12345)}^\text{(2,Lor.)}
(s_{12},s_{13},s_{23},s_{24},s_{34})
=\frac{1}{4}\,\Big[
A_{(12345)}^\text{(1,Lor.)}
(\frac{s_{12}}{2},\frac{s_{13}}{2},\frac{s_{23}}{2},\frac{s_{24}}{2},\frac{s_{34}}{2})
\Big]^2\,,
\end{align}
which via equation \eqref{A5decomp} provides a way to compute the closed string amplitude from the open string partial amplitude $A_{(12345)}^\text{(1,Lor.)}$. In the more recent paper \cite{Bjerrum-Bohr:2024wyw}, four-point KLT relations were established for the BG family of dual models, relating partial amplitudes to full amplitudes at larger values of $d$. We are now in a position to extend the BG KLT relations to five points. To this end, it will be convenient for us to introduce a shorthand notation for the $d=1$ five-point partial amplitude with arguments transformed in a specific linear fashion:
\begin{align}
A_{ij}\equiv 
A_{(12345)}^\text{(1,Lor.)}
\big(
\frac{s_{12}+i}{2},
\frac{s_{13}+j}{2},
\frac{s_{23}+1}{2},
\frac{s_{24}}{2},
\frac{s_{34}}{2}
\big)\,.
\end{align}
With this definition in hand, we can now write down a relation between open string partials and causal diamonds for even $d>2$:
\begin{align}
\label{decomposition1}
A_{(12345)}^\text{($d$,Lor.)}
(s_{12},s_{13},s_{23},s_{24},s_{34})
=\frac{\pi^{d-2}}{2^{d/2}\Gamma(d-2)}
(\det \mathcal{S})^{\frac{d-4}{2}}
\Big[
\frac{A_{00}\,A_{11}-A_{10}\,A_{01}}{s_{23}+1}
\Big]\,.
\end{align}
It is perhaps worth emphasizing that this formula is by no means unique, there are other equivalent ways to formulate KLT-type BG relations. If we define
\begin{align}
\mathscr{A}_r^{(1)}\equiv 
A_{(12345)}^\text{(1,Lor.)}
\big(
\frac{s_{12}+\frac{d-2}{2}+r}{2},
\frac{s_{13}}{2},
\frac{s_{23}+\frac{d-2}{2}}{2},
\frac{s_{24}-r}{2},
\frac{s_{34}+\frac{d-2}{2}}{2}
\big)\,,
\end{align}
and introduce a shorthand for the five kinematic arguments,
\begin{align}
s=(s_{12},s_{13},s_{23},s_{24},s_{34})\,,
\end{align}
then the following relation holds for even $d\geq 2$:
\begin{align}
\label{decomposition2}
A_{(12345)}^\text{($d$,Lor.)}
(s)
=\frac{\pi^{d-2}}{4(s_{23}+1)_{\frac{d-2}{2}}(s_{34}+1)_{\frac{d-2}{2}}}
\sum_{p=0}^{\frac{d-2}{2}}
\binom{s_{24}+\frac{d-2}{2}}{\frac{d-2}{2}-p}\mathscr{A}_{-p}^{(1)}
\sum_{q=0}^p
\Big(
\binom{p}{q}
+\binom{p-1}{q-1}
\Big)
\frac{(-s_{24})_q}{(\frac{d}{2})_q}\mathscr{A}_q^{(1)}
\,.
\end{align}
One can also write down formulas expressing higher-$d$ causal diamonds as sums of products of lower-$d$ causal diamonds. For example, there is the following 1+3 formula:
\begin{align}
&\hspace{50mm}16(s_{25}+1)\,A_{(12345)}^\text{(4,Lor.)}(s)=
\\[2mm] \nonumber
&
s_{12}\,s_{34}\,
A_{(12345)}^\text{(1,Lor.)}(
\frac{s_{12}+1}{2},
\frac{s_{13}+1}{2},
\frac{s_{23}}{2},
\frac{s_{24}}{2},
\frac{s_{34}+1}{2}
)\,
A_{(12345)}^\text{(3,Lor.)}(
\frac{s_{12}-2}{2},
\frac{s_{13}}{2},
\frac{s_{23}}{2},
\frac{s_{24}}{2},
\frac{s_{34}-2}{2}
)
\\[1mm] \nonumber
&-
s_{13}\,s_{24}\,
A_{(12345)}^\text{(1,Lor.)}(
\frac{s_{12}}{2},
\frac{s_{13}+2}{2},
\frac{s_{23}}{2},
\frac{s_{24}+1}{2},
\frac{s_{34}}{2}
)\,
A_{(12345)}^\text{(3,Lor.)}(
\frac{s_{12}}{2},
\frac{s_{13}-2}{2},
\frac{s_{23}}{2},
\frac{s_{24}-2}{2},
\frac{s_{34}}{2}
)
\\[1mm] \nonumber
&+
(s_{14}+1)\,s_{23}\,
A_{(12345)}^\text{(1,Lor.)}(
\frac{s_{12}}{2},
\frac{s_{13}+1}{2},
\frac{s_{23}+1}{2},
\frac{s_{24}}{2},
\frac{s_{34}}{2}
)\,
A_{(12345)}^\text{(3,Lor.)}(
\frac{s_{12}}{2},
\frac{s_{13}}{2},
\frac{s_{23}-2}{2},
\frac{s_{24}}{2},
\frac{s_{34}}{2}
)\,.
\end{align}
One can write down many such formulas relating amplitudes across $d$ simply by taking the formulas \eqref{decomposition1} and \eqref{decomposition2} and using the recursion formula \eqref{loweringId} iteratively to re-express the $d=1$ string partial amplitudes in terms of any desired higher odd-$d$ amplitudes, but it is unclear if there is any value to such rewritings. 

There does however exist a crisp way to formulate a $d+d'$ addition formula in the form of a convolution identity. To write down this identity, it is convenient to introduce a notion of `dressed' amplitudes, defined as
\begin{align}
\widehat{A}_5^{(d)}
(s)
\equiv 
\frac{
\Gamma(-s_{12})\,
\Gamma(-s_{13})\,
\Gamma(-s_{23})\,
\Gamma(-s_{24})\,
\Gamma(-s_{34})
}{
\pi^d\,
\Gamma(
-s_{12}
-s_{13}
-s_{23}
-s_{24}
-s_{34}
-d
)
}\,A_5^{(d)}(s)\,.
\end{align}
The advertised convolution identity is then the following equality:
\begin{align}
\widehat{A}_5^{(d+d')}(s+s')
= \int_{\mathbb{R}^4}
\frac{
dt_{12}\,
dt_{13}\,
dt_{23}\,
dt_{24}
}{(2\pi)^4}
\,\widehat{A}_5^{(d)}(s+it)
\,\widehat{A}_5^{(d')}(s'-it)
\Big|_{t_{34}=-t_{12}-t_{13}-t_{23}-t_{24}}\,.
\end{align}

\section{Discussion}
\label{sec:discussion}

If one attempts through the most direct approach to extend bosonic string theory to branes through a continuation in the world-sheet/-volume dimension $d$, the resulting answer will differ drastically depending on whether one chooses as a starting point the Nambu-Goto action or the Veneziano amplitude. In this paper we have investigated the less-trodden path of seeking this generalization via the path founded on the amplitude and have studied the spectrum and higher-point amplitudes of the Brower-Goddard dual model that is constructed by uplifting the Koba-Nielsen integral to conformally invariant integrals for $d>2$.

An immediate concern that may be raised to this approach is non-locality. To obtain the Koba-Nielsen type power-law integrand for exponential vertex operators requires a logarithmic propagator. But for even worldvolume dimensions $d>2$, such a propagator requires a higher-derivative worldvolume action, and for odd $d$ a non-local action is needed, such as the kind of non-local non-linear sigma model proposed in \cite{Gubser:2019uyf}. However, as the arguments of Section \ref{sec:hyperbolic} suggest, this issue of non-locality need not pose a fundamental obstruction: the worldvolume admits an interpretation as the boundary of a hyperbolic bulk whose local action induces the requisite boundary logarithmic propagator to recover the Koba-Nielsen type integrands. Under this view, the odd-$d$ BG model is a model of \emph{open branes}.

A second set of more severe objections to the Brower-Goddard model is the presence of spinning tachyons for all $d>2$ and of massless higher-spin particles for even $d>2$ along with the four-point positivity issue described in Appendix \ref{appendix:tachyonic} and the six-point issue reported in \cite{Green:1991pa}. One may hope that these issues find their resolution in supersymmetric versions or string field theory avatars of the BG model, but raising such possibilities raises the questions of whether the flawed bosonic BG model has proved its mettle sufficiently to justify the effort of investigating such elaborations of the formalism and whether such higher-$d$ amplitude models should be regarded on an equal footing with the known higher-dimensional, non-unitary Liouville theory studied in Refs. \cite{Levy:2018bdc,Kislev:2022emm}.

The core two sets of results of this paper, in the sense of mathematical findings indicative of genuine physics contained in the BG model, consist of the irrep recombination reported in Sections \ref{sec:d3} and \ref{sec:dgeq3} and the five-point amplitude relations reported in Section \ref{sec:5ptAmps}. As an argument in favor of the relation between the model and branes, one may also adduce the fact that, for $D\geq d+2$, the spectrum constructions described in Sections \ref{sec:d3} and \ref{sec:dgeq3} always contain at the massless level the type of field a $d$-dimensional worldvolume naturally couples to, namely a $d$-form field. For odd $d$, the $d$-form field is the only massless field in the proposed DDF sector.

The observed irrep recombination suggests that the $d=3$ spectrum built from $D-2$ towers of quantum harmonic oscillators carrying 3$d$ spherical harmonic labels, projected down to worldvolume singlets, and graded according to the sum of spin labels furnishes a candidate lightcone spectrum.  It bears emphasizing, however, that irrep recombination is a necessary but by no means a sufficient condition for Lorentz invariance, and that this article has not produced evidence that unitarity and Lorentz symmetry align at a distinguished value of the spacetime dimension $D$. In fact, Subsection \ref{subsec:negative} provided counter-evidence for the existing DDF construction. If a distinguished $D$ does exist, irrep recombination alone cannot identify it since, as in lightcone quantization of bosonic string theory, recombination holds true equally for all $D$ \cite{Curtright:1986di}. For general even $d$, we also observed empirically that massive-level irrep recombination continues to hold true, while for odd $d>3$, we observed explicit violations of recombination. These violations, however, appear to be restricted at each odd $d>3$ to the first few massive levels, so that the evidence does not seem to preclude the possibility that an alternative DDF construction with some finite additional degrees of freedom could be free of the issue. 

On the amplitude side, the main indications that the BG models contain genuine physics are offered by the monodromy- and KLT-like relations formulated in terms of causal diamond integrals and described in Subsections \ref{subsec:monodromy} and \ref{subsec:KLT}. At the same time, these relations also highlight the difference that sets apart the odd-$d>1$ models: the five-point amplitude is no longer equal to a sum of twelve causal diamond integrals, an additional piece is needed also; and the monodromy relation \eqref{KArelation} becomes inhomogeneous.

To really make sense of the BG amplitudes as a toy model for brane amplitudes, it will be necessary to understand how a geometric decomposition analogous to the genus expansion can induce a perturbative expansion for branes. At face value this seems no easy feat as the sum over three-dimensional geometries is an inordinately unwieldy object. But the geometries relevant for the BG model may well form a restricted and much more manageable class. If the dynamical objects of the $d=3$ model are extended objects homeomorphic to two-spheres (boundaries of three-balls), one could imagine that the underlying partition function runs over the restricted family of geometries generated by spherical pairs of pants. Under this scenario, which seems related to the proposal advanced in the study of brane scattering in Ref. \cite{Kovacs:2015xha} (see also \cite{Liu:1996vi,Sugawara:2003ey,Horava:2008ih} for related work), the loop-counting parameter would be the first Betti number of the three-dimensional worldvolume. The scenario would also confer a special role to the kind of bulk extension described in Section \ref{sec:hyperbolic}. For while the first Betti number cannot be obtained from a local integral over the three-dimensional worldvolume, it could arise from an integral over a four-dimensional bulk extension. For more general values of $d$, the loop-counting parameter could be set by the Euler characteristic of the worldvolume for even $d$ and by the Euler characteristic of the bulk extension thereof for odd $d$. 

As for the number of target space dimensions which might provide the critical dimensions for the various BG models, if such critical dimensions exist at all, one could try to probe the question with a Casimir energy computation. For $d=1$ and $d=2$, the value of the critical dimension can be recovered by summing over the zero-point energies of all the harmonic oscillators in the DDF construction via zeta function regularization and matching the zero-point energy with the leading pole of the amplitude: $-1=\frac{D-2}{2}\sum_{n=1}^\infty n$ gives $D=26$. If we naively carry out this same calculation for $d=3$, the equation $-3=\frac{D-2}{2}\sum_{\ell = 1}^\infty \ell\,\rho_\ell$ with a degeneracy $\rho_\ell=2\ell+1$ would tell us that $D=74$. As it happens, this number is below the apparent partial-wave positivity bound for the $d=3$ BG model of $\frac{1076}{13}\approx 82.77$ arising from the spin-ten partial wave coefficient of the pole at $s=9$. But it seems difficult to attach any importance to this circumstance in light of the above-mentioned issues with the BG amplitudes. And for $d>3$ the Casimir calculation produces non-integer values of $D$ for the existing DDF constructions. Moreover, the Casimir calculation is highly sensitive to any missing degrees of freedom, and as described in Sections \ref{sec:d3} and \ref{sec:dgeq3}, the current DDF proposal at general $d$ is at best incomplete. 

Another possibility one could investigate, instead of trying to identify BG versions of critical string theory, is to search for BG versions of 2$D$ string theory. The intuitive motivation for this line of inquiry is the fact that when an extended dynamical object carries the same number of dimensions as the space it inhabits, it no longer needs to be infinitely thin in any direction. An approach one could adopt is to consider what kind of constraints one might impose to remove ghosts in such a setup. In fact, if in addition to the finite conformal constraints for $d>2$, one also imposes the infinite holomorphic Virasoro constraints for every plane in the worldvolume, takes the closure of these constraints and their adjoints under commutation, and imposes all lowering elements as constraints, then it appears that one successfully removes all negative-norm states from the non-tachyonic levels in spacetime dimensions $D \leq d+1$. However, on formally extending the resulting constraints down to $d=1$, the constraints remove physical string states, with the surviving massive states being the subsector referred to by Ref. \cite{Markou:2023ffh} as the `principal embedding' of physical states (see also \cite{Basile:2026izi}). And for $d>2$, negative-norm states remain present at the tachyonic levels under this construction, and the surviving states are too sparse to match the non-zero partial waves of the BG dual models. Exploring this possibility further therefore means leaving behind the amplitude-founded approach that propelled the present work forward.

\subsection*{Acknowledgement}

The author is grateful to Piljin Yi for illuminating discussions. This work is supported by the Korea Institute for Advanced Study (KIAS) Grant PG095901. 

ChatGPT Astra and Claude Fable and Opus provided valuable aid in carrying out calculations, writing code to work out the irreps listed in Appendix \ref{appendix:Irreps}, identifying relevant literature, proof-reading the article, and typesetting the bibliography.

\appendix

\section{Tachyonic positivity violations}
\label{appendix:tachyonic}

In this appendix we show by explicit example that the first spinning tachyonic pole of the Brower-Goddard amplitude for $d>2$ produces a violation of positive factorization for real momenta in the sense that if the spinning tachyonic pole factorizes on states, then those states must include some with negative norm. The example is realized for the first non-constant residue of the full BG amplitude. In terms of Mandelstam invariants $s=-(k_1+k_2)^2$ and $t=-(k_1+k_4)^2$, this residue is given by
\begin{align}
\mathcal{R}(k_1,...,k_4) \equiv 
-\underset{s=-d+2}{\text{Res}}A^{(d)}_4(s,t)
=\frac{\pi^{d/2}}{2\Gamma(\frac{d+2}{2})}
(t+2d)(t+d+2)\,.
\end{align}
This pole is tachyonic for $d>2$. We can write down the following matrix of residues:
\begin{align}
G \equiv \left(
\begin{matrix}
\mathcal{R}(p_1,p_2,-p_1,-p_2)
&
\mathcal{R}(p_1,p_2,p_3,p_4)
\\
\mathcal{R}(-p_3,-p_4,-p_1,-p_2)
&
\mathcal{R}(-p_3,-p_4,p_3,p_4)
\end{matrix}\right)
\end{align}
and evaluate its determinant as a function of $t$,
\begin{align}
\label{detG}
\det G  = -\frac{\pi^d}{4\Gamma(\frac{d+2}{2})^2}
t(t+3d+2)\Big[\Big(t+\frac{3d+2}{2}\Big)^2+\frac{7d^2+20d-4}{4}\Big]\,.
\end{align}
If the pole factorizes through intermediate states with a positive semi-definite inner product, then $G$ must be the Gram matrix for two vectors of cubic couplings, and its eigenvalues must all be non-negative, see e.g. \cite{Cheung:2026lpv} for more details. 

For general four-point $s$-channel scattering of particles with mass $m$, the ordinary physical region for the $t$ Mandelstam invariant is the interval 
\begin{align}
\label{iInterval}
4m^2-s \leq t \leq 0\,. 
\end{align}
And for any value of $t$ in this interval, the Gram determinant \eqref{detG} is non-negative. However, the standard interval \eqref{iInterval} applies only to non-tachyonic poles. For a tachyonic pole with $s<0$, positive values of $t$ are possible, which means the Gram determinant is sometimes negative. To see this explicitly in an example valid for all $D\geq 3$, we can consider the following configuration of external momenta that sits at the $s=-d+2$ pole:
\begin{align}
\nonumber
p_1^\mu=\,&\big(0,\frac{\sqrt{d-2}}{2},\frac{\sqrt{3d+2}}{2},0,...,0\big)\,,
\\
\nonumber
p_2^\mu=\,&\big(0,\frac{\sqrt{d-2}}{2},-\frac{\sqrt{3d+2}}{2},0,...,0\big)\,,
\\[-2.3mm]
\label{pConfig}
\\[-2.3mm]
\nonumber
p_3^\mu=\,&\big(\frac{\sqrt{3d+2}}{2}\sinh\eta,-\frac{\sqrt{d-2}}{2},\frac{\sqrt{3d+2}}{2}\cosh\eta,0,...,0\big)\,,
\\
\nonumber
p_4^\mu=\,&\big(-\frac{\sqrt{3d+2}}{2}\sinh\eta,-\frac{\sqrt{d-2}}{2},-\frac{\sqrt{3d+2}}{2}\cosh\eta,0,...,0\big)\,.
\end{align}
It can be straightforwardly verified that the configuration satisfies the on-shell conditions,
\begin{align}
p_1^\mu+p_2^\mu+p_3^\mu+p_4^\mu=0\,, \hspace{15mm} p_1^2=p_2^2=p_3^2=p_4^2=d\,.
\end{align}
But for this configuration $G$ has a negative determinant for all non-zero values of $\eta$:
\begin{align}
\label{detGagain}
\det G= - \frac{\pi^d}{64\Gamma(\frac{d+2}{2})^2}
(2+3d)^2(\sinh\eta)^2\big(
16d(d+2)+(3d+2)^2(\sinh\eta)^2
\big)\,.
\end{align}
The right-hand side of \eqref{detGagain} is negative for all $d$, including $d=1$ and $d=2$. But the open string at $d=1$ evades this example because the momenta cease to be real-valued. The closed string at $d=2$ evades the example because the total momentum becomes identically zero, $p_1^\mu+p_2^\mu\big|_{d=2}=(0,0,0,0,...,0)$, meaning this is a singular configuration, for which $p_1^\mu+p_2^\mu$ cannot be Lorentz transformed into any non-zero vector, whereas on-shell configurations with $p_1^\mu+p_2^\mu\big|_{d=2}=E(1,1,0,0,...,0)$ for non-zero $E$ can be checked to have a non-negative determinant and do not interpolate to \eqref{pConfig} with $d=2$ as $E\rightarrow 0$.

The above argument relies on real-valued external momenta. The tachyonic equation of motion also admits imaginary-frequency solutions, and if the tachyonic $S$-matrix is interpreted as applying to external momenta with imaginary center-of-mass energies, the little group is the compact group $SO(D-1)$ rather than the non-compact $SO(1,D-2)$. This interpretation was implicitly adopted in the partial wave positivity analyses of \cite{Natsuume:1993ix,Bjerrum-Bohr:2024wyw}.

\section{Spherical Harmonic Identities}
\label{appendix:Harmonics}

This appendix presents an elementary derivation of the identities \eqref{idToDerive} and \eqref{idToProve2}, which were used to obtain the formula for the translation generators in terms of the normal mode oscillators and to verify the formula for special conformal transformation generators. Our starting point is to recall that the spherical harmonics are defined from the fact that under a suitable overall rescaling,
\begin{align}
r^\ell Y_{\ell j}(\Omega)= H_{\ell j}(r,\Omega) \,,
\end{align}
they produce the set of polynomials $H_{\ell j}$ that are harmonic and homogeneous of degree $\ell$, which means that
\begin{align}
\partial^2 H_{\ell j}=0\,,
\hspace{10mm}
x_a \partial_a H_{\ell j}=\ell\,H_{\ell j}\,.
\end{align}
We therefore have that
\begin{align}
\label{A3}
\partial^2(x_a H_{\ell j})=\,&2\partial_a H_{\ell j}\,,
\\[2mm] \nonumber
\partial^2(r^2\partial_a H_{\ell j})
=\,&(\partial^2 r^2)\partial_aH_{\ell j} +4x_b\partial_b\partial_aH_{\ell j}
\\ \nonumber
=\,&2d\partial_aH_{\ell j} +4\partial_a(x_b\partial_bH_{\ell j})
-4\delta_{a,b}\partial_bH_{\ell j}
\\ \nonumber
=\,&2d\partial_aH_{\ell j} +4\ell\partial_a H_{\ell j}
-4\partial_a H_{\ell j}
\\
=\,&2(d+2\ell-2)\partial_a H_{\ell j}\,.
\label{A4}
\end{align}
By equations \eqref{A3} and \eqref{A4}, one finds that
\begin{align}
\label{firsteq}
0 = \partial^2(x_aH_{\ell j}-\frac{r^2}{d+2\ell-2}\partial_a H_{\ell j})\,.
\end{align}
Now, using the fact that $\Omega_a$ carries spin one, we must be able to write, for some coefficients $(C^+_{a\ell})_{jj'}$ and $(C^-_{a\ell})_{jj'}$, 
\begin{align}
\label{OmegaY}
\Omega_a Y_{\ell j}
=
\sum_{j'}(C^+_{a\ell})_{jj'}\,Y_{\ell+1,j'}+
\sum_{j'}(C^-_{a\ell})_{jj'}\,Y_{\ell-1,j'}\,.
\end{align}
The coefficients can be extracted using the orthonormality condition of the spherical harmonics, whereby we recover the definition of $(C^\pm_{a\ell})_{jj'}$ given in equation \eqref{Cpm}. Next, multiplying \eqref{OmegaY} with $r^{\ell +1}$ and acting with $\partial^2$ gives
\begin{align}
\label{secondeq}
\partial^2(x_a H_{\ell j})
=
\partial^2(r^2
\sum_{j'}(C^-_{a\ell})_{jj'}\,H_{\ell-1,j'})\,.
\end{align}
Using \eqref{firsteq}, we can rewrite this equation as
\begin{align}
0 =\,&
\partial^2\Big(r^2
\sum_{j'}(C^-_{a\ell})_{jj'}\,H_{\ell-1,j'}-\frac{r^2}{d+2\ell-2}\partial_a H_{\ell j}\Big)
\nonumber \\
=\,&
2(d+2x_b\partial_b)\sum_{j'}(C^-_{a\ell})_{jj'}\,H_{\ell-1,j'}-\frac{2(d+2x_b\partial_b)}{d+2\ell-2}\partial_a H_{\ell j}
\\ \nonumber
=\,&
2(d+2\ell-2)\sum_{j'}(C^-_{a\ell})_{jj'}\,H_{\ell-1,j'}-\frac{2(d+2\ell - 2)}{d+2\ell-2}\partial_a H_{\ell j}\,.
\end{align}
By evaluating this last equation at $r=1$ we see that
\begin{align}
\frac{1}{d+2\ell-2}\partial_a H_{\ell j}\big|_{r=1}=\,&
\sum_{j'}(C^-_{a\ell})_{jj'}\,Y_{\ell-1,j'}\,.
\end{align}
Rewriting now the Cartesian derivative in radial coordinates
\begin{align}
\partial_a = \frac{x_a}{r}\partial_r+\frac{1}{r}\partial_{\Omega_a}\,,
\hspace{15mm}
\partial_{\Omega_a}
\equiv (\delta_{ab}-\Omega_a\,\Omega_b)
\frac{\partial}{\partial \Omega_b}\,,
\end{align}
we see that 
\begin{align}
\nonumber
\partial_a(r^{-n}Y_{\ell j})
=\,&
\partial_a(r^{-n-\ell}H_{\ell j})
=
-(n+\ell)\frac{x_a}{r^{n+\ell+2}}H_{\ell j}
+\frac{1}{r^{n+\ell}}\partial_aH_{\ell j}
\\ \nonumber
=\,&
r^{-n-1}\Big[
-(n+\ell)\Omega_a Y_{\ell j}
+(d+2\ell-2)\sum_{j'}(C^-_{a\ell})_{jj'}\,Y_{\ell-1,j'}\Big]
\\
=\,&
r^{-n-1}\Big[
-(n+\ell)\sum_{j'}(C^+_{a\ell})_{jj'}\,Y_{\ell+1,j'}
+(d+\ell-n-2)\sum_{j'}(C^-_{a\ell})_{jj'}\,Y_{\ell-1,j'}\Big]\,.
\label{subtrahend}
\end{align}
This last equation \eqref{subtrahend} we recognize as \eqref{idToDerive}, the first identity we were to derive.

To obtain the second identity, we observe the following:
\begin{align}
x\cdot \partial (r^{-n}Y_{\ell j})
=\,&x\cdot \partial (r^{-n-\ell}H_{\ell j})
=x\cdot \partial (r^{-n-\ell})H_{\ell j}
+\frac{1}{r^{n+\ell}}x\cdot \partial H_{\ell j}
\\ \nonumber
=\,&-\frac{n+\ell}{r^{n+\ell}}H_{\ell j}
+\frac{\ell}{r^{n+\ell}} H_{\ell j}
=-nr^{-n-\ell}H_{\ell j}
=-nr^{-n}Y_{\ell j}\,.
\end{align}
Multiplying this last equation by $2x_a$ and using equation \eqref{OmegaY}, we see that
\begin{align}
2x_a\, x\cdot \partial (r^{-n}Y_{\ell j})
=-2nr^{-n+1}\bigg[
\sum_{j'}(C_{a\ell}^+)_{jj'}\,Y_{\ell+1,j'}+\sum_{j'}(C_{a\ell}^-)_{jj'}\,Y_{\ell-1,j'}
\bigg]\,.
\label{minuend}
\end{align}
Finally, subtracting $r^2$ times \eqref{subtrahend} from \eqref{minuend}, we obtain \eqref{idToProve2}, the second identity we set out to derive.

\section{Details of the $d=3$ DDF construction}
\label{appendix:DDF3d}

Subsection \ref{sec:ProtoDDF} of the main text presented the formulas \eqref{cAnsatz} and \eqref{Cformula} for (undressed) proto-DDF operators and stated that they could be established recursively. This appendix presents the advertised recursive construction. Our goal here then is to realize operators $(c_{\ell m}^j)^\dagger$ that, within the space of states with allowed momenta, commute with the conformal lowering operators $L_0^-$, $L_1^-$, and $L_{-1}^-$. We will therefore treat \eqref{cAnsatz} as an ansatz and proceed to determine values for the coefficients such that the desired commutation relations ensue, and thereby recover \eqref{Cformula}.

Before providing a general construction, we will first consider the simplest two types of proto-DDF operators as warm-up exercises.

\subsubsection{Level 1}
The simplest proto-DDF operators are given simply by the spin-one transverse operators:
\begin{align}
(c_{1m}^j)^\dagger=(T_{1m}^j)^\dagger\,.
\end{align}
Since $\epsilon^j\cdot p_0 = 0 = \epsilon^j\cdot k_0$, the transverse vectors  are orthogonal to the allowed momenta, $\epsilon^j\cdot p_A =0$, and in consequence, the commutator of $(c_{1m}^j)^\dagger$ with a lowering operator vanishes on states with allowed momenta:
\begin{align}
[L_\alpha^-,(c_{1m}^j)^\dagger]\,\ket{\,\cdot\,;p_A^\mu}=-(-1)^\alpha\,\sqrt{2}\, P\cdot \epsilon^j\,\delta_{m,-\alpha}\,\ket{\,\cdot\,;p_A^\mu}=0\,.
\end{align}

\subsubsection{Level 2}

The second-simplest proto-DDF operators involve the operator $(c_{2m}^j)^\dagger$, which means we need to consider the level-two terms of the lowering operators:
\begin{align}
L_1^-\ni\,&
\sqrt{2}P\cdot b_{11-1}
+\bigg(
2(b_{11-1})^\dagger\cdot b_{22-2}
+\sqrt{2}(b_{110})^\dagger\cdot b_{22-1}
+\sqrt{\frac{2}{3}}(b_{111})^\dagger\cdot b_{220}
\bigg)\,,
\\
L_0^-\ni\,&
-\sqrt{2}P\cdot b_{110}
-\bigg(
\sqrt{2}(b_{11-1})^\dagger\cdot b_{22-1}
+2\sqrt{\frac{2}{3}}(b_{110})^\dagger\cdot b_{220}
+\sqrt{2}(b_{111})^\dagger\cdot b_{221}
\bigg)\,,
\\
L_{-1}^-\ni\,&
\sqrt{2}P\cdot b_{111}
+\bigg(
\sqrt{\frac{2}{3}}(b_{11-1})^\dagger\cdot b_{220}
+\sqrt{2}(b_{110})^\dagger\cdot b_{221}
+2(b_{111})^\dagger\cdot b_{222}
\bigg)\,.
\label{L-1terms}
\end{align}
The level-two transverse operators no longer furnish proto-DDF operators on their own. For example, we see from the last term in \eqref{L-1terms} that
\begin{align}
[L_{-1}^-,(T_{22}^j)^\dagger]
=2(T_{11}^j)^\dagger\,.
\end{align}
But we can cancel this non-zero commutator by subtracting another term containing the longitudinal operator $(U_{11})^\dagger$. For by virtue of the oscillator commutator
\begin{align}
[L_{-1}^-,(U_{11})^\dagger]
=\sqrt{2} P\cdot k_0 = \sqrt{2}\,,
\end{align}
where the last equality is valid on allowed states, we see that the following operator has a vanishing commutator with $L_{-1}^-$ (and with $L_{0}^-$ and $L_{1}^-$) on the set of states with allowed momenta:
\begin{align}
(c_{22}^j)^\dagger = (T_{22}^j)^\dagger-\sqrt{2}(U_{11})^\dagger(T_{11}^j)^\dagger\,.
\label{c22}
\end{align}
Similarly we can construct spin-two proto-DDF operators with $m<2$ by subtracting compensating longitudinal terms from the spin-two transverse operator:
\begin{align}
(c_{21}^j)^\dagger =\,& (T_{21}^j)^\dagger
-(U_{11})^\dagger(T_{10}^j)^\dagger
-(U_{10})^\dagger(T_{11}^j)^\dagger\,,
\label{c21}
\\
(c_{20}^j)^\dagger =\,& (T_{20}^j)^\dagger
-\frac{1}{\sqrt{3}}(U_{11})^\dagger(T_{1-1}^j)^\dagger
-\frac{1}{\sqrt{3}}(U_{1-1})^\dagger(T_{11}^j)^\dagger
-\frac{2}{\sqrt{3}}(U_{10})^\dagger(T_{10}^j)^\dagger\,,
\end{align}
and proto-DDF operators with negative values of $m$ are obtained merely by reversing the signs of all the magnetic quantum numbers in \eqref{c22} and \eqref{c21}.

\subsubsection{Level $L$}

\begin{figure}
\centering
\begin{align*}
&\begin{matrix}\text{
\scalebox{0.9}{
\begin{tikzpicture}[x=1.3cm,y=1.3cm]
\node at (0,3.4)  {$(T^j_{\ell m})^\dagger(U_{3-\ell,1-m})^\dagger$};
\draw [thick,-Stealth](-3.5,0.75) -- (3.5,0.75);
\node at (3.75,0.75)  {$m$};
\node at (3,0.45)  {3};
\node at (2,0.45)  {2};
\node at (1,0.45)  {1};
\node at (0,0.45)  {0};
\node at (-1,0.45)  {$-1$};
\node at (-2,0.45)  {$-2$};
\node at (-3,0.45)  {$-3$};
\draw [thick](3,0.65) -- (3,0.75);
\draw [thick](2,0.65) -- (2,0.75);
\draw [thick](1,0.65) -- (1,0.75);
\draw [thick](0,0.65) -- (0,0.75);
\draw [thick](-1,0.65) -- (-1,0.75);
\draw [thick](-2,0.65) -- (-2,0.75);
\draw [thick](-3,0.65) -- (-3,0.75);
\draw [thick,-Stealth](4,1) -- (4,2.75+0.75/2);
\node at (4,3.4)  {$\ell$};
\draw [thick](4,1.25) -- (4.1,1.25);
\draw [thick](4,2) -- (4.1,2);
\draw [thick](4,2.75) -- (4.1,2.75);
\node at (4.3,2.75)  {3};
\node at (4.3,2)  {2};
\node at (4.3,1.25)  {1};
\draw [very thick,lightgray1](0,1.25) -- (-1,2);
\draw [very thick,lightgray1](-1,1.25) -- (-2,2);
\draw [very thick,lightgray1](-1,1.25) -- (-1,2);
\draw [very thick,lightgray1](0,2) -- (0,2.75);
\draw [very thick,lightgray1](0,2) -- (1,2.75);
\draw [very thick,lightgray1](0,2) -- (-1,2.75);
\draw [very thick,lightgray1](-2,2) -- (-3,2.75);
\draw [very thick,lightgray1](-2,2) -- (-2,2.75);
\draw [very thick,lightgray1](-2,2) -- (-1,2.75);
\draw [very thick,lightgray1](-1,2) -- (-2,2.75);
\draw [very thick,lightgray1](-1,2) -- (-1,2.75);
\draw [very thick,lightgray1](-1,2) -- (0,2.75);
\draw [very thick,lightgray1](0,2) -- (-1,2.75);
\draw [very thick,lightgray1](0,2) -- (0,2.75);
\draw [very thick,lightgray1](1,2) -- (0,2.75);
\draw [very thick,lightgray1](1,2) -- (2,2.75);
\draw [very thick,lightgray1](2,2) -- (2,2.75);
\draw [very thick,lightgray1](2,2) -- (3,2.75);
\draw [very thick,red](0,1.25) -- (0,2);
\draw [very thick,red](0,1.25) -- (1,2);
\draw [very thick,red](1,1.25) -- (0,2);
\draw [very thick,red](1,1.25) -- (1,2);
\draw [very thick,red](1,1.25) -- (2,2);
\draw [very thick,red](-1,1.25) -- (0,2);
\draw [very thick,red](0,2) -- (1,2.75);
\draw [very thick,red](1,2) -- (1,2.75);
\draw [very thick,red](2,2) -- (1,2.75);
\filldraw[white] (0,1.25) circle (4pt);
\filldraw[black] (0,1.25) circle (2pt);
\filldraw[white] (1,1.25) circle (3pt);
\filldraw[black] (1,1.25) circle (2pt);
\filldraw[white] (-1,1.25) circle (3pt);
\filldraw[black] (-1,1.25) circle (2pt);
\filldraw[white] (0,2) circle (3pt);
\filldraw[black] (0,2) circle (2pt);
\filldraw[white] (1,2) circle (3pt);
\filldraw[black] (1,2) circle (2pt);
\filldraw[white] (-1,2) circle (3pt);
\filldraw[black] (-1,2) circle (2pt);
\filldraw[white] (2,2) circle (3pt);
\filldraw[black] (2,2) circle (2pt);
\filldraw[white] (-2,2) circle (3pt);
\filldraw[black] (-2,2) circle (2pt);
\filldraw[white] (0,2.75) circle (3pt);
\filldraw[black] (0,2.75) circle (2pt);
\filldraw[white] (1,2.75) circle (3.5pt);
\filldraw[darkRed] (1,2.75) circle (2.5pt);
\filldraw[white] (-1,2.75) circle (3pt);
\filldraw[black] (-1,2.75) circle (2pt);
\filldraw[white] (2,2.75) circle (3pt);
\filldraw[black] (2,2.75) circle (2pt);
\filldraw[white] (-2,2.75) circle (3pt);
\filldraw[black] (-2,2.75) circle (2pt);
\filldraw[white] (3,2.75) circle (3pt);
\filldraw[black] (3,2.75) circle (2pt);
\filldraw[white] (-3,2.75) circle (3pt);
\filldraw[black] (-3,2.75) circle (2pt);
\end{tikzpicture}}}
\end{matrix}
\end{align*}
\caption{\label{fig:CommutatorPaths} 
Construction of proto-DDF operators: Starting from the transverse operator $(T_{31}^j)^\dagger$, by demanding that the commutator with the lowering operators $L_{\beta}^-$ vanishes for $\beta\in\{-1,0,1\}$, one can iteratively determine the coefficients of the terms of the form $(T^j_{3-k,1-\alpha})^\dagger(U_{k,\alpha})^\dagger$. Diagrammatically, this amounts to starting at the vertex $(m,\ell)=(1,3)$ colored in brown and moving downwards along the edges on the lattice. Some vertices can be reached by multiple paths: $(T^j_{10})^\dagger(U_{21})^\dagger$ and $(T^j_{11})^\dagger(U_{20})^\dagger$. It is a self-consistency requirement of the proto-DDF operator construction that one obtains the same values for the coefficients of these terms irrespectively of the path taken. 
} 
\end{figure}
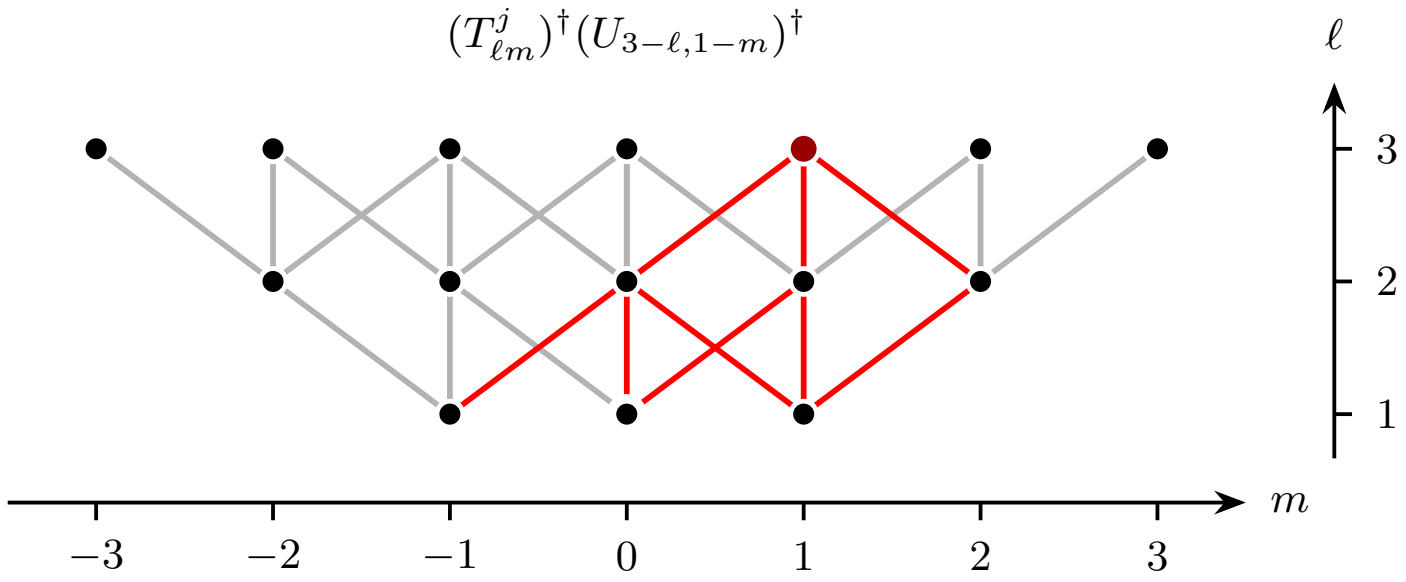

We are now in a position to formulate the general construction of spin-$L$ proto-DDF operators $(c_{LM}^j)^\dagger$:
\\[4mm]
The leading term is given by the spin-$L$ transverse operator $(T_{L M}^j)^\dagger$. We can think of this term as a seed. In order for all commutators with the lowering operators to vanish, the seed requires us to add in a signed triangular tower of terms with lower-spin transverse operators, as shown in Figure \ref{fig:CommutatorPaths}. To preserve total oscillator level $L$ and magnetic quantum number $M$, terms with lowered-spin transverse operators are multiplied with raised-spin longitudinal operators, and so the proto-DDF operator takes on the form
\eqref{cAnsatz}
for a set of real-valued coefficients $C_{LM}^{k\alpha}$ that are determined from the commutators with the lowering operators.
\\[4mm]
For the case $k=1$, the coefficients are determined by a straightforward adaptation of the same reasoning used to determine the level-two proto-DDF operators, producing the formula
\begin{align}
C_{LM}^{1\alpha}
=-\frac{1}{\sqrt{2}}f_{-\alpha}(L,M)\,,
\end{align}
provided that $L-1\geq |M-\alpha|$. For $m$-type quantum numbers can never exceed $\ell$-type quantum numbers in absolute value, so $C_{LM}^{k\alpha}$ is zero whenever 
\begin{align}
\label{spinConstraint}
|\alpha|>k
\hspace{5mm}
\text{or}
\hspace{5mm}
L-k<|M-\alpha|\,.
\end{align}
Meanwhile, switching now to the rescaled lowering operators $\mathcal{L}_\alpha^- = -(-1)^\alpha L_\alpha^-$ of equation \eqref{Lrescaled}, to determine the non-zero coefficients of the terms with $k>1$, observe that, for $\beta\in\{-1,0,1\}$, taking the commutator of a lowering operator $\mathcal{L}_\beta^-$ with $(c_{LM}^j)^\dagger$ produces two kinds of terms: terms where a transverse operator $(T^j)^\dagger$ has its spin lowered and terms where a longitudinal operator $U^\dagger$ has its spin lowered. This follows simply from the abstract commutator identity $[\mathcal{L},TU]=T[\mathcal{L},U]+[\mathcal{L},T]U$. In order for the commutator $[\mathcal{L}_\beta^-,(c_{LM}^j)^\dagger]$ to vanish, each coefficient in the resulting linear combination must equal zero after grouping terms according to operator products $(T_{L-k,M-\alpha}^j)^\dagger(U_{k-1,\alpha+\beta})^\dagger$. More explicitly, the same operator product is produced by the following contribution to $[\mathcal{L}_\beta^-,(c_{LM}^j)^\dagger]$:
\begin{align}
\label{contribution1}
C_{LM}^{k,\alpha}\,(T^j_{L-k,M-\alpha})^\dagger[\mathcal{L}_\beta^-,(U_{k,\alpha})^\dagger]
\end{align}
as is produced by the contribution
\begin{align}
\label{contribution2}
C_{LM}^{k-1,\alpha+\beta}\,[\mathcal{L}_\beta^-,(T_{L-k+1,M-\alpha-\beta}^j)^\dagger](U_{k-1,\alpha+\beta})^\dagger\,.
\end{align}
Demanding that the sum of \eqref{contribution1} and \eqref{contribution2} vanishes produces the following identity:
\begin{align}
\label{Crecursion}
f_\beta(k,\alpha)\,C_{LM}^{k,\alpha}
+f_\beta(L-k+1,M-\alpha-\beta)\,C_{LM}^{k-1,\alpha+\beta}=0\,.
\end{align}
This equation provides a recursion relation by which the coefficient $C_{LM}^{k,\alpha}$ is uniquely determined from the coefficient $C_{LM}^{k-1,\alpha+\beta}$. But $\beta$ has three possible values, and so the coefficient $C_{LM}^{k,\alpha}$ is over-constrained (except in boundary cases where the restriction \eqref{spinConstraint} eliminates some of the possible $\beta$ values). Hence, the present proto-DDF construction, where coefficients $C_{LM}^{k,\alpha}$ are recursively built up in increasing values of $k$ from 1 to $L-1$, is only well-posed if the coefficient values obtained are independent of the path by which a coefficient $C_{LM}^{k,\alpha}$ is determined from a sequence of coefficients $C_{LM}^{k',\alpha'}$ with $k'<k$. 

One way to show that path-independence is indeed a true property of the construction is to establish path independence for a set of four basis loops in the diagrammatic depiction of Figure \ref{fig:CommutatorPaths}. To do so, let us first rewrite the recursion relation \eqref{Crecursion} in the following form, valid for admissible edges with $k\geq 1$,
\begin{align}
C_{LM}^{k+1,\alpha+\beta}
=
-h_{L,M}^{k,\alpha,\beta} \,
C_{LM}^{k,\alpha}
\,,
\hspace{15mm}
h_{L,M}^{k,\alpha,\beta} \equiv \frac{f_{-\beta}(L-k,M-\alpha)}{f_{-\beta}(k+1,\alpha+\beta)}\,.
\end{align}
The starting cases with $k=0$ we can define separately as
\begin{align}
C_{LM}^{0,0}=1\,,
\hspace{15mm}
h_{L,M}^{0,0,\beta}
=\frac{1}{\sqrt{2}}\,f_{-\beta}(L,M)\,.
\end{align}
In this notation the four basis loops and their path independence amount to the following identities, which can be straightforwardly verified by hand or by computer:
\begin{align}
\begin{matrix}
\text{\scalebox{0.9}{
\begin{tikzpicture}[x=1.3cm,y=1.3cm]
\draw [very thick,red](-1,1.25) -- (-1,2);
\draw [very thick,red](-1,1.25) -- (-2,2);
\draw [very thick,red](-1,2) -- (-1,2.75);
\draw [very thick,red](-2,2) -- (-1,2.75);
\filldraw[white] (-1,1.25) circle (3pt);
\filldraw[black] (-1,1.25) circle (2pt);
\filldraw[white] (-1,2) circle (3pt);
\filldraw[black] (-1,2) circle (2pt);
\filldraw[white] (-2,2) circle (3pt);
\filldraw[black] (-2,2) circle (2pt);
\filldraw[white] (-1,2.75) circle (3.5pt);
\filldraw[darkRed] (-1,2.75) circle (2.5pt);
\end{tikzpicture}}}
\end{matrix}
\hspace{8mm}
&
h_{L,M}^{k,\alpha,0}\,
h_{L,M}^{k+1,\alpha,0}
=
h_{L,M}^{k,\alpha,1}\,
h_{L,M}^{k+1,\alpha+1,-1}\,,
\\[-10mm]
&h_{L,M}^{k,\alpha,0}\,
h_{L,M}^{k+1,\alpha,0}
=
h_{L,M}^{k,\alpha,-1}\,
h_{L,M}^{k+1,\alpha-1,+1}\,,
\hspace{6mm}
\begin{matrix}
\text{
\scalebox{0.9}{
\begin{tikzpicture}[x=1.3cm,y=1.3cm]
\draw [very thick,red](-1,1.25) -- (-0,2);
\draw [very thick,red](-1,1.25) -- (-1,2);
\draw [very thick,red](-0,2) -- (-1,2.75);
\draw [very thick,red](-1,2) -- (-1,2.75);
\filldraw[white] (-1,1.25) circle (3pt);
\filldraw[black] (-1,1.25) circle (2pt);
\filldraw[white] (-0,2) circle (3pt);
\filldraw[black] (-0,2) circle (2pt);
\filldraw[white] (-1,2) circle (3pt);
\filldraw[black] (-1,2) circle (2pt);
\filldraw[white] (-1,2.75) circle (3.5pt);
\filldraw[darkRed] (-1,2.75) circle (2.5pt);
\end{tikzpicture}}}
\end{matrix}
\\[-10mm]
\begin{matrix}
\text{
\scalebox{0.9}{
\begin{tikzpicture}[x=1.3cm,y=1.3cm]
\draw [very thick,red](-0,1.25) -- (-0,2);
\draw [very thick,red](-0,1.25) -- (-1,2);
\draw [very thick,red](-0,2) -- (-1,2.75);
\draw [very thick,red](-1,2) -- (-1,2.75);
\filldraw[white] (-0,1.25) circle (3pt);
\filldraw[black] (-0,1.25) circle (2pt);
\filldraw[white] (-0,2) circle (3pt);
\filldraw[black] (-0,2) circle (2pt);
\filldraw[white] (-1,2) circle (3pt);
\filldraw[black] (-1,2) circle (2pt);
\filldraw[white] (-1,2.75) circle (3.5pt);
\filldraw[darkRed] (-1,2.75) circle (2.5pt);
\end{tikzpicture}}}
\end{matrix}
\hspace{10mm}
&h_{L,M}^{k,\alpha,-1}\,
h_{L,M}^{k+1,\alpha-1,0}
=
h_{L,M}^{k,\alpha,0}\,
h_{L,M}^{k+1,\alpha,-1}\,,
\\[-10mm]
&h_{L,M}^{k,\alpha,+1}\,
h_{L,M}^{k+1,\alpha+1,0}
=
h_{L,M}^{k,\alpha,0}\,
h_{L,M}^{k+1,\alpha,+1}\,.
\hspace{8mm}
\begin{matrix}
\text{\scalebox{0.9}{
\begin{tikzpicture}[x=1.3cm,y=1.3cm]
\draw [very thick,red](-2,1.25) -- (-1,2);
\draw [very thick,red](-2,1.25) -- (-2,2);
\draw [very thick,red](-1,2) -- (-1,2.75);
\draw [very thick,red](-2,2) -- (-1,2.75);
\filldraw[white] (-2,1.25) circle (3pt);
\filldraw[black] (-2,1.25) circle (2pt);
\filldraw[white] (-1,2) circle (3pt);
\filldraw[black] (-1,2) circle (2pt);
\filldraw[white] (-2,2) circle (3pt);
\filldraw[black] (-2,2) circle (2pt);
\filldraw[white] (-1,2.75) circle (3.5pt);
\filldraw[darkRed] (-1,2.75) circle (2.5pt);
\end{tikzpicture}}}
\end{matrix}
\end{align}
By piecing together copies of these four building blocks, one can create any possible closed loop and thereby establish that the same final value is obtained for the DDF coefficient $C_{LM}^{k,\alpha}$ independently of the path taken to obtain the coefficient recursively from the initial seed.

We are therefore free to compute the coefficient $C^{k,\alpha}_{LM}$ in the ansatz \eqref{cAnsatz} using any path we may choose. A path can be represented as a sequence of $k$ numbers $\beta_i\in\{-1,0,1\}$ with the property that $\sum_{i=1}^k\beta_i = \alpha$, and for such a path we compute the coefficient 
\begin{align}
\label{Cfromh}
C^{k,\alpha}_{LM}=(-1)^k 
\prod_{i=1}^{k} h^{i-1,\alpha_{i-1},\beta_i}_{LM}\,.
\end{align}
The property of path independence ultimately hails from rotational covariance and can be viewed as a consequence of the commutator relation 
\begin{align}
[M_\alpha,L_\beta^\pm]=\,&-\sqrt{2}
\,\left<1\alpha;1\beta|1,\alpha+\beta\right>L_{\alpha+\beta}^\pm\,.
\end{align}
From the point of view of rotational covariance, the proto-DDF operators can more naturally be represented in an equivalent form given in terms of Clebsch-Gordan coefficients as
\begin{align}
\label{Cfromcovariance}
(c_{LM}^j)^\dagger=(T_{LM}^j)^\dagger
+\sum_{k=1}^{L-1}N_{Lk}
\sum_{\alpha=\text{max}(-k,M-L+k)}^{\text{min}(k,M+L-k)}
\left<
L-k,M-\alpha;k,\alpha
|L,M
\right>
(T_{L-k,M-\alpha}^j)^\dagger
(U_{k,\alpha})^\dagger\,,
\end{align}
where the normalization constant is given by
\begin{align}
N_{Lk}=(-1)^k
\sqrt{\frac{L!(L-1)!}{k!(k-1)!(L-k)!(L-k-1)!}}\,.
\end{align}
Whether by path independence or by rotational covariance, we recover the results advertised in Subsection \ref{sec:ProtoDDF} as it can be checked that the product of $N_{Lk}$ and the Clebsch-Gordan coefficient in \eqref{Cfromcovariance} equals $C_{LM}^{k,\alpha}$ in \eqref{Cfromh} and \eqref{Cformula}.

\section{Recombined Irreducible Representations}
\label{appendix:Irreps}

This appendix lists the recombined DDF spectra for the BG model with $3\leq d \leq 8$ for non-empty levels $L\leq 11$ according to the DDF prescription given for $d=3$ in Section \ref{sec:d3} and for general $d>3$ in Section \ref{sec:dgeq3}.

\subsection{Recombined $SO(D-1)$ irreps for $d=3$}
\label{appendix:Irreps3d}

$\hspace{1mm}$
\\[-16mm]

\begin{align}
\label{L0SOD-2}
L=0:\,& [0]\,,
\\[2mm]
L=2:\,& [2] \textcolor{red}{\,-\, [1]} + [0]\,,
\\[2mm]
L=3:\,& [1,1,1] \textcolor{red}{\,-\, [1,1]} + [1]  \textcolor{red}{\,-\, [0]}\,,
\\[2mm]
L=4:\,& [4] + [2,2] + [2] + [0]\,,
\\[2mm]
L=5:\,& [3,1,1] + [2,2] + [1,1,1] + [2]\,,
\\[2mm]
L=6:\,& [6] + [4,2] + [2,2,2] + [4,1] + [3,2] + [3,1,1] + 2[4] + 2[2,2] + [1,1,1,1] + [3] + 2[2,1] + 3[2]
     + 3[0]\,,
\\[2mm]
L=7:\,& [5,1,1] + [3,3,1] + 2[4,2] + [4,1,1] + [3,2,1] + [3,1,1,1] + [4,1] + 3[3,1,1] + [2,2,1] + [2,1,1,1]
     + [4] 
\\& \nonumber     
     + 2[3,1] + 3[2,2] + [2,1,1] + [1,1,1,1] + [3] + 3[2,1] + 3[1,1,1] + 2[2] + [1] + [0]\,,
     \\[2mm]
L=8:\,& [8] + [6,2] + [4,4] + [4,2,2] + [6,1] + 2[5,2] + [5,1,1] + [4,3] + 2[4,2,1] + [3,3,1] + [3,2,1,1]
     + 3[6]
 \\& \nonumber         
     + 2[5,1] + 5[4,2] + [4,1,1] + 3[3,2,1] + 2[3,1,1,1] + 3[2,2,2] + [2,1,1,1,1] + [5]
     + 5[4,1] + 5[3,2]
 \\& \nonumber         
     + 4[3,1,1] + 3[2,2,1] + [2,1,1,1] + 8[4] + 6[3,1] + 8[2,2] + 3[2,1,1]
     + 2[1,1,1,1] + 4[3] + 8[2,1] 
  \\& \nonumber        
     + 3[1,1,1] + 11[2] + [1,1] + 3[1] + 6[0]\,,
   \\[2mm]
L=9:\,& [7,1,1] + [5,3,1] + [3,3,3] + 2[6,2] + [6,1,1] + [5,3] + 2[5,2,1] + [5,1,1,1] + [4,4] + 2[4,3,1]
       \\& \nonumber 
     + [4,2,2] + [4,2,1,1] + [3,3,1,1] + 2[6,1] + 2[5,2] + 6[5,1,1] + 3[4,3] + 5[4,2,1] + 3[4,1,1,1]
       \\& \nonumber 
     + 4[3,3,1] + [3,2,2] + 3[3,2,1,1] + [2,2,2,1] + [2,2,1,1,1] + 2[6] + 4[5,1] + 9[4,2] + 6[4,1,1]
       \\& \nonumber 
     + 2[3,3] + 9[3,2,1] + 6[3,1,1,1] + 3[2,2,2] + 2[2,2,1,1] + [2,1,1,1,1] + 2[5] + 12[4,1]
     + 9[3,2] 
       \\& \nonumber 
     + 15[3,1,1] + 6[2,2,1] + 5[2,1,1,1] + 8[4] + 14[3,1] + 13[2,2] + 12[2,1,1]
     + 5[1,1,1,1] + 6[3] 
       \\& \nonumber 
     + 16[2,1] + 10[1,1,1] + 13[2] + 5[1,1] + 5[1] + 5[0]\,,
   \\[2mm]
   \label{L10SOD-2}
L=10:\,& [10] + [8,2] + [6,4] + [6,2,2] + [4,4,2] + [8,1] + 2[7,2] + [7,1,1] + 2[6,3] + 2[6,2,1] + [5,4]
      \\& \nonumber 
     + 3[5,3,1] + [5,2,2] + [5,2,1,1] + [4,4,1] + [4,3,2] + [4,3,1,1] + [4,2,2,1] + 3[8] + 3[7,1]
     + 8[6,2]
       \\& \nonumber 
     + 2[6,1,1] + 4[5,3] + 8[5,2,1] + 3[5,1,1,1] + 5[4,4] + 5[4,3,1] + 7[4,2,2]
     + 3[4,2,1,1] + 2[4,1,1,1,1] 
       \\& \nonumber 
     + [3,3,2] + 3[3,3,1,1] + 2[3,2,2,1] + [3,2,1,1,1] + [2,2,2,2]
     + 2[7] + 9[6,1] + 12[5,2] + 10[5,1,1] 
       \\& \nonumber 
     + 10[4,3] + 17[4,2,1] + 5[4,1,1,1] + 9[3,3,1] + 7[3,2,2]
     + 9[3,2,1,1] + 2[3,1,1,1,1] + 3[2,2,2,1] 
       \\& \nonumber 
     + 2[2,2,1,1,1] + [2,1,1,1,1,1] + 11[6] + 17[5,1]
     + 31[4,2] + 15[4,1,1] + 6[3,3] + 24[3,2,1] 
       \\& \nonumber 
     + 12[3,1,1,1] + 11[2,2,2] + 5[2,2,1,1]
     + 4[2,1,1,1,1] + 12[5] + 33[4,1] + 31[3,2] + 31[3,1,1] 
       \\& \nonumber 
     + 21[2,2,1] + 11[2,1,1,1] + 2[1,1,1,1,1]
     + 29[4] + 38[3,1] + 36[2,2] + 24[2,1,1] + 10[1,1,1,1] + 26[3] 
       \\& \nonumber 
     + 41[2,1] + 15[1,1,1] + 39[2]
     + 14[1,1] + 16[1] + 15[0]\,,
   \\[2mm]
L=11:\,& [9,1,1] + [7,3,1] + [5,5,1] + [5,3,3] + 2[8,2] + [8,1,1] + [7,3] + 2[7,2,1] + [7,1,1,1] + 2[6,4]
       \\& \nonumber 
     + 3[6,3,1] + [6,2,2] + [6,2,1,1] + 2[5,4,1] + 2[5,3,2] + 2[5,3,1,1] + [4,4,2] + [4,3,2,1]
     + 2[8,1] 
            \\& \nonumber 
     + 3[7,2] + 7[7,1,1] + 6[6,3] + 9[6,2,1] + 4[6,1,1,1] + 4[5,4] + 12[5,3,1] + 3[5,2,2]
     + 7[5,2,1,1] 
            \\& \nonumber 
     + 3[4,4,1] + 5[4,3,2] + 5[4,3,1,1] + 3[4,2,2,1] + 2[4,2,1,1,1] + 3[3,3,3]
     + 2[3,3,2,1] + [3,2,2,1,1] 
            \\& \nonumber 
     + 2[8] + 7[7,1] + 16[6,2] + 12[6,1,1] + 12[5,3] + 25[5,2,1]
     + 12[5,1,1,1] + 8[4,4] + 21[4,3,1]
            \\& \nonumber 
     + 14[4,2,2] + 15[4,2,1,1] + 4[4,1,1,1,1] + 7[3,3,2]
     + 11[3,3,1,1] + 7[3,2,2,1] + 5[3,2,1,1,1] 
            \\& \nonumber 
     + [2,2,2,2] + [2,2,2,1,1] + [2,2,1,1,1,1] + 2[7]
     + 20[6,1] + 29[5,2] + 36[5,1,1] + 26[4,3] + 47[4,2,1]
            \\& \nonumber 
     + 21[4,1,1,1] + 29[3,3,1] + 15[3,2,2]
     + 28[3,2,1,1] + 5[3,1,1,1,1] + 7[2,2,2,1] + 7[2,2,1,1,1] 
            \\& \nonumber 
     + [2,1,1,1,1,1] + 15[6] + 41[5,1]
     + 63[4,2] + 54[4,1,1] + 22[3,3] + 67[3,2,1] + 37[3,1,1,1]
            \\& \nonumber 
     + 18[2,2,2] + 19[2,2,1,1]
     + 9[2,1,1,1,1] + 19[5] + 73[4,1] + 69[3,2] + 87[3,1,1] + 51[2,2,1] 
            \\& \nonumber 
     + 35[2,1,1,1] + 3[1,1,1,1,1]
     + 46[4] + 90[3,1] + 64[2,2] + 69[2,1,1] + 23[1,1,1,1] + 44[3] + 89[2,1] 
            \\& \nonumber 
     + 45[1,1,1] + 60[2]
     + 37[1,1] + 27[1] + 17[0] \,.
\end{align}

\subsection{Recombined $SO(D-1)$ irreps for $d=4$}
\label{appendix:Irreps4d}

$\hspace{1mm}$
\\[-16mm]

\begin{align}
L=0:\,& [0]\,,
\\[2mm]
L=2:\,& [2] \textcolor{red}{\,-\, [1]} + [0]\,,
\\[2mm]
L=4:\,& \, [4]+[2,2]+[1,1,1,1] \textcolor{red}{ \,-\, [1,1,1]} + [2]+[1,1]\textcolor{red}{ \,-\, [1]}+2[0]\,,
   \\[2mm]
   \label{d4L6}
L=6:\,& [6]+[4,2]+[3,1,1,1]+[2,2,2]+[4,1]+[3,2]+[3,1,1]+[2,2,1]+2[4]+2[2,2]+2[1,1,1,1]+[3]
\\ \nonumber &
+3[2,1]+3[2]+4[0]\,,
   \\[2mm]
L=8:\,& [8]+[6,2]+[5,1,1,1]+[4,4]+[4,2,2]+[3,3,1,1]+[2,2,2,2]+[6,1]+2[5,2]+[5,1,1]+[4,3]
\\ \nonumber &
+4[4,2,1]+[4,1,1,1]+[3,3,1]+2[3,2,2]+2[3,2,1,1]+[3,1,1,1,1]+3[6]+2[5,1]+7[4,2]
\\ \nonumber &
+2[4,1,1]+5[3,2,1]+5[3,1,1,1]+4[2,2,2]+[2,2,1,1]+2[2,1,1,1,1]+2[5]+6[4,1]+7[3,2]
\\ \nonumber &
+6[3,1,1]+7[2,2,1]+3[2,1,1,1]+[1,1,1,1,1]+9[4]+10[3,1]+12[2,2]+7[2,1,1]+5[1,1,1,1]
\\ \nonumber &
+6[3]+11[2,1]+4[1,1,1]+15[2]+2[1,1]+6[1]+7[0]\,,
\\[2mm]
L=10:\,& [10] + [8, 2] + [7, 1, 1, 1] + [6, 4] + 
 [6, 2, 2] + [5, 3, 1, 1] + [4, 4, 2] + 
 [4, 2, 2, 2] + [3, 3, 3, 1] + [8, 1] + 
 2 [7, 2]
 \\ \nonumber &
 + [7, 1, 1] + 2 [6, 3] + 
 4 [6, 2, 1] + [6, 1, 1, 1] + [5, 4] + 
 4 [5, 3, 1] + 3 [5, 2, 2] + 3 [5, 2, 1, 1] + 
 [5, 1, 1, 1, 1] 
 \\ \nonumber &
 + 2 [4, 4, 1] + 4 [4, 3, 2] + 
 3 [4, 3, 1, 1] + 3 [4, 2, 2, 1] + 
 [4, 2, 1, 1, 1] + 2 [3, 3, 2, 1] + 
 [3, 3, 1, 1, 1] + [3, 2, 2, 1, 1] 
 \\ \nonumber &
 + 3 [8] + 
 3 [7, 1] + 10 [6, 2] + 4 [6, 1, 1] + 
 6 [5, 3] + 15 [5, 2, 1] + 9 [5, 1, 1, 1] + 
 8 [4, 4] + 13 [4, 3, 1] + 13 [4, 2, 2]
  \\ \nonumber &
 + 11 [4, 2, 1, 1] + 5 [4, 1, 1, 1, 1] + 
 4 [3, 3, 2] + 11 [3, 3, 1, 1] + 
 7 [3, 2, 2, 1] + 5 [3, 2, 1, 1, 1] + 
 4 [2, 2, 2, 2]
  \\ \nonumber &
 + [2, 2, 2, 1, 1] + 
 2 [2, 2, 1, 1, 1, 1] + 3 [7] + 12 [6, 1] + 
 19 [5, 2] + 17 [5, 1, 1] + 17 [4, 3] + 
 36 [4, 2, 1] 
  \\ \nonumber &
 + 16 [4, 1, 1, 1] + 18 [3, 3, 1] + 
 20 [3, 2, 2] + 26 [3, 2, 1, 1] + 
 10 [3, 1, 1, 1, 1] + 9 [2, 2, 2, 1] + 
 6 [2, 2, 1, 1, 1]
  \\ \nonumber &
 + 2 [2, 1, 1, 1, 1, 1] + 
 12 [6] + 25 [5, 1] + 52 [4, 2] + 
 36 [4, 1, 1] + 13 [3, 3] + 57 [3, 2, 1] + 
 34 [3, 1, 1, 1] 
  \\ \nonumber &
 + 22 [2, 2, 2] + 
 17 [2, 2, 1, 1] + 12 [2, 1, 1, 1, 1] + 20 [5] + 
 58 [4, 1] + 63 [3, 2] + 65 [3, 1, 1] + 
 53 [2, 2, 1] 
  \\ \nonumber &
 + 35 [2, 1, 1, 1] + 
 8 [1, 1, 1, 1, 1] + 41 [4] + 71 [3, 1] + 
 66 [2, 2] + 60 [2, 1, 1] + 26 [1, 1, 1, 1] + 
 50 [3] + 81 [2, 1] 
  \\ \nonumber &
 + 31 [1, 1, 1] + 
 64 [2] + 31 [1, 1] + 33 [1] + 22 [0]\,.
\end{align}

\subsection{Recombined $SO(D-1)$ irreps for $d=5$}

$\hspace{1mm}$
\\[-16mm]

\begin{align}
L=0:\,& [0]\,,
\\[2mm]
L=2:\,& [2] \textcolor{red}{\,-\, [1]} + [0]
 \,,
\\[2mm]
L=4:\,&  [4] + [2,2] + [2] + [0]\,,
\\[2mm]
L=5:\,& [1,1,1,1,1] \textcolor{red}{\,-\, [1,1,1,1]} + [1,1,1] \textcolor{red}{\,-\, [1,1]} + [1] \textcolor{red}{\,-\, [0]}
\,,
\\[2mm]
L=6:\,&[6] + [4,2] + [2,2,2] + [4,1] + [3,2] + [3,1,1] + 2[4] + 2[2,2] + [1,1,1,1] + [3] + 2[2,1] + 3[2] + 3[0]
\,,
\\[2mm]
L=7:\,& [3,1,1,1,1] + [2,2,1,1] + [1,1,1,1,1] + [2,1,1] + [1] \textcolor{red}{\,-\, [0]}
\,,
\\[2mm]
L=8:\,&[8] + [6,2] + [4,4] + [4,2,2] + [2,2,2,2] + [6,1] + 2[5,2] + [5,1,1] + [4,3] + 2[4,2,1] + [3,3,1]
   \\ \nonumber &
 + [3,2,2] + [3,2,1,1]
      + 3[6] + 2[5,1] + 6[4,2] + [4,1,1] + 3[3,2,1] + 2[3,1,1,1] + 3[2,2,2] + [2,1,1,1,1]
         \\ \nonumber &
      + 2[5] + 5[4,1] + 5[3,2]
      + 4[3,1,1] + 4[2,2,1] + [2,1,1,1] + 8[4] + 7[3,1] + 9[2,2] + 3[2,1,1] 
         \\ \nonumber &
     + 2[1,1,1,1]  + 5[3] + 8[2,1] + 3[1,1,1] + 12[2]
      + [1,1] + 4[1] + 6[0]
\,,
\\[2mm]
L=9:\,& [5,1,1,1,1] + [3,3,1,1,1] + 2[4,2,1,1] + [4,1,1,1,1] + [3,2,2,1] + [3,2,1,1,1] + [3,1,1,1,1,1]
   \\ \nonumber &
+ [4,2,1] + [4,1,1,1]
      + 2[3,2,2] + 2[3,2,1,1] + 3[3,1,1,1,1] + [2,2,2,1] + [2,2,1,1,1] + [2,1,1,1,1,1] 
               \\ \nonumber &
      + [4,1,1] + [3,3] + 2[3,2,1]
      + 2[3,1,1,1] + 4[2,2,1,1] + 2[2,1,1,1,1] + [1,1,1,1,1,1] + [4,1] + 2[3,2] 
               \\ \nonumber &
      + 3[3,1,1] + 4[2,2,1] + 4[2,1,1,1]
      + 3[1,1,1,1,1] + 2[3,1] + [2,2] + 4[2,1,1] + [1,1,1,1] + 2[3] + 3[2,1]
               \\ \nonumber &
      + [1,1,1] + [2] + 4[1,1] + [1]
\,,
\\[2mm]
L=10:\,& [10] + [8,2] + [6,4] + [6,2,2] + [4,4,2] + [4,2,2,2] + [2,2,2,2,2] + [8,1] + 2[7,2] + [7,1,1] + 2[6,3]
         \\ \nonumber &
+ 2[6,2,1] + [5,4]
      + 3[5,3,1] + 2[5,2,2] + [5,2,1,1] + [4,4,1] + 2[4,3,2] + [4,3,1,1] + 2[4,2,2,1] 
               \\ \nonumber &
      + [3,3,2,1] + [3,2,2,2] + [3,2,2,1,1]
      + 3[8] + 3[7,1] + 9[6,2] + 2[6,1,1] + 5[5,3] + 9[5,2,1] 
               \\ \nonumber &
      + 3[5,1,1,1] + 6[4,4] + 7[4,3,1] + 10[4,2,2] + 4[4,2,1,1]
      + 2[4,1,1,1,1] + 2[3,3,2] + 5[3,3,1,1]
               \\ \nonumber &
      + 4[3,2,2,1] + 2[3,2,1,1,1] + 3[2,2,2,2] + [2,2,1,1,1,1] + 3[7] + 10[6,1]
      + 15[5,2] + 11[5,1,1] 
               \\ \nonumber &
      + 12[4,3] + 21[4,2,1] + 6[4,1,1,1] + 11[3,3,1] + 11[3,2,2] + 12[3,2,1,1] + 3[3,1,1,1,1]
      + 6[2,2,2,1]
               \\ \nonumber &
      + 3[2,2,1,1,1] + [2,1,1,1,1,1] + 12[6] + 19[5,1] + 37[4,2] + 18[4,1,1] + 8[3,3] + 33[3,2,1]
               \\ \nonumber &
      + 15[3,1,1,1]
      + 16[2,2,2] + 7[2,2,1,1] + 5[2,1,1,1,1] + 15[5] + 40[4,1] + 41[3,2] + 37[3,1,1] 
               \\ \nonumber &
      + 28[2,2,1] + 15[2,1,1,1]
      + 3[1,1,1,1,1] + 34[4] + 46[3,1] + 45[2,2] + 30[2,1,1] + 12[1,1,1,1] + 34[3] 
               \\ \nonumber &
      + 52[2,1] + 18[1,1,1] + 47[2] + 17[1,1]
      + 21[1] + 18[0]
\,,
\\[2mm]
L=11:\,& [7,1,1,1,1] + [5,3,1,1,1] + [3,3,3,1,1] + 2[6,2,1,1] + [6,1,1,1,1] + [5,3,1,1] + [5,2,2,1] 
         \\ \nonumber &
+ 2[5,2,1,1,1] + [5,1,1,1,1,1]
      + [4,4,1,1] + 2[4,3,2,1] + 2[4,3,1,1,1] + [4,2,2,1,1] + [4,2,1,1,1,1] 
               \\ \nonumber &
      + [3,3,2,2] + [3,3,2,1,1] + [3,3,1,1,1,1]
      + [6,2,1] + 2[6,1,1,1] + [5,3,1] + 4[5,2,2] + 6[5,2,1,1]
               \\ \nonumber &
      + 6[5,1,1,1,1] + 2[4,4,1] + 3[4,3,2] + 6[4,3,1,1]
      + 6[4,2,2,1] + 7[4,2,1,1,1] + 3[4,1,1,1,1,1]
               \\ \nonumber &
      + 4[3,3,2,1] + 6[3,3,1,1,1] + 2[3,2,2,2] + 3[3,2,2,1,1] + 3[3,2,1,1,1,1]
      + [2,2,2,2,1] + [2,2,2,1,1,1]
                     \\ \nonumber &
      + [2,2,1,1,1,1,1] + 2[6,1,1] + 2[5,3] + 7[5,2,1] + 6[5,1,1,1] + 8[4,3,1] + 6[4,2,2]
      + 19[4,2,1,1] 
                     \\ \nonumber &
      + 10[4,1,1,1,1] + 7[3,3,2] + 8[3,3,1,1] + 14[3,2,2,1] + 15[3,2,1,1,1] + 7[3,1,1,1,1,1] + [2,2,2,2]
                     \\ \nonumber &
      + 5[2,2,2,1,1] + 3[2,2,1,1,1,1] + [2,1,1,1,1,1,1] + [6,1] + 5[5,2] + 6[5,1,1] + 5[4,3] + 23[4,2,1] 
                     \\ \nonumber &
      + 19[4,1,1,1]
      + 11[3,3,1] + 17[3,2,2] + 30[3,2,1,1] + 21[3,1,1,1,1] + 11[2,2,2,1] + 12[2,2,1,1,1]
                     \\ \nonumber &
      + 7[2,1,1,1,1,1] + 8[5,1]
      + 14[4,2] + 26[4,1,1] + 12[3,3] + 41[3,2,1] + 32[3,1,1,1] + 12[2,2,2] 
                     \\ \nonumber &
      + 34[2,2,1,1] + 20[2,1,1,1,1] + 6[1,1,1,1,1,1]
      + 4[5] + 17[4,1] + 29[3,2] + 36[3,1,1] + 39[2,2,1] 
                     \\ \nonumber &
      + 37[2,1,1,1] + 15[1,1,1,1,1] + 7[4] + 37[3,1] + 19[2,2]
      + 45[2,1,1] + 14[1,1,1,1] + 19[3] + 39[2,1] 
                     \\ \nonumber &
      + 20[1,1,1] + 12[2] + 24[1,1] + 15[1] + [0]
\,.
\end{align}

\subsection{Recombined $SO(D-1)$ irreps for $d=6$}

$\hspace{1mm}$
\\[-16mm]

\begin{align}
L=0:\,& [0]\,,
\\[2mm]
L=2:\,& [2] \textcolor{red}{\,-\, [1]} + [0]
 \,,
\\[2mm]
L=4:\,&  [4] + [2,2] + [2] + [0]\,,
\\[2mm]
L=6:\,& [6] + [4,2] + [2,2,2] + [1,1,1,1,1,1] + [4,1] + [3,2] + [3,1,1] \textcolor{red}{ \,-\, [1,1,1,1,1]} + 2[4] + 2[2,2] 
     \\ \nonumber &
+ 2[1,1,1,1] + [3] + 2[2,1]     \textcolor{red}{\, -\, [1,1,1]} + 3[2] + [1,1] \textcolor{red}{\,-\, [1]} + 4[0]
 \,,
\\[2mm]
L=8:\,& [8] + [6,2] + [4,4] + [4,2,2] + [3,1,1,1,1,1] + [2,2,2,2] + [6,1] + 2[5,2] + [5,1,1] + [4,3] + 2[4,2,1] 
     \\ \nonumber &
+ [3,3,1] + [3,2,2]
      + [3,2,1,1] + [2,2,1,1,1] + 3[6] + 2[5,1] + 6[4,2] + [4,1,1] + 3[3,2,1] + 2[3,1,1,1]
    \\ \nonumber &   
      + 3[2,2,2] + [2,1,1,1,1]
      + [1,1,1,1,1,1] + 2[5] + 5[4,1] + 5[3,2] + 4[3,1,1] + 4[2,2,1] + 2[2,1,1,1]
    \\ \nonumber & 
      + 8[4] + 7[3,1] + 9[2,2] + 3[2,1,1]
      + 2[1,1,1,1] + 5[3] + 8[2,1] + 3[1,1,1] + 12[2] + 2[1,1] + 3[1] + 7[0]
 \,,
\\[2mm]
L=10:\,& [10] + [8,2] + [6,4] + [6,2,2] + [5,1,1,1,1,1] + [4,4,2] + [4,2,2,2] + [3,3,1,1,1,1] + [2,2,2,2,2] 
    \\ \nonumber & 
+ [8,1] + 2[7,2]
      + [7,1,1] + 2[6,3] + 2[6,2,1] + [5,4] + 3[5,3,1] + 2[5,2,2] + [5,2,1,1] + [4,4,1] 
    \\ \nonumber & 
      + 2[4,3,2] + [4,3,1,1] + 2[4,2,2,1]
      + 2[4,2,1,1,1] + [4,1,1,1,1,1] + [3,3,2,1] + [3,2,2,2] 
    \\ \nonumber & 
      + 2[3,2,2,1,1] + [3,2,1,1,1,1] + [3,1,1,1,1,1,1] + 3[8]
      + 3[7,1] + 9[6,2] + 2[6,1,1] + 5[5,3] + 9[5,2,1]
       \\ \nonumber &    
      + 3[5,1,1,1] + 6[4,4] + 7[4,3,1] + 10[4,2,2] + 5[4,2,1,1]
      + 3[4,1,1,1,1] + 2[3,3,2] + 5[3,3,1,1] 
          \\ \nonumber & 
      + 6[3,2,2,1] + 4[3,2,1,1,1] + 3[3,1,1,1,1,1] + 3[2,2,2,2] + [2,2,2,1,1]
      + 2[2,2,1,1,1,1] 
          \\ \nonumber & 
      + [2,1,1,1,1,1,1] + 3[7] + 10[6,1] + 15[5,2] + 11[5,1,1] + 12[4,3] + 21[4,2,1] + 7[4,1,1,1]
      + 12[3,3,1] 
          \\ \nonumber & 
      + 11[3,2,2] + 14[3,2,1,1] + 5[3,1,1,1,1] + 7[2,2,2,1] + 7[2,2,1,1,1] + 3[2,1,1,1,1,1] 
          \\ \nonumber & 
      + [1,1,1,1,1,1,1]
      + 12[6] + 19[5,1] + 37[4,2] + 19[4,1,1] + 8[3,3] + 35[3,2,1] + 18[3,1,1,1]
          \\ \nonumber & 
      + 17[2,2,2] + 11[2,2,1,1] + 9[2,1,1,1,1]
      + 3[1,1,1,1,1,1] + 15[5] + 40[4,1] + 42[3,2] + 39[3,1,1] 
          \\ \nonumber & 
      + 30[2,2,1] + 19[2,1,1,1] + 4[1,1,1,1,1] + 34[4] + 48[3,1]
      + 45[2,2] + 33[2,1,1] + 13[1,1,1,1] + 34[3]
          \\ \nonumber & 
      + 55[2,1] + 22[1,1,1] + 47[2] + 18[1,1] + 22[1] + 18[0]
 \,.
\end{align}

\subsection{Recombined $SO(D-1)$ irreps for $d=7$}

$\hspace{1mm}$
\\[-16mm]

\begin{align}
L=0:\,& [0]\,,
\\[2mm]
L=2:\,& [2] \textcolor{red}{\,-\, [1]} + [0]
 \,,
\\[2mm]
L=4:\,&  [4] + [2,2] + [2] + [0]
 \,,
\\[2mm]
L=6:\,&
[6] + [4,2] + [2,2,2] + [4,1] + [3,2] + [3,1,1] + 2[4] + 2[2,2] + [1,1,1,1] + [3] + 2[2,1] + 3[2] + 3[0]
 \,,
\\[2mm]
L=7:\,&  
[1,1,1,1,1,1,1] \textcolor{red}{\,-\, [1,1,1,1,1,1]} + [1,1,1,1,1] \textcolor{red}{\,-\, [1,1,1,1]} + [1,1,1] \textcolor{red}{\,-\, [1,1]} + [1] \textcolor{red}{\,-\, [0]}
\,,
\\[2mm]
L=8:\,& 
[8] + [6,2] + [4,4] + [4,2,2] + [2,2,2,2] + [6,1] + 2[5,2] + [5,1,1] + [4,3] + 2[4,2,1] + [3,3,1] 
     \\ \nonumber &
+ [3,2,2] 
+ [3,2,1,1] + 3[6] + 2[5,1] + 6[4,2] + [4,1,1] + 3[3,2,1] + 2[3,1,1,1] + 3[2,2,2] + [2,1,1,1,1] 
     \\ \nonumber &
+ 2[5] + 5[4,1] + 5[3,2] + 4[3,1,1] + 4[2,2,1] + [2,1,1,1] + 8[4] + 7[3,1] + 9[2,2] + 3[2,1,1] 
     \\ \nonumber &
+ 2[1,1,1,1] + 5[3] + 8[2,1] + 3[1,1,1] + 12[2] + [1,1] + 4[1] + 6[0]
\,,
\\[2mm]
L=9:\,&  [3,1,1,1,1,1,1] + [2,2,1,1,1,1] + [1,1,1,1,1,1,1] + [2,1,1,1,1] + [1,1,1] \textcolor{red}{\,-\, [1,1]} + [1] \textcolor{red}{\,-\, [0]} \,,
\\[2mm]
L=10:\,& [10] + [8,2] + [6,4] + [6,2,2] + [4,4,2] + [4,2,2,2] + [2,2,2,2,2] + [8,1] + 2[7,2] + [7,1,1] + 2[6,3] 
     \\ \nonumber &
+ 2[6,2,1] + [5,4] + 3[5,3,1] + 2[5,2,2] + [5,2,1,1] + [4,4,1] + 2[4,3,2] + [4,3,1,1] + 2[4,2,2,1] 
     \\ \nonumber &
+ [3,3,2,1] + [3,2,2,2] + [3,2,2,1,1] + 3[8] + 3[7,1] + 9[6,2] + 2[6,1,1] + 5[5,3] + 9[5,2,1]
     \\ \nonumber &
+ 3[5,1,1,1] + 6[4,4] + 7[4,3,1] + 10[4,2,2] + 4[4,2,1,1] + 2[4,1,1,1,1] + 2[3,3,2] + 5[3,3,1,1]
     \\ \nonumber &
+ 4[3,2,2,1] + 2[3,2,1,1,1] + 3[2,2,2,2] + [2,2,1,1,1,1] + 3[7] + 10[6,1] + 15[5,2] + 11[5,1,1] 
     \\ \nonumber &
+ 12[4,3] + 21[4,2,1] + 6[4,1,1,1] + 11[3,3,1] + 11[3,2,2] + 12[3,2,1,1] + 3[3,1,1,1,1] + 6[2,2,2,1]
     \\ \nonumber &
+ 3[2,2,1,1,1] + [2,1,1,1,1,1] + 12[6] + 19[5,1] + 37[4,2] + 18[4,1,1] + 8[3,3] + 33[3,2,1]
     \\ \nonumber &
+ 15[3,1,1,1] + 16[2,2,2] + 7[2,2,1,1] + 5[2,1,1,1,1] + 15[5] + 40[4,1] + 41[3,2] + 37[3,1,1] 
     \\ \nonumber &
+ 28[2,2,1] + 15[2,1,1,1] + 3[1,1,1,1,1] + 34[4] + 46[3,1] + 45[2,2] + 30[2,1,1] + 12[1,1,1,1]
     \\ \nonumber &
+ 34[3] + 52[2,1] + 18[1,1,1] + 47[2] + 17[1,1] + 21[1] + 18[0]
 \,,
\\[2mm]
L=11:\,&  [5,1,1,1,1,1,1] + [3,3,1,1,1,1,1] + 2[4,2,1,1,1,1] + [4,1,1,1,1,1,1] 
     \\ \nonumber &
+ [3,2,2,1,1,1] + [3,2,1,1,1,1,1] + [3,1,1,1,1,1,1,1] + [4,2,1,1,1] + [4,1,1,1,1,1] 
     \\ \nonumber &
+ 2[3,2,2,1,1] + 2[3,2,1,1,1,1] + 3[3,1,1,1,1,1,1] + [2,2,2,1,1,1] + [2,2,1,1,1,1,1] 
     \\ \nonumber &
+ [2,1,1,1,1,1,1,1] + [4,1,1,1,1] + [3,3,1,1] + 2[3,2,1,1,1] + 2[3,1,1,1,1,1] + [2,2,2,2]
     \\ \nonumber &
+ [2,2,2,1,1] + 4[2,2,1,1,1,1] + 2[2,1,1,1,1,1,1] + [1,1,1,1,1,1,1,1] + [4,1,1,1] + 2[3,2,1,1] 
     \\ \nonumber &
+ 3[3,1,1,1,1] + [2,2,2,1] + 4[2,2,1,1,1] + 4[2,1,1,1,1,1] + 3[1,1,1,1,1,1,1] + [3,2,1] + 2[3,1,1,1] 
     \\ \nonumber &
+ [2,2,2] + 2[2,2,1,1] + 4[2,1,1,1,1] + [1,1,1,1,1,1] + 2[3,1,1] + 3[2,1,1,1] + [1,1,1,1,1] + 2[2,2] 
     \\ \nonumber &
+ 3[2,1,1] + 4[1,1,1,1] + [1,1,1] + [2] + [1,1]
 \,.
\end{align}

\subsection{Recombined $SO(D-1)$ irreps for $d=8$}

$\hspace{1mm}$
\\[-16mm]

\begin{align}
L=0:\,& [0]\,,
\\[2mm]
L=2:\,& [2] \textcolor{red}{\,-\, [1]} + [0]
 \,,
\\[2mm]
L=4:\,&  [4] + [2,2] + [2] + [0]
 \,,
\\[2mm]
L=6:\,&
[6] + [4,2] + [2,2,2] + [4,1] + [3,2] + [3,1,1] + 2[4] + 2[2,2] + [1,1,1,1] + [3] + 2[2,1] + 3[2] + 3[0]
 \,,
\\[2mm]
L=8:\,&  [8] + [6,2] + [4,4] + [4,2,2] + [2,2,2,2] + [1,1,1,1,1,1,1,1] + [6,1] + 2[5,2] + [5,1,1] + [4,3]
     \\ \nonumber &
+ 2[4,2,1] + [3,3,1] + [3,2,2] + [3,2,1,1] \textcolor{red}{\,-\, [1,1,1,1,1,1,1]} + 3[6] + 2[5,1] + 6[4,2] + [4,1,1] 
     \\ \nonumber &
+ 3[3,2,1] + 2[3,1,1,1] + 3[2,2,2] + [2,1,1,1,1] + [1,1,1,1,1,1] + 2[5] + 5[4,1] + 5[3,2] + 4[3,1,1] 
     \\ \nonumber &
+ 4[2,2,1] + [2,1,1,1] \textcolor{red}{\,-\, [1,1,1,1,1]} + 8[4] + 7[3,1] + 9[2,2] + 3[2,1,1] + 3[1,1,1,1] + 5[3] + 8[2,1]
     \\ \nonumber &
+ 2[1,1,1] + 12[2] + 2[1,1] + 3[1] + 7[0]
 \,,
\\[2mm]
L=10:\,&  [10] + [8,2] + [6,4] + [6,2,2] + [4,4,2] + [4,2,2,2] + [3,1,1,1,1,1,1,1] + [2,2,2,2,2] + [8,1] + 2[7,2]
     \\ \nonumber &
+ [7,1,1] + 2[6,3] + 2[6,2,1] + [5,4] + 3[5,3,1] + 2[5,2,2] + [5,2,1,1] + [4,4,1] + 2[4,3,2] + [4,3,1,1] 
     \\ \nonumber &
+ 2[4,2,2,1] + [3,3,2,1] + [3,2,2,2] + [3,2,2,1,1] + [2,2,1,1,1,1,1] + 3[8] + 3[7,1] + 9[6,2]
     \\ \nonumber &
+ 2[6,1,1] + 5[5,3] + 9[5,2,1] + 3[5,1,1,1] + 6[4,4] + 7[4,3,1] + 10[4,2,2] + 4[4,2,1,1] + 2[4,1,1,1,1] 
     \\ \nonumber &
+ 2[3,3,2] + 5[3,3,1,1] + 4[3,2,2,1] + 2[3,2,1,1,1] + 3[2,2,2,2] + [2,2,1,1,1,1] + [1,1,1,1,1,1,1,1]
     \\ \nonumber &
+ 3[7] + 10[6,1] + 15[5,2] + 11[5,1,1] + 12[4,3] + 21[4,2,1] + 6[4,1,1,1] + 11[3,3,1] + 11[3,2,2]
     \\ \nonumber &
+ 12[3,2,1,1] + 3[3,1,1,1,1] + 6[2,2,2,1] + 3[2,2,1,1,1] + 2[2,1,1,1,1,1] + 12[6] + 19[5,1] + 37[4,2]
     \\ \nonumber &
+ 18[4,1,1] + 8[3,3] + 33[3,2,1] + 15[3,1,1,1] + 16[2,2,2] + 7[2,2,1,1] + 5[2,1,1,1,1] + 15[5] 
     \\ \nonumber &
+ 40[4,1] + 41[3,2] + 37[3,1,1] + 28[2,2,1] + 15[2,1,1,1] + 3[1,1,1,1,1] + 34[4] + 46[3,1] + 45[2,2]
     \\ \nonumber &
+ 30[2,1,1] + 13[1,1,1,1] + 34[3] + 52[2,1] + 17[1,1,1] + 47[2] + 18[1,1] + 20[1] + 19[0]
 \,.
\end{align}

\bibliography{References-102} 
\end{document}